\documentclass[11pt]{article}

\usepackage[margin=1in]{geometry}
\usepackage[T1]{fontenc}
\usepackage[utf8]{inputenc}
\usepackage{lmodern}
\usepackage{microtype}
\usepackage{amsmath,amssymb,amsthm,mathtools}
\usepackage{xcolor}
\usepackage{booktabs,enumitem}
\usepackage{tikz}
\usetikzlibrary{arrows.meta,positioning}
\usepackage{algorithm,algpseudocode}
\definecolor{ink}{HTML}{102F46}
\definecolor{teal}{HTML}{00625E}
\usepackage{titlesec}
\usepackage[colorlinks=true,linkcolor=blue!60!black,citecolor=green!45!black,urlcolor=blue!60!black]{hyperref}
\usepackage[capitalize,nameinlink]{cleveref}
\hypersetup{
  bookmarksnumbered=true,
  bookmarksdepth=2,
  pdftitle={Separating Group Steiner Tree from Directed Steiner Tree},
  pdfauthor={MohammadTaghi Hajiaghayi and Changki Yun}
}

\newtheorem{theorem}{Theorem}[section]
\newtheorem{lemma}[theorem]{Lemma}
\newtheorem{proposition}[theorem]{Proposition}
\newtheorem{corollary}[theorem]{Corollary}
\theoremstyle{definition}
\newtheorem{definition}[theorem]{Definition}
\newtheorem{hypothesis}[theorem]{Hypothesis}

\AddToHook{env/lemma/begin}{\crefalias{theorem}{lemma}}
\AddToHook{env/proposition/begin}{\crefalias{theorem}{proposition}}
\AddToHook{env/corollary/begin}{\crefalias{theorem}{corollary}}
\AddToHook{env/definition/begin}{\crefalias{theorem}{definition}}
\AddToHook{env/hypothesis/begin}{\crefalias{theorem}{hypothesis}}
\crefname{hypothesis}{Hypothesis}{Hypotheses}
\Crefname{hypothesis}{Hypothesis}{Hypotheses}
\crefname{algorithm}{Algorithm}{Algorithms}
\Crefname{algorithm}{Algorithm}{Algorithms}
\crefformat{equation}{\textup{(#2#1#3)}}
\Crefformat{equation}{\textup{(#2#1#3)}}

\titlespacing*{\section}{0pt}{2.3ex plus .5ex minus .3ex}{1.1ex plus .2ex}
\titlespacing*{\subsection}{0pt}{1.8ex plus .4ex minus .2ex}{.8ex plus .1ex}
\setlist{topsep=4pt,itemsep=2pt,parsep=0pt}
\AtBeginDocument{%
  \setlength{\abovedisplayskip}{7pt plus 2pt minus 2pt}%
  \setlength{\belowdisplayskip}{7pt plus 2pt minus 2pt}%
  \setlength{\abovedisplayshortskip}{1pt plus 1pt}%
  \setlength{\belowdisplayshortskip}{4pt plus 2pt minus 1pt}}

\newcommand{\E}{\mathbb E}
\newcommand{\Prb}{\mathbb P}
\newcommand{\OPT}{\mathrm{OPT}}
\newcommand{\Hh}{\mathsf H}
\newcommand{\ceil}[1]{\left\lceil #1\right\rceil}
\newcommand{\floor}[1]{\left\lfloor #1\right\rfloor}
\newcommand{\Ball}{\mathcal B}
\newcommand{\para}[1]{\par\smallskip\noindent\textbf{#1}\enspace}
\DeclareMathOperator{\bits}{bits}
\DeclareMathOperator{\lcp}{lcp}

\newcommand{\1}{\mathbf 1}
\newcommand{\F}{\mathbb F}
\DeclareMathOperator{\poly}{poly}
\DeclareMathOperator{\tr}{Tr}
\DeclareMathOperator{\rankpsd}{rank_{\mathrm{psd}}}

\title{Tight Approximation Bounds for\\Group Steiner Tree and Directed Steiner Tree}
\author{
  MohammadTaghi Hajiaghayi\thanks{University of Maryland, College Park. Email: \texttt{\{hajiagha,ckyun\}@umd.edu}.}
  \and
  Changki Yun\footnotemark[1]
}
\date{}

\begin{document}

\maketitle

\begin{abstract}
We tighten the approximation bounds for undirected Group Steiner Tree and Directed Steiner Tree. For Group Steiner Tree on $n$ vertices and $k$ groups, we give a deterministic polynomial-time $O(\log n\log k)$-approximation algorithm, improving the classical $O(\log^2 n\log k)$ bound (Garg, Konjevod, and Ravi, 2000; Fakcharoenphol, Rao, and Talwar, 2004) by a logarithmic factor and matching the $\Omega(\log^{2-\delta} k)$ hardness (Halperin and Krauthgamer, 2003) in the exponent when $n = k^{\Theta(1)}$. For Directed Steiner Tree (DST) on $n$ vertices and $k$ terminals, we show that any deterministic polynomial-time $n^{o(1)}$-approximation implies $\mathsf{FPT}=\mathsf{W[1]}$, even on unit-cost instances. This shows that the polynomial-time $O_\varepsilon(k^\varepsilon)$-approximation for fixed $\varepsilon > 0$ (Charikar et al., 1999) cannot be improved to $n^{o(1)}$ by a single polynomial-time algorithm.

Assuming the Satisfiability Hypothesis, we further show that the time--approximation tradeoff of Charikar et al.\ is optimal in the exponent across the entire superpolynomial regime: for every fixed $0 < \gamma < 1$ and $\delta > 0$, no deterministic $\exp(O((\log n)^{2-\gamma-\delta}))$-time algorithm achieves ratio $\exp(O((\log n)^\gamma))$, whereas we give a deterministic algorithm matching these exponents.
\end{abstract}

\section{Introduction}\label{intro}

In \emph{Group Steiner Tree} (GST) we may choose where to serve
each demand. Given an undirected graph $G=(V,E)$, a root $r$ and
$k$ groups $G_1,\ldots,G_k\subseteq V$, we seek a minimum-cost
tree containing $r$ and at least one vertex from each group.
One vertex may serve several groups. In \emph{Directed Steiner
Tree} (DST) the $k$ terminals are prescribed and the graph is
directed. We seek a minimum-cost subgraph in which $r$ can reach
every terminal. In both problems the costs are nonnegative
rationals, $n=|V|$ and $\OPT$ denotes the minimum cost.
For GST let $g=\max_i|G_i|$.

DST can model the choice of a group member. Replace each edge
by two opposite arcs of the same cost and add a terminal for
each group with free arcs from its members. Orient a feasible
tree away from $r$ and add one such arc to each terminal.
Conversely, delete the terminals, forget orientations and take
a spanning tree of the root component. This reduction preserves
$k$ and $\OPT$. Thus the hardness of GST on trees carries over
to DST, and the quasipolynomial-time $O(\log^2 k/\log\log k)$
approximation for DST carries over to GST. Do both problems admit
polynomial-time approximations with ratios polylogarithmic in $n+k$?

For GST we improve the classical polynomial-time bound
$O(\log n\log g\log k)$~\cite{gkr,frt} ($O(\log^2 n\log k)$ in
the worst case) and match the exponent of the conditional
$\log^{2-\delta} k$ lower bound on trees with
$\log n=\Theta(\log k)$~\cite{hk}.

\begin{theorem}[Undirected groups]\label{thm:main}
In time polynomial in the binary input size, a deterministic GST
algorithm detects infeasibility or returns a feasible tree of cost
$O(\log n\log k)\cdot\OPT$.
\end{theorem}

The graph and groups are listed explicitly, with $k\ge1$.
An empty group makes the instance infeasible. For unrooted GST,
try each vertex of one group as root and keep the cheapest tree.
The guarantee is relative to the integral optimum and gives no
upper bound on the gap of the usual cut or flow relaxation.

For each fixed $\epsilon>0$, Charikar et al.~\cite{char} give an
$O_\epsilon(k^\epsilon)$ approximation for DST. The running time
is polynomial, but its degree depends on $\epsilon$. Can a
\emph{single} polynomial-time algorithm achieve ratio $n^{o(1)}$?
After their Theorem~5, Charikar et al.\ report Zelikovsky's
conjecture that this would imply $\mathsf{P}=\mathsf{NP}$ and
suggest that even a polylogarithmic ratio might be possible.
The conjecture remains open.

\begin{definition}\label{eff}
A ratio $\rho(n)\ge1$ is \emph{effectively subpolynomial} if some
computable function $t$ satisfies $\rho(n)\le n^{1/b}$ for every
positive integer $b$ and every $n\ge t(b)$.
\end{definition}

In a layered graph the root lies in layer zero and every arc goes
to the next layer. Its height $H$ is the number of transitions.
Degree counts incoming and outgoing arcs together.

\begin{theorem}[Directed terminals]\label{fptmain}
A deterministic polynomial-time effectively subpolynomial
approximation for DST implies $\mathsf{FPT}=\mathsf{W[1]}$, even if
it works only on unit-cost layered acyclic graphs of maximum total
degree three with all terminals reachable and in the last layer.

On layered graphs with nonnegative integral costs of polynomial
bit length, the same conclusion holds for time $f(H)n^{O(1)}$
and ratio $g(H)\rho(n)$, for any computable positive integer
functions $f,g$ and any $\rho$ as in \cref{eff}.

In either case, a randomized approximation succeeding with
probability at least $2/3$ implies a one-sided randomized
fixed-parameter algorithm for Clique parameterized by the
requested clique size.
\end{theorem}

The first assertion covers polylogarithmic ratios and even
$2^{O(\sqrt{\log n})}$. With weights, the second allows arbitrary
computable dependence on $H$ in both time and ratio.
\Cref{tab:dichotomy} compares our bounds with the classical ones.
See \cref{related} for Chen and Zhu's GST bound~\cite{cz}.

\begin{table}[htbp]
\centering
\small
\renewcommand{\arraystretch}{1.12}
\begin{tabular*}{\linewidth}{@{\extracolsep{\fill}}lll@{}}
\toprule
& Group Steiner Tree & Directed Steiner Tree\\
\midrule
Previous polynomial time &
$O(\log n\log g\log k)$~\cite{gkr,frt} &
$O_\epsilon(k^\epsilon)$~\cite{char}\\
& $O(\log^2 n\log k)$ in the worst case & for each fixed $\epsilon>0$\\
\addlinespace
This work (polynomial time) &
$O(\log n\log k)$ &
No effective $n^{o(1)}$ if $\mathsf{FPT}\ne\mathsf{W[1]}$\\
& \cref{thm:main} & \cref{fptmain}, even at unit costs\\
\midrule
Hardness from GST on trees &
\multicolumn{2}{c@{}}{No polynomial-time $\log^{2-\delta} k$ approximation
  for any fixed $\delta>0$~\cite{hk}}\\
Quasipolynomial time &
\multicolumn{2}{c@{}}{$O(\log^2 k/\log\log k)$~\cite{cp,gll,gn}
  (\cref{endupper})}\\
\bottomrule
\end{tabular*}
\caption{Approximation ratios. The second row concerns deterministic
algorithms. The tree lower bound assumes that $\mathsf{NP}$ has
no zero-error randomized quasipolynomial-time algorithms.}
\label{tab:dichotomy}
\end{table}

\para{Conventions and notation by part.}
Logarithms are binary unless specified otherwise. We take
logarithmic factors in asymptotic bounds to be at least one.
Throughout, $k$ counts groups in \cref{part:gst} and terminals
in \cref{part:dst,part:models} and the appendices. Parameters of
the undirected search are local to \cref{part:gst}. In the directed
results $j$ controls the algorithm's running time, $H$ counts
layer transitions, and $\Gamma$ is the larger cost in a
two-cost instance. Write $[m]=\{1,\ldots,m\}$, $\F_q$ for the
field of prime-power order $q$, $\E$ for expectation, $\Prb$
for probability, $\1$ for an indicator and $\Hh$ for entropy.

For DST we use simple graphs. Reachability detects infeasibility
and any feasible solution can be pruned to an arborescence.
Discard the root from the terminal set. Zero or one remaining
terminal is elementary, so we take $2\le k\le n$. We count bit
operations with random access, charging polynomial time in the
bit lengths of operands and addresses. Thus $n^{j+O(1)}$ allows
polynomial work per stored prefix on words of polynomial bit
length. In the directed time bounds, rational costs incur an
additional polynomial factor in their encoding length. A successful
run returns a feasible solution within the claimed ratio. Randomized
guarantees require joint success probability at least $2/3$ and
the running-time bound on every run, unless specified otherwise.

\subsection{How much time does a directed approximation require?}\label{results}

The barrier in \cref{fptmain} concerns a single polynomial-time
algorithm. We next determine how fast the time must grow as the
target ratio improves. The relevant satisfiability assumption
excludes a fixed power saving in the exponent and allows
$2^{o(s)}$ time.

\begin{hypothesis}[Size form of SH]\label{sh}
For every fixed $0<\delta<1$, 3-SAT on $s$ clauses has no
deterministic $2^{O(s^{1-\delta})}$-time algorithm. The randomized
version excludes the same times for algorithms with no false
positives and success probability at least $2/3$ on positive inputs.
\end{hypothesis}

Discard unused variables and index the rest consecutively. At most
$3s$ variables occur, so the number of clauses plus variables
lies in $[s,4s]$. The deterministic assumption is the size form
of the Satisfiability Hypothesis (SH)~\cite[Lemma~2.1]{shref}.
It is compatible with the recent subexponential algorithms
for 3-SAT~\cite{sat1,sat2}.

\para{Fixed approximation targets.}
For every fixed rational $0\le\gamma<1$, the least $a$ for which
time $2^{O((\log n)^a)}$ suffices for a
$(\log n)^{O(1)}2^{O((\log n)^\gamma)}$ approximation is
$2-\gamma$ under \cref{sh}. The lower bound holds on the
unit-cost instances of \cref{fptmain}. In fact, for
$1\le a<2-\gamma$, such an algorithm would solve $s$-clause
3-SAT in time $2^{s^{a/(2-\gamma)+o(1)}}$ by \cref{fixedtarget}.
Rounding a real $\gamma$ slightly up in the lower bound and
down in the upper bound gives the same infimum. We assert
attainment for rational $\gamma$.

\begin{table}[htbp]
\centering
\small
\renewcommand{\arraystretch}{1.25}
\begin{tabular}{@{}lcc@{}}
\toprule
DST approximation & Deterministic time & Time excluded under SH\\
\midrule
$\log^{O(1)} n$ & $2^{O(\log^2 n/\log\log n)}$
  & $2^{O((\log n)^{2-\epsilon})}$\\
$2^{O(\sqrt{\log n})}$ & $2^{O((\log n)^{3/2})}$
  & $2^{O((\log n)^{3/2-\epsilon})}$\\
$2^{O((\log n)^\gamma)}$, $0<\gamma<1$ &
$2^{O((\log n)^{2-\gamma})}$ & $2^{O((\log n)^{2-\gamma-\epsilon})}$\\
\bottomrule
\end{tabular}
\caption{Time bounds for fixed rational $\gamma$ and fixed $\epsilon>0$.
The exclusions hold even at unit costs. For randomized algorithms
we use one-sided randomized SH.}
\label{tab:tradeoff}
\end{table}

For every integer $1\le j\le\ceil{\log k}$ we give a deterministic
$O(j^3 k^{1/j})$ approximation in time $n^{j+O(1)}$ and a linear
program (LP) of the same size and factor with constraints
independent of the costs (\cref{uniformup,fastup}). Choosing $j$
of order $(\log n)^{1-\gamma}$ for $\gamma>0$ or
$\log n/\log\log n$ for $\gamma=0$, capped at $\ceil{\log k}$,
gives \cref{tab:tradeoff}. The first row asks for \emph{some}
polylogarithmic ratio. For the sharper ratio
$O(\log^2 k/\log\log k)$, \cref{endupper} gives a single
cost-independent LP with deterministic rounding.

\para{Two size parameters.}
The lower bound also accommodates time and ratio functions that
do not follow power laws. Let $T(n,k)$ and $\rho(n,k)$ bound the
worst running time and ratio on unit-cost instances with at most
$n$ vertices and at most $k$ terminals. The maxima may occur on
different inputs. For a fixed rational $0<\theta\le1$, take
$n=2^x$ and $k=2^{\ceil{x^\theta}}$ with $x$ a positive integer.
Under \cref{sh}, the product
\begin{equation}\label{summaryprod}
       \log\max\{n,T(n,k)\}\cdot\log(2\rho(n,k))
\end{equation}
cannot be $O(x^{1+\theta-\epsilon})$ for any fixed $\epsilon>0$
(\cref{joint}). Our algorithm gives $O(\log n\log k)$ for every
integer $1\le j\le\log k/\log\log(2k)$, since the two logarithms
are $O(j\log n)$ and $O(\log j+(\log k)/j)$. This matches the
powers of the logarithms. The optimal product up to constant
factors remains open.

\subsection{Polynomial degrees and variants of the problem}

\para{A fixed time bound.}
Under the sparse average-case XOR conjecture~\cite{dkk}, the
best ratio in time $O(n^a)$ on unit-cost graphs has exponent
$a^{-1+o(1)}$ in $n$ as the constant integer $a$ grows. For every
fixed $\nu>0$ and all sufficiently large $a$, \cref{degree} rules
out even a randomized algorithm of ratio $n^{1/a^{1+\nu}}$.
The deterministic upper bound is $O(a^3 k^{1/(a-C)})$ for an
absolute constant $C$. A worst-case hypothesis about sums of
integers of even order gives the same exponent (\cref{integerdegree}).
Using either of two recent retrieval results~\cite{bpp,rag}, the
excluded factor improves to $n^{c/(a\,2^{O((\log\log a)^2)})}$
for an absolute $c>0$ (\cref{improved}).

Exponential worst-case hardness of binary syndrome decoding
(\cref{sdhyp}) gives both the polynomial-degree exclusion and
a finer product bound. For some absolute $C$, the product
in~\eqref{summaryprod} cannot be
$O(\log n\log k/2^{C(\log\log\log n)^2})$ throughout the same
range of sizes. \Cref{sdproduct} also gives a version independent
of the recent preprints.

\para{A supplied optimum.}
Suppose we know an optimum $T_0$ for unit costs and raise the
cost of exactly its arcs to $\Gamma$. Keeping $T_0$ gives
factor $\Gamma$. For each fixed integer $\Gamma\ge2$, any
strict improvement is $\mathsf{NP}$-hard, even with a certificate
that the unit-cost cut relaxation is exact and the promise that
the new optimum is either $|T_0|$ or $\Gamma|T_0|$. For growing
$\Gamma$, \cref{reopthm} gives matching time exponents for
beating this threshold.

\para{A budget in place of full coverage.}
Directed tree orienteering maximizes the total prize of the
terminals reached within a budget. The lower bounds extend to
the product of budget violation and prize loss. With unit costs
the time exponents in \cref{tab:tradeoff} are attainable without
any budget violation (\cref{budgettrade}).

\subsection{Unconditional bounds for directed instances}

We study two models on a fixed graph. A \emph{common formulation}
uses one feasible region and the same representatives of trees
for all costs. A \emph{monotone real circuit} decides a gap
problem as arcs become available or cheaper. The precise models
appear in \cref{models}. The following exclusions concern the
size of these representations.

\para{Size and depth.}
For common LPs, semidefinite programs (SDPs) and these circuits,
ratio $n^{c/(p g(p))}$ requires size $n^{\Omega(p)}$, for a
constant $c>0$ and $g(p)=p^{o(1)}$ in the range of \cref{both}.
Even nonuniform polynomial size cannot achieve $n^{o(1)}$.
\Cref{envsize} gives the finer product bound with size in place
of time for every sufficiently large vertex limit and every
terminal limit. On layered graphs, $\Theta(H)$ rounds of
Sherali--Adams or Lasserre on the flow formulation with indegree
bounds are necessary and sufficient in the worst case for factor
$O(H\log(2k))$. The lower bound allows zero costs and requires
only logarithmically many bits per cost (\cref{layertrade}).

\para{Two costs.}
For costs in $\{1,\Gamma\}$, a cardinality constraint added
to the unit cube gives a common LP of factor $\Gamma$ on a
fixed graph. For fixed $0<\xi<1/2$,
factor $(1-\xi)\Gamma$ already requires size $n^{\Omega(p)}$
for $\Gamma$ ranging up to $n^{1/p^{1+o(1)}}$. Even with costs
one and two, factor $2-2^{-(\log n)^\gamma}$ requires
superpolynomial size for every fixed $0<\gamma<1/5$
(\cref{singleton}).

\para{Selecting a formulation.}
On one graph with $N\le n\le N^{O(1)}$ we encode the costs by
$N$ bits. For each fixed $0<\lambda<1$, a formulation of the
size in \cref{shattered} can achieve $(1-\xi)\Gamma$ on at most
$2^{N^\lambda}$ of the $2^N$ strings. Thus a selector needs at
least $N-N^\lambda$ bits to specify a successful formulation for
every input. In particular it needs $N-\sqrt N$ bits for
$\lambda=1/2$, while $N$ suffice nonuniformly (\cref{menu}).
\Cref{interactive} also bounds the communication needed when
the choice can depend on both the costs and the tree.

\subsection{Related work}\label{related}

\para{Undirected approximation.}
For $g=\max_i|G_i|$, rounding on trees~\cite{gkr} combined with
metric embeddings~\cite{frt} gives $O(\log n\log g\log k)$.
Chekuri, Even and Kortsarz~\cite{cek} give a polynomial-time
recursive greedy algorithm on trees. On general graphs, Chen and
Zhu~\cite{cz} obtain
$O(\log^{1+\epsilon} n\log k/(\epsilon\log\log n))$
in deterministic time $n^{O(1/\epsilon)}\poly(k)$ for fixed
$0<\epsilon\le1$. For quasipolynomial time, combining the
higher-arity recursion of Chekuri and P\'al~\cite[Section~3.3]{cp}
with their group coverage reduction~\cite[Section~4.3]{cp}
improves their $O(\log^2 k)$ bound to
$O(\log^2 k/\log\log k)$. Taking arity of order $\log k$
saves the $\log\log k$ factor in the depth.

\para{Directed approximation.}
Zelikovsky~\cite{zel} and Helvig, Robins and Zelikovsky~\cite{hrz}
approximate a directed tree by a shallow tree in its metric
closure. Charikar et al.~\cite{char} combine this height reduction
with recursive greedy selection. As Grandoni, Laekhanukit and
Li~\cite{gll} explain, correcting the height analysis gives
$O(\log^3 k)$ at logarithmic depth in place of the originally
claimed $O(\log^2 k)$. The corrected curve already gives the
upper \emph{exponents} of \cref{tab:tradeoff}. Our lower bounds
establish their optimality. Our upper bounds also give common
LPs and an implementation with leading term $j$ in the exponent
of $n$.

Grandoni, Laekhanukit and Li~\cite[Theorem~1.1]{gll} achieve
$O(\log^2 k/\log\log k)$ in randomized time $n^{O(\log^5 k)}$
by balanced decomposition and group coverage with dependencies.
Ghuge and Nagarajan~\cite[Theorem~3.1]{gn} obtain the same ratio
deterministically in time $n^{O(\log^{1+\epsilon} k)}$ for
each fixed $\epsilon>0$ via submodular tree orienteering.

\para{Hardness.}
On trees with $\log n=\Theta(\log k)$, Halperin and
Krauthgamer~\cite[Theorem~1.1 and Sections~3.3, 4.3]{hk} exclude
a polynomial-time $\log^{2-\delta} k$ approximation for GST for
every fixed $0<\delta<1$ unless $\mathsf{NP}$ has zero-error
randomized quasipolynomial-time algorithms. Thus the logarithmic
exponent in \cref{thm:main} is conditionally tight on this family.
Orienting tree edges away from $r$ and adjoining group sinks
transfers the obstruction to DST. For both problems, Grandoni
et al.~\cite[Theorems~1.2 and C.7]{gll} exclude even
$o(\log^2 k/\log\log k)$ in quasipolynomial time under the
Projection Games Conjecture and
$\mathsf{NP}\not\subseteq\bigcap_{0<\alpha<1}
\mathsf{ZPTIME}(2^{N^\alpha})$, where $N$ is the input length.
Cygan, Kortsarz and Laekhanukit~\cite{ckl} study subexponential
time for smaller ratios, including logarithmic ratios inherited
from Set Cover. Our directed lower bounds apply even to targets
as large as $2^{(\log n)^\gamma}$ for $0<\gamma<1$.

\para{Relaxations.}
The standard flow LP has gap $\Omega(\log^2 k)$ already for
GST on trees and hence for DST~\cite{hkk}. For DST, Li and
Laekhanukit~\cite{li} prove a gap of $\Omega(n^{0.0418})$.
On graphs with $H$ transitions, Rothvo\ss~\cite{roth} obtains
$O(H\log k)$ with $O(H)$ levels of Lasserre, and Friggstad
et al.~\cite{fr} obtain this bound with $H$ rounds of
Sherali--Adams or $2H$ rounds of Lov\'asz--Schrijver.
Laekhanukit~\cite{laek} derives the layered guarantee by an LP
and a tree embedding. For a strengthened LP, Laekhanukit
\cite[Theorem~1]{laekri} gives a rounding algorithm when a
\emph{relatively integral} solution is supplied, meaning that
each terminal uses either zero or the full capacity of each arc.
The existence of a cheap such point is an additional condition.
Our size bounds allow arbitrary common formulations, even without
a prescribed interpretation of the variables. For the flow LP
with indegree bounds, \cref{layertrade} confirms the prediction
in~\cite[Section~2.1]{laekri} of a polynomial gap after constantly
many rounds of the standard hierarchies.

\section{Technical overview}\label{techniques}

Consider two root paths that meet at a vertex. They can share
everything beyond that vertex, even when their prefixes serve
different demands. This simple observation cuts both ways. In
the undirected algorithm we want to reuse work done for one prefix
without forgetting which groups it covered. In the directed lower
bound we want to test the consistency of many choices even though
a solution can branch and later merge. In both arguments we need
to control how much of a path's history survives a merge.
The freedom to return along an undirected edge gives the first
algorithm a starting point. A directed arborescence can have
branches from which no walk returns.

\subsection{Finding a short walk through many groups}

It suffices to find a closed walk through $r$ of cost $O(\OPT)$
covering an $\Omega(1/\log n)$ fraction of the groups still
uncovered. Repeating this step accounts for the $\log k$ factor.
Doubling an optimum tree supplies a comparison tour. We must
search for a walk without knowing that tree. We first compress
short tours in the original shortest-path metric
(\cref{sec:metric}), then search the resulting representation
for distinct groups (\crefrange{sec:search}{sec:entropy}).

\para{Representing short walks.}
Divide a tour into $q$ consecutive intervals and repeat down to
individual time slots. A boundary is described by a nearby vertex.
A uniform cyclic shift makes every fixed boundary see the same
distribution of tour vertices. This lets us sum the numbers of
bits describing a boundary over the different distance scales. Most
slots need only $O(\log n)$ bits along their descent. By reserving
slots at vertices in proportion to the number of groups they
witness, we can bypass discarded intervals with direct links
and retain a constant fraction of the groups.

At an interval, a path in a directed acyclic graph specifies the
successive boundaries and allocates a length budget to each piece.
An arc asks a child for a walk between its endpoints and reports
some of the groups that walk visits. A path reports the union
of these sets. We reveal inexpensive boundary descriptions first,
so only the pieces using an expensive boundary pay for it. Each graph has a parameter
$h$ such that $O(h)$ bits identify an arc. Along every retained
descent the sum of the $h$'s is $O(\log n)$.

\para{Counting distinct groups.}
Within one graph, the reward is the number of distinct active
groups reported, where the active groups are those still sought.
Fix a path and child walks of maximum reward, and assign each
reported group to one arc reporting it. If we knew this path,
we could follow it and ask each child for groups missed by the
prefix already built. Every assigned group excluded from its
call would appear in the final answer.
But when we keep only the best prefix at each vertex, the next
prefix can lose all these groups and exclude a fresh set at the
next call. Even if the sink prefix has reward $v$, as many as $qv$
distinct assigned groups could have been excluded. Over depth
$D$, a loss of order $qD$ is too large for our choice
$q\asymp\sqrt{\log n}$ and $D\asymp\log_q n$.

Our aim is to lose only $O(h)$ in the approximation factor at
each graph. When $h\ge q$, keeping one prefix suffices.
For $h<q$, we can afford to list all paths in this one graph,
together with guesses for how many groups each arc contributes to an optimum. We build a prefix
for each such record. Before a common arc, records with nearly
equal rewards may exchange prefixes and then share one recursive
call. Each record incurs two charges. One counts the groups that its
successive prefixes exclude from later calls. The other accounts
for limiting the work of the children. A call used by few records
is more expensive per record, so we give it less time and require
it to recover a smaller fraction of the available groups.

We write the history of a prefix as a word, recording the current
arc and stage of work at each tick of a clock. Larger gains occupy
more ticks, so a short change to the history can replace only a
few groups. Thus we must control how far back the exchanged
histories differ, even when their rewards agree. Making histories
agree reduces their entropy and hence the average number of bits
needed to identify a shared call. We bound the two
charges together, averaged over the records. If a round fails,
only a large charge can explain why a correct guess fell short.
We keep the high-charge records and discard the rest, eliminating
at least half the list in each failed round.

\subsection{Why directed choices can be hard to approximate}

Consider a formula with $s$ clauses split into $h$ groups of
roughly equal size. A choice for one group assigns bits to its
literal occurrences and satisfies its clauses. Enumerating the
choices costs $2^{O(s/h)}$ per group. A sequence witnesses
satisfiability if all occurrences of each variable agree. Storing
the choices on a path would allow us to check agreement directly,
but could require $2^{\Theta(s)}$ states. We store a short
\emph{encoding} of each choice instead. Different choices may
allow the same encoding.

\para{The price of a decision.}
Each choice allows $F$ encodings. From any stored prefix at
stage $i$, paying $F^{1-i}$ for a choice makes all $F$ extensions
by its encodings available for free. A consistent sequence
therefore costs just $h$ to implement on every possible prefix.
At stage $i$ the $F^{i-1}$ prefixes each require one payment.

A terminal specifies a test and $h$ target outputs, each from
an alphabet of size $F$. A response makes a claim at each stage
about the choice made there. The test checks consistency among
claims. A final state reaches the terminal if an accepted response
maps the stored encodings to the specified outputs.
The maps depend only on the test and response. In particular,
once two paths meet, the same terminal arcs are available to both.
A witness has an accepted response for every test that maps each
of its encoding sets bijectively to the output alphabet. The
witness therefore reaches all terminals.

\para{Charging an error once.}
A cheap solution need not follow any single sequence. Prune it
to one incoming arc per reached nonroot vertex, preserving all
reached terminals. Every remaining decision now has a unique
history. Fix a test and a decision at stage $i$. Consider a
response whose first false claim concerns this decision. We can
recognize this error from the choices made so far. The earlier
outputs are determined by that history and the first $i-1$ maps.
If the current map has image size $m$ on the allowed encodings, at most $mF^{h-i}$
tuples are possible, even allowing arbitrary future outputs.
Their fraction among the $F^h$ targets is
\[
                    \frac{mF^{h-i}}{F^h}=F^{1-i}\frac mF .
\]
The first factor is precisely the decision cost. We sum the image
fractions only over distinct prefixes of maps through $i$. This
pays for every possible continuation, however many times it may
branch and merge.

For responses with no error we count instead at final states.
Each such history is fixed before the test is drawn. If it is
inconsistent, the expected number of accepted error-free responses
is small. Combining the counts bounds the fraction of terminals
a nonwitnessing subgraph can reach per unit cost. Conversely, a
sufficiently cheap solution lets us recover a witness by inspecting
one path per final state. \Cref{master} makes this argument
precise and allows a flag to be raised only after enough errors
have accumulated at a stage.

\para{How to shrink a false image.}
In the Clique reduction (\cref{cliquep}), a binary matrix $S$
permits encodings $(x,Sx)$. A claimed entry of $S$ determines
a linear map of this pair. On the permitted pairs the map is
bijective for a correct bit and loses one dimension for an
incorrect bit. Independent copies multiply the loss.

For the time bounds we need much shorter encodings. Two-server
private information retrieval supplies paired queries whose
decoded bits sum to the requested bit over $\F_2$. Use the two
tagged query--answer pairs as encodings. A public map can separate
the members of every pair when the proposed bit is true and
identify them when it is false. We prove the requisite identity
from matching vectors in \cref{app}, following~\cite{p18-gro,p18-dg}.

\para{Testing many agreements at once.}
Join successive occurrences of each variable into a path and
give each link a different monomial. Over a field of characteristic
two, let each occurrence contribute its chosen bit times every
incident monomial to its group's polynomial. The sum polynomial
vanishes identically exactly when the choices agree.

Sample $U$ independent points and interpolate a curve through them.
A response gives the claimed restriction of each group's polynomial
to this curve. Acceptance requires the restrictions to sum to zero.
For an inconsistent history, an honest response can pass only if
a nonzero polynomial vanishes at all $U$ points, an event of
probability at most $2^{-U}$. A false restriction disagrees at
many curve parameters. Testing each bit of these values on
independent copies shrinks the image enough to pay for every
distinct map prefix at the first false stage.

For a budget $K$ in the satisfiable case, \cref{satred} gives
the following bounds, with the last one applying in the
unsatisfiable case.
\begin{align*}
 \log n &\le O(s/h)+hU s^{o(1)}, &
 \log k &\le hU s^{o(1)}, &
 \OPT/K &\ge 2^U/(3(h+1)).
\end{align*}
Only the vertex count pays for enumerating a full local choice.
Balancing $s/h$ against $hU$ suggests $\log n$ of order
$\sqrt{sU}$ up to subpower factors. To beat a target with log
ratio of order $(\log n)^\gamma$, we need $U$ on this scale or
larger. Solving these two relations gives
$\log n=s^{1/(2-\gamma)+o(1)}$. For irregular time and ratio
bounds, \cref{product} tries several scales with one time cutoff.
The last scale fast enough has a sufficient gap, and the algorithm
can recognize a recovered witness without knowing that scale.

\subsection{Matching the directed time bounds}

\para{Spending more only on terminals still missing.}
We use a tree of endpoint sequences of length $j$. Each step
represents a directed path and each leaf has a terminal label.
Distribute one unit of mass per label over its leaves. Each
tree node has a capacity at least the mass of \emph{each} label
below it. These capacities decrease weakly down a path. The step
into a node routes its capacity as flow. A shallow representation
of an arborescence bounds the total flow on each original arc
in terms of a common vector of arc capacities. All rounds
of the LP share this vector, with a separate congestion bound
for each round and type of step.

In the tree rounding of Garg, Konjevod and Ravi~\cite{gkr},
each child of an open node opens independently with probability
equal to its capacity divided by its parent's. A second moment
bounds the probability of reaching each label. Straight repetition costs
a factor $\log k$. To avoid it at fixed depth, we vary the
branching factors of the shallow representations across rounds.
The later representations allow less congestion on early steps
and more at the last step. We pay for a
last step only if its label was missed in all earlier rounds.
Its higher possible cost is offset by this decreasing probability.

\para{Preserving the leading exponent.}
The tree has $n^{j+O(1)}$ nodes. A generic polynomial-time LP
solver could multiply $j$ by a constant in the time exponent.
For the faster algorithm we set each node capacity to the
largest descendant mass of any one label. We charge this capacity
times the shortest path distance of the step, discounting final
steps by an upper bound on the probability of still needing the
label. We minimize this convex bound on expected cost by
multiplicative weights, with a constant number of tree traversals
per iteration. To fix the coins deterministically, we bound a
miss indicator by a quadratic function of the number of open
leaves with that label.
The expectation within one repetition depends on at most two
paths at a time, and changing a coin affects only the summaries
on its ancestor path. This permits exact arithmetic within the
claimed time.

At the quasipolynomial endpoint we use a different tree. One
type of node selects a balanced decomposition and another requires
all its pieces. Two open leaves can diverge
only where all pieces are required. Grouping several splits
into one choice reduces the number of such levels on a path,
yielding the sharper ratio of~\cite{gll,gn} in a common LP.

\subsection{Fixed degrees, changed costs and restricted models}

For XOR inputs the number of consistency checks may grow without
bound even at a fixed time exponent. We replace curve interpolation
by a code whose field size depends only on that exponent.
The product property of codes from the Garcia--Stichtenoth tower
keeps all truthful responses in a code of large distance. This
also gives a test for local assignments to sparse parity systems.

For reoptimization a small additive error in the cost would
invalidate the threshold. We add a known optimum and arrange
the connections so that a witnessing solution can replace it
at exactly the same cardinality. The soundness argument must
account even for solutions that retain part of the old tree.

For the two-cost lower bounds, counting only the first erroneous
response no longer suffices. A truthful path may visit many
decisions that violate their local parity constraints. Charging
all of them forces a negative instance to pay nearly the high
cost throughout. For formulations, the matrix of costs and trees
then admits the positive semidefinite rank lower bound of Lee,
Raghavendra and Steurer~\cite{lrs}. For circuits, arc availability
encodes the search problem in the resolution lifting theorem of
Garg et al.~\cite{ggks}. Restricting to a set of coordinates on
which the cost strings realize every pattern preserves these
obstructions and bounds how many inputs a single small
formulation or circuit can handle.

\bigskip
\begingroup
\small
\makeatletter
\renewcommand*\l@section{\@dottedtocline{1}{1.5em}{2.6em}}
\makeatother
\tableofcontents
\endgroup
\clearpage

\part{Undirected Group Steiner Tree}\label{part:gst}
\section{From Group Steiner Tree to recursive path selection}\label{sec:reduction}

We separate the representation of walks from the search for coverage.
The representation enforces the length bound for every choice the
search can make. Thus the search needs to maximize only the number
of distinct groups.

\para{Metric preprocessing.}
Restrict to the root component, intersect the groups with it and
reject if any becomes empty. Contract zero-cost components, saving
spanning trees for expansion. Remove groups containing the contracted
root. If none remain, its saved tree suffices. Use the shortest-path
metric $d$ on the remaining graph. A \emph{link} from $u$ to $v$
is a shortest path of length $d(u,v)$. We keep the original $n,k$
as upper bounds.

\para{The recursive problem.}
A terminal problem specifies a set of group indices that it can
report. A nonterminal problem specifies a directed acyclic graph
with a source, a distinct sink and a child problem on each arc.
A solution chooses a source--sink path and one solution for each
arc on it. It reports the union of their sets. At any problem
we may report a subset of the available groups, and we have a
default solution reporting nothing. Each graph has a source--sink
path. We discard vertices and arcs on no such path. A \emph{descent}
follows one child at each successive graph.

A call gives a set of \emph{active} group indices. Its reward is
the number of distinct active indices reported. A solution may
ignore any groups, so changing the active set affects the objective
alone. We retain the solutions that realize our reports.

\para{Parameters.}
Let $q$ be the least power of two at least four with
$q^2\ge\log(32n)$. Put
\[
 p=\log q,\qquad b=q^2,\qquad S=1024b.
\]
Thus $b=\Theta(\log n)$. Each graph has an integer $h\ge p$,
at most $2^{32h}$ arcs and at most $q+2$ arcs on any path.
We require $\sum h\le S$ on every descent. A graph and its
child descriptions are generated when needed.

\begin{proposition}[Representation]\label{prop:metric}
For a positive rational budget $B$, the construction in \cref{sec:metric}
gives a recursive problem with these parameters. Its solutions
are closed walks through $r$ of length at most $1024B$ visiting
a vertex of each group they report. If $B\ge\OPT$, then for every active set
some solution reports at least half of it. Each local graph can
be built and each resulting walk recovered in polynomial time.
\end{proposition}

\begin{proposition}[Search]\label{prop:solver}
Under the stated size bounds, a deterministic algorithm obtains at
least $1/(2L)$ of the maximum reward, where
$A=2^{16}$ and $L=2AS$. Its total work is $(2^b k)^{O(1)}$
apart from generating graphs and realizing solutions.
\end{proposition}

\begin{proof}[Proof of \cref{thm:main}]
Double the least positive edge cost successively through the first
value at least the sum of the edge costs. These polynomially many
budget guesses include one in $[\OPT,2\OPT]$, since a spanning tree
is feasible and every feasible solution uses a positive edge.

For each guess start with all remaining groups active. Apply
\cref{prop:solver} to the root problem. Reject the guess
if the walk reports less than a $1/(4L)$ fraction of the groups
active at the start of the call. Otherwise save the walk, remove
its reported groups and repeat until none remain.
\Cref{prop:metric} ensures success for the guess in
$[\OPT,2\OPT]$. After $t$ successful calls the number left is at
most $k(1-1/(4L))^t$, so $O(L\log k)$ calls suffice.

Expand the links of the saved walks and include the spanning
tree of each visited zero-cost component, including the root's.
The union is connected through $r$. Take a spanning tree and return
the cheapest result over successful guesses. Its cost is
$O(L\log k)\cdot\OPT$ by the good guess. The running time is polynomial
since $2^b=n^{O(1)}$ for $n\ge2$. All shortest paths and budget
comparisons use rationals of polynomial bit length.
\end{proof}

\section{Representing a short tour}\label{sec:metric}

Fix $B>0$. Our construction limits both the length of a walk and
the number of choices on a descent. To keep these restrictions
separate, we first describe the boundary labels, then the graphs
that allocate length, and finally a tour that respects both limits.

\subsection{Intervals and boundary labels}

Let $D$ be least with $M=q^D\ge32n$. Then $D\le b=q^2$ and
$Dp=\log M\le b+p\le 2b$. Partition $M$ consecutive time slots
recursively into $q$ equal subintervals down to single slots.
A depth-$j$ interval has $M/q^j$ slots. Define
\[
 R_j=32B/q^j\quad\text{and}\quad \Delta_j=R_j/D^2 \qquad(j\ge0).
\]
The first is the length scale, the second the unit of budget.
The combined scale $q^jR_j$ at every depth is $32B$. Thus
displacing endpoints by at most $R_j/q^2$ costs $O(B)$ in total
over $D\le q^2$ depths.

A separate $\log n$-bit vertex name at each level could exhaust
the allowance on a single descent. Instead we charge a boundary
for the drop in log ball size between nearby scales. The shift
will let us sum these drops even as the centers change.

Write $\Ball(u,t)$ for a closed metric ball. For $1\le j<D$ put
$\rho_j=R_j/q^2$ and put $\rho_D=0$. At level $j$ scan vertices
by nonincreasing $|\Ball(u,\rho_j/3)|$, breaking ties by input
order. Keep a vertex if its distance from all earlier retained
vertices exceeds $\rho_j$. Map each vertex $u$ to the first
retained vertex within $\rho_j$, possibly itself. The retained
set $L_j$ and map $\pi_j$ satisfy
\begin{equation}\label{eq:net}
 d(u,\pi_j(u))\le\rho_j\quad\text{and}\quad
 |\Ball(\pi_j(u),\rho_j/3)|\ge|\Ball(u,\rho_j/3)|.
\end{equation}
The small balls of the retained vertices are disjoint by separation.
At depth $D$ all vertices are retained.

For a parent starting at $u$, its child boundaries use labels
$z\in L_j\cap\Ball(u,4R_{j-1})$. Assign the length
\begin{equation}\label{eq:bits}
 \bits_j(z)=p+
 \ceil{\log\frac{|\Ball(z,9R_{j-1})|}{|\Ball(z,\rho_j/3)|}} .
\end{equation}
The large ball of any admissible label contains all the admissible
small balls, since $8R_{j-1}+\rho_j/3\le9R_{j-1}$. Hence the
reciprocals of the ratios in \eqref{eq:bits} sum to at most one.
In particular at most $2^h$ admissible labels have length at most
$h$. The length itself is independent of the parent, a fact we
will use when shifting the comparison tour.

\subsection{Choosing the boundaries in stages}\label{sec:gaps}

An interval at depth $j$ has fixed endpoints $u,v$, an integer
budget $\beta$ in units of $\Delta_j$, and a remaining allowance
for the sum of the $h$'s on a descent. The direct link must fit
the budget and serves as the default. At depth $D$ it can report
all groups containing $u$. At smaller depths we may expand if
$\beta\le32D^2$ and the allowance is at least $p$. Otherwise only
the default is available. The root has endpoints $r,r$, budget
$32D^2$ and allowance $S$.

In an expansion the $q$ child intervals have successive boundaries
at positions $0,\ldots,q$. The fixed outer positions $-1,q+1$
carry $u,v$. The two outside steps are links connecting the
parent endpoints to the first and last child boundaries. All
positions $0,\ldots,q$ use admissible level-$(j+1)$ labels
relative to $u$. In the finer units $\Delta_{j+1}$ the budget
is $q\beta$.

Choosing all boundaries in one graph would make its size depend
on the most expensive label anywhere in the list. Instead we first
choose some boundaries with short descriptions, leaving gaps to
be filled with a larger threshold. A gap has two fixed positions
and labels and an integer allocation in the same finer units.
Every subgap inherits the original admissible set centered at $u$.

\para{The graph for a gap.}
Start with the full gap from $-1$ to $q+1$ and threshold $h=p$.
A graph costs $h$ units of allowance. A vertex records a boundary
position, its label and the cumulative budget spent within the gap.
The source is the left endpoint with counter zero and the sink
the right endpoint with counter equal to the whole allocation.
Interior vertices use labels of length at most $h$ and counters
between these extremes. An arc advances to any later position
if the counter increase pays for the direct link. This increase
is the allocation for the arc. Thus a path chooses boundaries
in order and splits the budget among the intervening pieces.

For adjacent positions the arc calls the corresponding child
interval, starting its next expansion at threshold $p$, or uses
the outside link with empty report. For nonadjacent positions
we allow two parallel arcs. One uses a direct link reporting
nothing, and the other refines the gap at threshold $2h$.
We omit refinement when $h$ already admits every label. Every child receives the
same remaining allowance after deducting $h$, and we build a
graph only if its threshold fits. The direct arc between
the outer positions always gives a feasible path. Concatenation
therefore produces a walk within budget, in particular of length
at most $32D^2\Delta_0=1024B$ at the root.

\para{Size.}
Every path has at most $q+2$ arcs. Since $D\le q^2$ and
$4\le q=2^p\le 2^h$, the vertex count $N$ satisfies
\[
 N\le(q+3)(2^h+2)(32qD^2+1)\le 2^{7h+8}.
\]
Even counting the two arcs for a nonadjacent pair, there are at most
$2N^2\le 2^{14h+17}\le 2^{32h}$ arcs. We need only
thresholds through the first one admitting all labels, so all
graphs are generated using polynomially many rational comparisons.
After refinement the selected positions in an interval form a
single increasing list. Each terminal interval or bypassed gap
accounts for at least one slot, disjoint from those of the other
terminal pieces.
Thus there are at most $M$ such pieces plus at most two outside
links per expansion, and the walk can be recovered in polynomial time.

For any intended full list, reveal each interior position as soon
as its length fits. Until a particular child becomes an adjacent
step, it passes through one gap at each doubling. Its two endpoints
$z,z'$ are both revealed by the first threshold at least their
maximum length. The total threshold cost down to that child is
therefore at most
\begin{equation}\label{eq:threshold}
              4\max\{\bits_{j+1}(z),\bits_{j+1}(z')\}.
\end{equation}
This bound is independent of every other label in the list.

\subsection{A shift that preserves coverage}

\begin{proof}[Completion of \cref{prop:metric}]
Fix $B\ge\OPT$ and a nonempty set of active groups. Double an
optimum tree and choose one witness vertex on it per active group.
Shortcut the traversal to the root and the distinct witnesses in
first-visit order, returning to the root. This circuit has at most
$n+1$ links and length at most $2B$.

\para{Allocating slots.}
Give each positive link of length $a$ a block of $\ceil{a/\lambda}$
slots, where $\lambda=32B/M$. Stay at its tail until the final
slot, then jump. At each witness assigned fraction $f$ of the
groups, insert $\ceil{Mf/2}$ designated waiting slots. The total
is at most $2B/\lambda+n+1+M/2+n\le M$. Fill unused slots by
waiting at $r$. Let $X_t$ denote the vertex at boundary time $t$,
extended periodically with period $M$. A shift $\sigma$ puts
$X_{\sigma+t}$ at boundary $t$.

A nonleaf interval at depth $j$ is \emph{long} if its unrounded
length exceeds $2R_j$. Apart from the first positive jump, every
jump in an interval has its entire allocation there, even across
the period boundary. Their lengths therefore sum to at most
$\lambda M/q^j=R_j$. Charge a long interval to its first jump,
of length $a>R_j$. A jump belongs to one interval per depth,
so the fraction of slots charged to it is at most
$\sum_{j:R_j<a}q^{-j}\le 2a/(32B)$. For every shift, long
intervals together occupy at most $M/8$ slots.

\para{The cost of describing a slot.}
Fix a slot and round both boundaries of its depth-$j$ ancestor
by $\pi_j$, obtaining $z_j,z'_j$. Under a uniform shift, each
unrounded boundary is uniform over schedule positions. Put
\[
 F_j=\frac1M\sum_{t=0}^{M-1}\log|\Ball(X_t,10R_j)|.
\]
This sequence is nonincreasing and lies in $[0,\log n]$. For
a boundary at $w$, the large ball in \eqref{eq:bits} lies in
$\Ball(w,10R_{j-1})$. For $j<D$ the small ball has size at least
$|\Ball(w,10R_{j+5})|$ by \eqref{eq:net}, since
$10R_{j+5}\le\rho_j/3$ for $q\ge4$. At $j=D$ its size is one.
For either endpoint sequence the expected sum of logarithms in
\eqref{eq:bits} is therefore at most
\[
 \sum_{j=1}^{D-1}(F_{j-1}-F_{j+5})+F_{D-1}\le7\log n .
\]
Each consecutive decrease occurs at most six times in the sum.
Including roundoff and both endpoints gives
\[
 \E_\sigma\sum_{j=1}^D\bigl(\bits_j(z_j)+\bits_j(z'_j)\bigr)
 \le 2D(p+1)+14\log n\le20b .
\]
By Markov's inequality and averaging over slots, some shift has
at most $M/8$ slots with sum greater than $256b$. Fix it.
Call a slot good if its sum is at most $256b$ and it lies in no
long interval. At least $3M/4$ slots are good.

\para{Realizing the rounded boundaries.}
Temporarily ignore the allowance. Expand every reached nonlong
nonleaf interval, giving its children the rounded boundaries
above. Use direct links at long intervals and leaves. For a
nonroot expansion at depth $j$, every child boundary lies within
$\rho_j+2R_j+\rho_{j+1}\le4R_j$ of the rounded start. Use $r,r$
for the outer endpoints of the root, where the bound is
$2B+\rho_1\le4R_0$. Thus all labels are admissible.

Allocate budgets from the bottom up. Round each terminal length
up to a multiple of its own $\Delta_j$. At an expansion, round
the two outside links up to multiples of $\Delta_{j+1}$, add
all child budgets and round the sum up to a multiple of $\Delta_j$.
We check that every expanded interval needs at most $32R_j$,
as required by the cap on $\beta$.

The terminal pieces inside it partition its unrounded walk of
length at most $2R_j$. At depth $i\ge j$ a terminal piece adds
at most $2\rho_i$ in displacement, and an expansion adds links
of total length at most $2\rho_i+2\rho_{i+1}$. Use $\rho_0=0$
and add $4B$ at the root alone for connecting to the shifted
start. Since there are at most $q^{i-j}$ pieces at depth $i$,
the displacements sum to at most $4(D+1)R_j/q^2$ apart from
that root cost. The total rounding cost is at most
\[
 \sum_{i=j}^D q^{i-j}(\Delta_i+2\Delta_{i+1})
 \le 3R_j .
\]
Together these bounds give less than $32R_j$, since $D\le q^2$.
Put any slack at a parent into its first outside link, including
any excess of the root budget. Give each intermediate gap the
sum of its steps' allocations. Its direct link fits by the
triangle inequality.

Finally enforce the allowance, revealing labels in the order
used for \eqref{eq:threshold}. Replace any piece whose next graph
does not fit by its direct link. Every good slot reaches its
exact leaf, since its descent costs at most $4\cdot256b=S$.
A good designated waiting slot reports all groups assigned to
its witness. If fraction $f$ of the groups go unreported, at
least $Mf/2$ designated slots were lost. At most $M/4$ slots
are not good, so $f\le1/2$.
\end{proof}

\section{Searching for distinct groups}\label{sec:search}

We prove \cref{prop:solver}. The difficulty is to
preserve enough information about the prefix of a path without
making a separate full search for every prefix. We first describe
how extra calls are paid for, then how to choose which calls to
share.

\subsection{An inductive guarantee}

Let $U_*$ be the maximum reward for the active set at the current
problem. A call with positive integer parameter $x$ must obtain
reward at least $xU_*/L^2$. Start at $x=AS=L/2$. At a graph of
parameter $h$, give each child request a nonnegative integer
length $\ell$ and call it with parameter
\begin{equation}\label{eq:child}
             x'=\max\{0,x+Ah-\ell\}.
\end{equation}
The sum bound on $h$ gives $x+Ah\le2AS=L$ at every such graph.
The increase $Ah$ pays for local losses. To count the calls,
we give each request weight $2^{-\ell}$. Longer lengths keep
the total outgoing weight small even at a graph with many
requests. Subtracting $\ell$ limits the sum of lengths on any
descent. At zero use the default without recursing.
A positive-parameter terminal reports its available active groups.
The empty active set needs only the default.

\para{One prefix when $h\ge q$.}
Work in topological order, starting with the empty prefix at the
source. Keep a prefix of greatest reward among those sent to each
vertex. For every outgoing arc, ask its child for the active groups
missing from this prefix, using $\ell=0$, and send the extended
prefix to the head. Every prefix reward is at most the final
reward $v$ at the sink, since extensions preserve reward and all
vertices can reach the sink.

Fix an optimal path and child solutions. Assign each of the $U_*$
reported groups to one arc that reports it. If $m_e$ groups are
assigned to arc $e$, at least $m_e-v$ are available in its request.
By induction the difference in retained rewards from its tail to
its head is at least $u(m_e-v)$ for $u=(x+Ah)/L^2$. Write
$r_0=q+2$. Summing along the optimal path gives
$v\ge u(U_*-r_0 v)$. Since $u\le1/L$ and $Ah\ge r_0$,
\begin{align*}
 v&\ge\frac{u}{1+r_0 u}U_*\ge (u-r_0u^2)U_*\\
  &\ge\frac{x+Ah-r_0}{L^2}U_*\ge\frac{x}{L^2}U_* .
\end{align*}
This uses one request per arc.

\subsection{Guessing the contributions for small graphs}\label{sec:guess}

When $h<q$ even the list of local paths has size $2^{O(b)}$, since
a path uses $O(qh)$ bits and $q^2=b$. Making full recursive
calls on every path could still multiply this cost at every
depth. We will share calls among paths and give a shorter length
$\ell$ to requests shared more widely.

First guess an integer $U$ between one and the number of active
groups. For $U\le U_*$ we must reach
\begin{equation}\label{eq:target}
                 v_{\min}=(x+1)U/L^2 .
\end{equation}
Try guesses of the form $t2^j$ in range for $1\le t\le 2L$ and
$j\ge0$. If $U_*>0$, take the least $j$ with $U_*/2^j<2L$ and
round down to obtain $t$. Then $U\le U_*<(1+1/L)U$, so achieving
$v_{\min}$ suffices since $x\le L$. Return the best result, including
the default. There are $O(L\log k)$ guesses.

Fix $U$ and put $Q=L^2$. A \emph{record} consists of a path $P$
and a positive integer $w_e$ for each arc along it, with
$\sum_{e\in P}w_e\le Q+r_0$. List all records. There are at most
$2^{O(qh)}(Q+r_0)^{r_0}=2^{O(b)}$ of them.

If $U\le U_*$, fix a path with child solutions jointly reporting
$U$ distinct active groups and assign each such group to one
reporting arc. With $m_e$ groups assigned to $e$, the list contains
the \emph{witness record} with
\begin{equation}\label{eq:wait}
              w_e=\max\{1,\ceil{Qm_e/U}\}.
\end{equation}
The algorithm guesses just these rounded counts. It never has to
guess which groups are assigned.

\para{What a round must achieve.}
A round processes all surviving records, starting afresh at the
source. A record keeps its original path and counts, but may copy
an actual prefix from another record reaching the same vertex.
At each arc $e$ it requests the active groups outside the current
prefix. Write $I_e$ for the set already reported by this prefix,
$\ell_e$ for the length in \eqref{eq:child}, and $g_e$ for the
number of new groups returned. The request remains associated
with the original record even if its answer is later given away.
Records with the same request may use one call.

For each record define its charge
\begin{equation}\label{eq:charge}
       \mathcal C=\frac{L}{U}\left|\bigcup_{e\in P}I_e\right|
             +\frac1Q\sum_{e\in P}w_e\ell_e .
\end{equation}
The first term counts every group ever excluded by a prefix,
once. The second measures the reduction of the child guarantees,
weighted by the guessed contributions. We need the average charge
to be small. We also need the sum of gains logged on each record
to stay close to its actual reward despite the exchanges.

\begin{lemma}[One round]\label{lem:round}
On any nonempty list of surviving records we can either obtain
reward at least $v_{\min}$, or ensure the following two bounds, the first
for each record and the second in expectation over a uniform record.
\begin{equation}\label{eq:failure}
 \frac{L^2}{U}\sum_{e\in P}g_e\le x+2
 \quad\text{and}\quad
 \E\mathcal C\le Ah/4.
\end{equation}
Counting shared requests once,
$\sum 2^{-\ell}\le r_0$ in either case. The work outside the
child calls is polynomial in the list size, $L$ and $k$.
\end{lemma}

\para{Eliminating records.}
On failure keep just the records with $\mathcal C>Ah/2$.
At most half survive by \eqref{eq:failure}. To see why the witness
always survives, let $d_e$ of its $m_e$ assigned groups belong to
$I_e$. The witnessing child solution can report the other $m_e-d_e$
on this request, regardless of where the actual prefix came from.
By induction and $x'\le L$,
\[
 L^2g_e\ge x'(m_e-d_e)\ge(x+Ah-\ell_e)m_e-Ld_e .
\]
Assigned groups are distinct, so $\sum d_e\le|\bigcup I_e|$.
Using $m_e/U\le w_e/Q$ yields
\[
 x+2\ \ge\ \frac{L^2}{U}\sum_e g_e
       \ \ge\ x+Ah-\mathcal C .
\]
Hence $\mathcal C\ge Ah-2>Ah/2$ on the witness. Within $O(b)$
rounds we either succeed or exhaust the list, in which case
$U>U_*$. This proves the inductive guarantee subject to
\cref{lem:round}.

\subsection{Total work over the recursion}\label{sec:work}

At any one graph the outgoing calls satisfy
$\sum 2^{-\ell}\le 2^{Ch} k^{1/b}$ for an absolute constant $C$.
For $h\ge q$ this follows from the arc bound. Otherwise use
\cref{lem:round}, $O(b)$ rounds per guess and $O(L\log k)$
guesses. Here $1+\log k\le 2b k^{1/b}$ and $b=2^{2p}\le2^{2h}$.

For the analysis, start with unit mass and pass the fraction
$2^{-Ch-\ell}k^{-1/b}$ to each recursive call. The total mass at any
depth is at most one.
A positive-parameter call has $\sum\ell<AS+A\sum h\le L$
along its descent by \eqref{eq:child}. The depth is at most
$S$, so every such call has mass at least
$2^{-CS-L} k^{-S/b}=(2^b k)^{-O(1)}$. Both the number of calls
and the work per call are therefore polynomial in $2^b$ and $k$.
We list records only for $h<q$ and store each child solution by
reference together with its reported set.

\section{Sharing recursive calls}\label{sec:sharing}

We now construct a round for \cref{lem:round}. Two kinds
of progress must be measured. A large guessed contribution $w_e$
makes a short code for the request important. We spend $w_e$
ticks waiting before that call, so the cost of identifying its
shared prefix is counted once per tick. A large actual gain $g_e$
makes the answer expensive to replace. After the call we spend
time proportional to $g_e$ entering the answer into the history.
These two blocks serve different purposes, since a guess need
have no relation to what a call returns.

A record writes one letter per tick. The letter identifies its
current stage and the rounded total gain so far. Records with
the same current letter may exchange whole histories. The rounded
total ensures that a record cannot give away a large gain in
return for a small one. To bound the groups excluded over many
exchanges, we compare the histories seen at consecutive requests.
Groups newly present in the second history must come from answers
written into the part after the two histories diverge.

\subsection{The cost of changing a history}

For a finite random variable $Y$ write
$\Hh(Y)=\sum_y\Prb(Y=y)\log(1/\Prb(Y=y))$, omitting zero terms.
We write $\Hh_2(u)$ for the entropy of a Bernoulli variable with
mean $u$. Conditional entropy averages over the conditional laws.
At each tick we append one letter to each word. We may then
replace a word by another current word with the same last letter.
An operation must keep identical words identical. Its cost to
a record changing from $w$ to $w'$ at time $t$ is
$t-\lcp(w,w')$, where $\lcp$ is the length of the longest common
prefix. For a uniform record let $W_s$ be the first $s$ letters
of its current word $W$. Use the potential
\[
                      \Phi=\sum_{s=1}^t\Hh(W_s).
\]
An early difference in the history influences many terms of
this sum. Removing it can thus pay for a long suffix change.

\begin{lemma}[Exchanging histories]\label{lem:exchange}
For $m$ records with words of length $t\ge1$ and last letter $Z$,
one can deterministically make replacements of total cost $d_R$
to a uniform record $R$, yielding words $W'$ and potential $\Phi'$ with
\[
 \Phi'+\E d_R\le\Phi
       \quad\text{and}\quad
 \Hh(W'\mid Z)\le 10(1+\log t).
\]
The work is polynomial in $m,t$ and the encoding of the letters.
\end{lemma}

We prove the lemma in \cref{sec:entropy}. Here is how to
use it over $T$ ticks. Suppose there are at most $M_0$ letters
available per tick. After each application,
$\Hh(W)\le K:=\log M_0+10(1+\log T)$ by the entropy chain rule.
Appending the next letter preserves all old prefixes and adds at
most $K+\log M_0$ to $\Phi$. Starting with empty words and
telescoping, the total cost $D_R$ to a uniform record $R$ over all
$T$ ticks satisfies
\begin{equation}\label{eq:changes}
                     \E D_R\le T(K+\log M_0).
\end{equation}

\subsection{Executing a round}

\begin{proof}[Proof of \cref{lem:round}]
Use $T=4Q$ ticks. Start every record with the empty prefix.
Whenever a prefix reaches reward $v_{\min}$, complete it to the sink
by default solutions and stop. In particular, check immediately
after receiving each answer. For a failed round we will verify
that $T$ ticks suffice.

\para{Schedule.}
For each arc $e$ in the original path, first wait $w_e$ ticks.
Request the child at the end of this wait. For a gain of $g_e$
groups, spend a second block of
\[
                  v_e=\max\{1,\ceil{QLg_e/U}\}
\]
ticks entering the answer. Then advance to the next arc. The
counter $J$ sums the durations of all completed second blocks.
Finished records use padding through tick $T$.

At every tick append a letter specifying the arc, the kind of
block, its starting time, its duration and $J$ at its start.
Padding has a separate letter including $J$. Apply
\cref{lem:exchange} before processing requests due at this
tick. A replacement copies the donor's entire actual history,
including any pending answer in a second block. The recipient
keeps its original path, its schedule and its past request data.
This is legal because in a wait both prefixes end at the same
tail. Within a second block both are traversing the same arc
with equal rounded duration and the same earlier counter. They
will end at the same head with the same new counter. Thus the
incoming prefix can continue along the recipient's path.

\para{Calls.}
At the end of a wait, partition its records into cells by their
current words. If a cell has fraction $a$ of \emph{all} records
in the round, set
\[
                      \ell=\ceil{\log(1/a)} .
\]
Ask once for the active groups missed by its common prefix, using
\eqref{eq:child}. Give the answer to the entire cell and store it
in a table indexed by the word at the end of the wait.

Indeed a word determines the actual history. Every prefix of
length $s<t$ of a word at tick $t$ was present just after
exchanges at tick $s$, since we only append letters and copy
existing words. Its last letter tells whether tick $s$ ended
a wait. If so, the prefix identifies the unique cell whose
answer was entered in the table. Reading all earlier entries
reconstructs the current prefix and any pending answer.
Thus no letter needs to specify an answer set.
Summing over the request cells, each record participates in at
most $r_0$ requests, so $\sum 2^{-\ell}\le\sum a\le r_0$,
including when we stop early.

\para{Reward and time.}
At any block boundary the actual prefix has at most $r_0$ arcs.
Its gains add to its reward $v$ since each request excludes
the groups already present. Rounding the durations gives
\[
            \frac{QL}{U}v\le J\le\frac{QL}{U}v+r_0 .
\]
Copying preserves this inequality because the counters agree.
Within a second block it holds for the prospective end counter
and the prefix including the pending answer. At the same time,
$J$ is exactly the sum of the completed $v_e$ on the original
record, even if their answers have since been replaced.

On failure $v<v_{\min}$, so at most $Q(x+1)/L+r_0\le 2Q+r_0$ ticks
are spent entering answers. Waits use at most $Q+r_0$ ticks,
so $T$ suffices. At completion the logged gains obey
\[
 \frac{L^2}{U}\sum_e g_e\le\frac{LJ}{Q}
       \le x+1+\frac{Lr_0}{Q}\le x+2 .
\]

\para{Groups excluded.}
Follow one original record $R$. At two consecutive requests let
its words have lengths $t_0,t_1$ and common prefix length $s$.
Use an empty word and empty group set before the first request.
Any answer block beginning within their common prefix has the
same preceding table entry in both words. Such a block must
have finished in both, since each word ends in a wait. Thus
groups present at the second request but absent at the first
come from answer blocks lying wholly after $s$ in the second
word. They number at most $(t_1-s)U/(LQ)$ by the duration rule.

Appending letters preserves the first $t_0$ letters, and changing
a suffix of length $d$ can destroy at most $d$ of them. Hence
$t_0-s$ is at most the cost of all changes between the two
requests. Summing $t_1-s=(t_1-t_0)+(t_0-s)$ along $R$ gives
\begin{equation}\label{eq:exclude}
                 \frac L U\left|\bigcup_e I_e\right|
                 \le\frac{T+D_R}{Q}.
\end{equation}

\para{Identifying shared calls.}
After exchanges at any tick of a wait, records with the same
word remain together until that wait ends. The letter fixes
the end time, the records append the same letters through the
wait, and an exchange never splits identical words. Thus the
fraction of records with the current word is at most the
fraction in the eventual cell. At each waiting tick we can
bound its final $\ell$ by one plus the negative logarithm of
the current word's frequency. Averaged over all records, counting
zero outside waits, this is at most $1+\Hh(W)\le1+K$. Therefore
\begin{equation}\label{eq:letters}
                    \E\sum_e w_e\ell_e\le T(1+K).
\end{equation}

Together \eqref{eq:changes}, \eqref{eq:exclude} and
\eqref{eq:letters} give
\[
             \E\mathcal C\le\frac{T}{Q}(2+2K+\log M_0)\le Ah/4 .
\]
For the last inequality one may take
$M_0=(2\cdot2^{32h}+1)(T+1)^3$.
Indeed $\log L=27+2p\le16h$, $\log(T+1)\le34h$ and
$\log M_0\le 140h$, so $K\le500h$.
There are polynomially many operations per record and tick by
\cref{lem:exchange}. All rounded quantities, including
$\ell$, use just integer comparisons and arithmetic.
\end{proof}

\section{Paying for the exchanges}\label{sec:entropy}

\begin{proof}[Proof of \cref{lem:exchange}]
Call the records with a given last letter a bucket. The goal
is to limit the uncertainty of the word within its bucket.
For a suffix of length $d$, consider its first $\ceil{d/2}$
letters. Reducing uncertainty in this block helps at least
$d/2$ terms of the potential, enough to pay for changes to
the whole suffix. Taking $d=t,\floor{t/2},\floor{t/4},\ldots$
down to $1$ partitions the word into such blocks.

\para{When to exchange.}
For one block let $X$ and $Y$ be the prefixes of lengths
$t-d$ and $t-\floor{d/2}$. Fix a value $y$ of $Y$ with positive
probability $p_y$ and let $x$ be its prefix of length $t-d$.
In buckets containing $x$ define
\[
 r_z=\Prb(Y=y\mid X=x,Z=z).
\]
If $y$ is rare within a bucket but such buckets provide much
of the total mass at $y$, we can make their choices agree.
For $0<\delta<1$ put
\[
 J_\delta=\{z:0<r_z\le\delta\}\quad\text{and}\quad
 \beta=\Prb(Z\in J_\delta\mid Y=y).
\]
Make an exchange whenever $\beta\ge256\delta$.
We need only test the positive $r_z<1$ as thresholds, since
between them the set $J_\delta$ is constant.

\para{A common choice.}
Draw one uniform number $U_0$ in $[0,1]$ for all buckets.
For each $z\in J_\delta$ act only on its records with prefix
$x$. If $U_0\le r_z$, keep those with prefix $y$ and replace
all the others by copies of a single uniformly chosen kept
word, sampled by record. Otherwise keep the complement of $y$
within $x$ and replace all records at $y$ by copies of a
uniformly chosen record from that complement. Both possible
donor sets are nonempty. Identical words always stay together.

Within $x$ in each affected bucket, the expected word law given
the chosen side is the original conditional law on that side.
The two sides are chosen with their original probabilities,
so the mean word distribution is unchanged. The expected fraction
of records moved is
\[
 \sum_{z\in J_\delta}2\Prb(X=x,Z=z)r_z(1-r_z)
                   \le 2p_y\beta .
\]
All changed words retain $x$, so the expected cost per record
is at most $2dp_y\beta$.

\para{Why the potential pays.}
Let $F$ record the interval of $U_0$ cut out by the thresholds
and $\delta$, and the donor choices. Choose a uniform record
independently of $F$ and write $W'$ for its new word. For
each prefix length $s$, the expected decrease of the entropy
term is
\[
 \Hh(W_s)-\Hh(W'_s\mid F)=\Hh(W'_s)-\Hh(W'_s\mid F).
\]
The equality uses preservation of the mean law. The difference
is nonnegative and cannot increase on replacing either variable
by a function of it. Indeed the entropy chain rule, obtained
by expanding the sums, makes this difference symmetric in
$W'_s,F$, and conditioning on less information increases
conditional entropy by concavity.

For $s\ge |y|$ retain only the events $\mathcal Y$ that the new word
begins with $y$ and $\mathcal U$ that $U_0\le\delta$. We have
$\Prb(\mathcal Y)=p_y$, $\Prb(\mathcal U)=\delta$ and
$\Prb(\mathcal U\mid \mathcal Y)\ge\beta$, since the mass at $y$ contributed by
$J_\delta$ can occur only on $\mathcal U$. The entropy difference for
these indicators is the average, over $\mathcal Y$ and its complement,
of the binary relative entropy
\[
 d_2(u,\delta)=u\log\frac u\delta
                 +(1-u)\log\frac{1-u}{1-\delta}
\]
with $u$ the corresponding conditional probability of $\mathcal U$.
This follows by expanding $\Hh_2(\delta)$ and subtracting
the average conditional binary entropy, omitting zero terms.
The function is convex in $u$ with minimum zero
at $\delta$. Keeping just the term for $\mathcal Y$ gives a decrease of
at least
\[
 p_y d_2(\beta,\delta)
 \ \ge\ p_y\beta\bigl(\log(\beta/\delta)-\log e\bigr)
 \ >\ 6p_y\beta ,
\]
using $(1-\beta)\ln(1-\beta)\ge-\beta$.
At least $d/2$ prefix lengths contribute, so the expected
decrease exceeds $3dp_y\beta$, more than the expected cost.

\para{Exact deterministic choice.}
Use one common second uniform number to choose the donor by
rank in each kept list. This preserves all the marginals used
above. Enumerate the intervals of $U_0$ and, for each, the union
of the donor rank breakpoints for the second number. This
gives polynomially many outcomes. Choose one minimizing the
new potential plus mean cost. Comparisons are exact. If $n_{s,u}$
records have new prefix $u$ of length $s$ and the total cost
over the $m$ records is $D'$, this amounts to maximizing
\[
                 2^{-D'}\prod_{s,u:\ n_{s,u}>0}
                         n_{s,u}^{\,n_{s,u}},
\]
since $m\Phi'=tm\log m-\sum_{s,u}n_{s,u}\log n_{s,u}$ for
the new list. These rationals have $O(tm\log m)$ bits.

Each exchange removes at least one distinct word and introduces
none. Repeat until no test succeeds. For any block and $y$,
the stopping condition gives, for $v\ge0$,
\[
 \Prb\bigl(\log(1/r_Z)>v\mid Y=y\bigr)
       \le\min\{1,256\cdot2^{-v}\}.
\]
Integrating bounds the conditional mean by $8+\log e<10$.
Averaging over $y$ yields $\Hh(Y\mid X,Z)\le10$.
The chain rule over the blocks gives
$\Hh(W\mid Z)\le10(1+\log t)$. The cost bound follows by
summing the potential decreases.
\end{proof}

\clearpage
\part{Directed Steiner Tree and its time--approximation tradeoff}\label{part:dst}
\section{Encoding choices in a directed graph}\label{master}

We reduce a search problem to reaching many terminals at low cost.
A witness consists of one choice at each of $h$ stages. Encoding a
choice in several ways allows different decisions to lead to the
same state. The difficulty is to rule out a cheap solution that
makes incompatible decisions on different branches and reuses
their common suffixes. Our bound will apply to every selected
subgraph, even one reaching only a fraction of the terminals.

\subsection{Local encodings, responses and tests}

Fix integers $h\ge1$, $F\ge2$ and an error bound $\delta\ge0$.
The choices at stage $i$ form a finite set $V_i$. A predicate on
sequences $v=(v_1,\ldots,v_h)$ specifies which sequences are
witnesses. Each $v_i$ permits a set $Z_i(v_i)$ of exactly $F$
distinct encodings in a common finite universe $\mathcal Z$.
These sets may overlap. Let $\mathcal W$ be an output alphabet
of size $F$.

There is a finite nonempty set $\mathcal C$ of tests. A test
$c$ has a finite set $\mathcal R(c)$ of accepted responses.
Each $b\in\mathcal R(c)$ specifies public maps
\[
             P_{i,c,b}\colon\mathcal Z\longrightarrow\mathcal W
                 \qquad (1\le i\le h).
\]
A map sees the encoding alone. Only the analysis compares the
response with the choices that produced the encodings. The
comparisons obey three requirements.
\begin{enumerate}
\item For every witness $v$ and test $c$, some accepted response
induces bijections from $Z_i(v_i)$ to $\mathcal W$ simultaneously
for all $i$.
\item On any sequence of choices, an accepted response either
receives a first flag at a stage $i$ or remains unflagged. Whether
the first flag occurs at $i$ depends only on $c,b$ and $v_1,\ldots,v_i$.
\item On every nonwitness, the expected number of unflagged
accepted responses to a uniform test is at most $\delta$.
\end{enumerate}

A flag must also limit how many outputs are possible at that
decision. Fix $c$ and the choices through $i$. Let $\mathcal P_i$
be the set of distinct prefixes $(P_{1,c,b},\ldots,P_{i,c,b})$
over responses first flagged at $i$. We require
\begin{equation}\label{flag}
       \sum_{(P_1,\ldots,P_i)\in\mathcal P_i}
                   \frac{|P_i(Z_i(v_i))|}{F}\le\delta .
\end{equation}
A prefix contributes only once, even if it has many possible
completions. This distinction will be essential for the polynomial
test in \cref{curves}. We allow different uniform bounds $\eta_0$
in requirement~3 and $\eta_1$ in~\eqref{flag}. We can always take
$\eta_0=\eta_1=\delta$.

\subsection{The graph and the coverage bound}

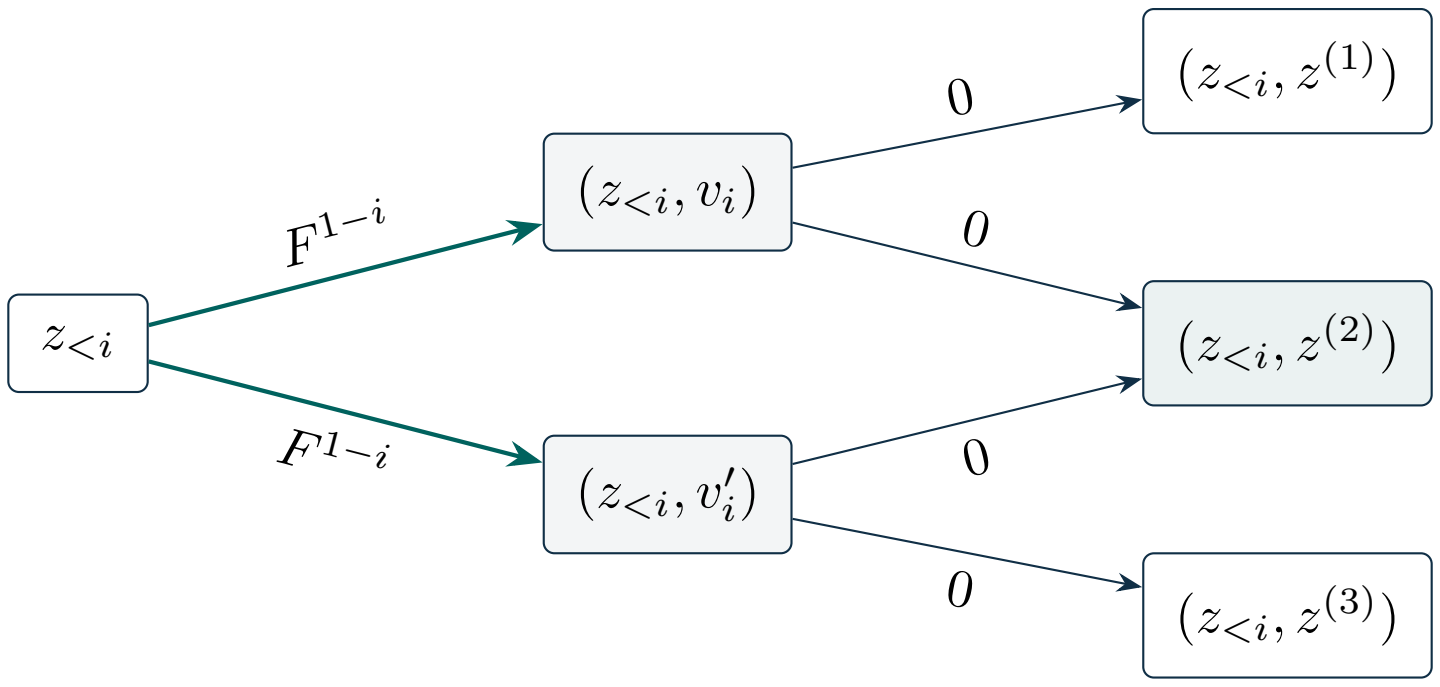
\begin{figure}[tbp]
\centering
\begin{tikzpicture}[>=Stealth,every node/.style={font=\small},
  state/.style={draw=ink,rounded corners=2pt,fill=white,inner sep=6pt},
  decision/.style={draw=ink,rounded corners=2pt,fill=ink!5,inner sep=6pt},
  paid/.style={->,thick,draw=teal},free/.style={->,draw=ink}]
  \node[state] (start) at (0,0) {$z_{<i}$};
  \node[decision] (first) at (3.9,1.0) {$(z_{<i},v_i)$};
  \node[decision] (second) at (3.9,-1.0) {$(z_{<i},v'_i)$};
  \node[state] (a) at (8,1.8) {$(z_{<i},z^{(1)})$};
  \node[state,fill=teal!8] (b) at (8,0) {$(z_{<i},z^{(2)})$};
  \node[state] (c) at (8,-1.8) {$(z_{<i},z^{(3)})$};
  \draw[paid] (start) -- node[above,sloped] {$F^{1-i}$} (first);
  \draw[paid] (start) -- node[below,sloped] {$F^{1-i}$} (second);
  \draw[free] (first) -- node[above,sloped] {$0$} (a);
  \draw[free] (first) -- node[above,sloped] {$0$} (b);
  \draw[free] (second) -- node[below,sloped] {$0$} (b);
  \draw[free] (second) -- node[below,sloped] {$0$} (c);
\end{tikzpicture}
\caption{Two decisions with $F=2$. Both permit $z^{(2)}$, so the
two histories can use the same continuation from the middle state.}
\label{fig:branching}
\end{figure}

A state records a prefix of encodings. Start with the empty tuple
at the root and include all states $z_{\le i}\in\mathcal Z^i$
after stage $i$, whether reachable or not. For each state
$z_{<i}=(z_1,\ldots,z_{i-1})$ and choice $v_i\in V_i$,
add a distinct decision vertex and the following arcs, labeled
by their normalized costs.
\[
 z_{<i}\ \xrightarrow{\ F^{1-i}\ }\ (z_{<i},v_i)\
 \xrightarrow[\ z_i\in Z_i(v_i)\ ]{\ 0\ }\ (z_{<i},z_i).
\]
The first arc pays for the choice. All $F$ extensions are then
free. Vertices carry their type and layer, so the intermediate
decision is distinct from every state. \Cref{fig:branching}
shows how the next state can forget which decision produced it.

There is a terminal for every $(c,t)\in\mathcal C\times\mathcal W^h$.
Join a final state $z$ to $(c,t)$ by a free arc precisely when
some $b\in\mathcal R(c)$ satisfies
\begin{equation}\label{public}
                         t_i=P_{i,c,b}(z_i)\qquad(1\le i\le h).
\end{equation}
We call these vertices and arcs \emph{ordinary}. To make every
instance feasible, add a private path from the root to each
terminal, with new internal vertices in all intervening layers.
Its first transition at stage $i$ costs $F^{1-i}$ and all its
other arcs are free. In particular each private path costs at
least one.

\begin{theorem}[Counting at a decision]\label{counting}
Put $k=|\mathcal C|F^h$ and $\Lambda=\max\{1/k,\eta_0+\eta_1\}$.
\begin{enumerate}
\item A witness gives a tree spanning all terminals at cost $h$.
\item A subgraph of cost $C$ reaching a fraction $f>\Lambda C$
of the terminals contains a witness on an ordinary path from the
root to a final state. Pruning and testing at most one history
per final state suffice for recovery.
\end{enumerate}
In particular, when $\delta\ge1/k$, it suffices that $f>2\delta C$.
\end{theorem}

\begin{proof}
\emph{Realizing a witness.}
Follow its choice at every reached state and take all $F$
continuations. The $F^{i-1}$ decisions at stage $i$ cost one
in total. The final states form the Cartesian product of the
allowed encoding sets. For each test use one bijective response
at \emph{every} such state. The product map is bijective, so
each terminal receives exactly one arc. Every selected arc lies
on a terminal path and the resulting graph is an arborescence.

\emph{Fixing the histories.}
For the converse, delete unreachable vertices. At every reached
internal vertex keep just one entering arc, retaining all selected
terminal arcs from reached vertices. Induction over the layers
shows that reachability is unchanged. Pruning at a merge can
change the choices leading to a final state, but its tuple of
encodings is unchanged. Every response certifying an outgoing
arc still satisfies~\eqref{public}.

Write $C_{\mathrm{ord}}$ and $C_{\mathrm{priv}}$ for the original
costs on ordinary arcs and on private paths. Let $D_i$ count
retained ordinary decisions at stage $i$ and $D_{h+1}$ the reached
ordinary final states. Charging each decision to its incoming arc
and each final state to its last decision gives
\begin{equation}\label{charged}
 C_{\mathrm{ord}}+C_{\mathrm{priv}}=C,\qquad
 \sum_{i=1}^h D_i F^{1-i}\le C_{\mathrm{ord}},\qquad
 D_{h+1}\le F D_h .
\end{equation}
Inspect the unique history at each reached final state. Suppose
none is a witness. To upper-bound coverage, allow every accepted
response at these states, even if its terminal arc was omitted.

\emph{Flagged responses.}
Fix a test $c$ and a retained decision at stage $i$. Its history
fixes both $z_{<i}$ and the choices through $v_i$. The output
tuples certified by responses first flagged here lie in the union,
over $(P_1,\ldots,P_i)\in\mathcal P_i$, of the sets
\[
 \{(P_1(z_1),\ldots,P_{i-1}(z_{i-1}))\}
        \times P_i(Z_i(v_i))\times\mathcal W^{h-i}.
\]
For $i=1$ the first factor is the singleton containing the
empty tuple. The last factor allows arbitrary suffixes, including
all possible choices on later branches. By~\eqref{flag}, the
union contains at most $\eta_1F^{h-i+1}$ tuples. Summing over
decisions and tests and dividing by $k$ charges a fraction at most
$\eta_1\sum_i D_i F^{1-i}$.

\emph{Unflagged responses.}
At a reached final state $z$, let $N_z(c)$ count accepted
responses unflagged on its retained history. The history is fixed
independently of $c$, so requirement~3 gives
$\sum_{c\in\mathcal C}N_z(c)\le|\mathcal C|\eta_0$.
We average over all tests, including those for which the subgraph
reaches no terminal from $z$. Each response specifies just one
output tuple at $z$, giving fraction at most $\eta_0 D_{h+1}/F^h$
over all final states.

\emph{Combining the counts.}
Any remaining terminal needs its own private path of cost at
least one. Even allowing overlaps, \eqref{charged} gives
\begin{align*}
 f &\le \eta_1\sum_i D_i F^{1-i}
              +\eta_0 D_{h+1}/F^h+C_{\mathrm{priv}}/k\\
   &\le(\eta_1+\eta_0)C_{\mathrm{ord}}+C_{\mathrm{priv}}/k
     \le\Lambda C .
\end{align*}
Thus $f>\Lambda C$ forces a witnessing history for \emph{any}
retained parents. Extraction never needs the responses certifying
the final arcs.
\end{proof}

\para{Sharpness of the constant two.}
For any $m\ge2$ take $h=1$, $F=m$ and
$\mathcal C=\mathcal W=[m]$. There are two choices
$a\in\{0,1\}$ with disjoint encoding sets $Z_1(a)=\{a\}\times[m]$.
Only choice one witnesses. Each test $c$ has one accepted
response, mapping $(a,x)$ to $x$ if $a=1$ or $c=1$ and to $1$
otherwise. Flag precisely when $a=0$ and $c\ne1$. Choice one
always gives a bijection. On choice zero the mean unflagged count
and each flagged image fraction are both $\delta=1/m$. Taking
only choice zero and its free continuations costs one and reaches
$m$ terminals for test one and one for each other test. The
fraction $2\delta-\delta^2$ tends to twice $\delta$ in relative
terms. Deleting choice one even removes all witnesses from the
instance.

\subsection{Unit costs and degree three}\label{units}

The normalized graph has $2h+1$ transitions. Scaling by $F^{h-1}$
turns each stage-$i$ charge into the integer $F^{h-i}$.
For unit costs we must also account for the arcs used to control
the degree. We make each payment large enough to absorb the
entire cost of this routing.

\begin{lemma}\label{bounded}
Let $N_0$ count vertices of the explicit normalized graph after
removing duplicate arcs. In time polynomial in $N_0$ one can
construct a unit-cost layered graph of maximum total degree three
with the same number of terminals, all reachable in its last layer,
and an integer $S$ with the following properties.
\begin{enumerate}
\item If a witness exists, $\OPT\le S(h+1)$.
\item A subgraph reaching a fraction $f>0$ at cost less than
$Sf/\Lambda$ yields a witness as in \cref{counting}. When
$\delta\ge1/k$, either $Sf/(2\delta)$ or the more conservative
$Sf/(3\delta)$ suffices as a threshold.
\end{enumerate}
\end{lemma}

\begin{proof}
At each vertex use two complete binary trees of depth
$a=\ceil{\log(2N_0)}$, one directed toward its root for incoming
arcs and one away from its root for outgoing arcs. Join the first
root to the second by an arc. Omit the incoming tree and join
at the original root, and the outgoing trees and joins in the
last layer. The remaining roots there serve as the new root
and terminals. At each end of an original arc assign a distinct
leaf, called its port. Simplicity guarantees enough ports.

Let $N_1$ be the total number of tree vertices. Put
$S=(N_1+N_0^2)F^{h-1}$. Replace every original arc of cost $p$
by a private chain of $1+Sp$ unit arcs between its ports. The
tree arcs and joins also have cost one. Total degree is at most
three, including at tree roots. Within each original transition
the chains have the same length, so the graph remains layered.
As $F^h\le k\le N_0$, all lengths and sizes are polynomial in $N_0$.

Expanding a witness tree costs at most
$Sh+N_0^2+N_1\le S(h+1)$. There is one extra unit per chain,
and the port trees with their joins form a forest. Conversely,
retain the union of one root path per reached terminal. Every
remaining chain is traversed in full. Project the traversal
through the trees at a vertex to a visit to that vertex.
Each distinct projected arc of normalized cost $p$ requires
its own chain of at least $Sp$ arcs, regardless of how many paths
share it. Thus the projection costs at most the unit cost divided
by $S$, and \cref{counting} applies.
\end{proof}

\section{A polynomial reduction from Clique}\label{cliquep}

Let the input be a loopless undirected graph on $N$ vertices and
a requested clique size $3\le q\le N$. Each stage will choose
an edge for a pair of clique positions. The test compares the
different copies of a vertex used at one position. We arrange
a gap whose exponent decreases with $q$, while the exponent in
the construction time stays absolute. We use the reduction for
sufficiently large $N$ as a function of $q$ and solve the remaining
instances by exhaustive search.

\subsection{An image test for one bit}\label{matrix}

A binary $d_0\times d_0$ matrix $S$ permits the encodings
\[
               Z(S)=\{(x,Sx):x\in\F_2^{d_0}\}.
\]
A claim $S_{uv}=\beta$ specifies a map on all pairs of
$d_0$-vectors. On input $(x,y)$ return $x$ with coordinate $v$
replaced by $y_u+(1-\beta)x_v$. On the allowed pairs the new
coordinate is
\[
               \sum_{\ell\ne v} S_{u\ell}x_\ell
                       +(S_{uv}+1-\beta)x_v .
\]
Fix the other coordinates. This coordinate takes both values
for a true claim and one value for a false claim. Thus the map
is bijective on $Z(S)$ in the first case and halves the image
in the second. It needs no access to $S$.

\subsection{Tests of agreement}

Use one stage per pair of positions $a<a'$ in $[q]$. A choice
places the endpoints of an input edge in these positions, in
either order. A witness uses the same vertex throughout at
each position. The vertices are distinct and form a clique,
since all pairs occur and there are no loops.

We divide the name of a vertex into $w$ square blocks, sample
one entry per block and repeat the image test $R$ times on
that entry. The parameters balance the cost of retaining all
these encodings against the number of possible responses. Put
\[
 L=\ceil{\log N},\quad h=\binom q2,\quad
 \lambda=\frac1{16(q+5)},\quad R=32hq(q+5),\quad d_0=hR .
\]
Assume $L\ge d_0^2$. Set $w=\ceil{16L/d_0^2}$ and $m=wd_0^2$.
The rounding adds at most $L$ bits, so $16L\le m\le17L$.
Since $d_0\le32q^6$ for $q\ge3$,
\begin{equation}\label{clwidth}
                          w\ge L/(64q^{12}).
\end{equation}

Give the vertices $m$-bit names of pairwise Hamming distance at
least $m/4$. Greedy selection can scan all $2^m=N^{O(1)}$ words.
Each selected name excludes at most
\[
 \sum_{\ell\le m/4}\binom m\ell
     \le 3^{m/4}(1+1/3)^m\le 2^{7m/8}
\]
words, by weighting the summands by $3^{m/4-\ell}\ge1$.
This leaves enough choices since $N<2^{m/8}$.

Read each name as $w$ binary matrices of side $d_0$.
A uniform test selects an entry independently in each block,
using that entry for every vertex and stage. All responses
$b\in\{0,1\}^{q\times w}$ are accepted. The same claimed bit
for a position and block applies to every stage using that
position. Count an error for each false endpoint bit at a
stage in a block.

\begin{lemma}\label{fewcl}
For a fixed nonwitnessing sequence, the expected number of
responses with fewer than $\lambda w$ errors in total is at
most $2^{-w/8}$ under a uniform test.
\end{lemma}

\begin{proof}
Fix two different vertices used at one position. Let $\delta_\ell$
be the fraction of entries where their names differ in block
$\ell$. Then $\sum_\ell\delta_\ell\ge w/4$. In each block at
most one setting of the $q$ bits is error-free, since every
position occurs. Even this setting is impossible when the two
sampled bits differ.

Give an error-free setting weight one and each other setting
weight $\sigma=2^{-q-5}$. Let $a(c,b)$ count blocks with an
error. Independence across blocks and the arithmetic--geometric
mean inequality give
\begin{align*}
 \E_c\sum_b \sigma^{a(c,b)}
 &\le \prod_{\ell=1}^w (1-\delta_\ell+2^q\sigma)\\
 &\le (1-1/4+1/32)^w=(25/32)^w\le2^{-w/4}.
\end{align*}
Each response under consideration contributes at least
$\sigma^{\lambda w}=2^{-w/16}$. Their expected number is
therefore at most $2^{-3w/16}\le2^{-w/8}$.
\end{proof}

\subsection{Parameters of the graph}

For each endpoint in each block take $R$ separate copies of the
matrix encoding. The stage encoding is a tuple of $2wR$ pairs,
so $F=2^{2d_0wR}$ and $|\mathcal Z|=F^2$. Apply the public map
of \cref{matrix} to every copy for the selected entry and claimed
bit. A clique gives a truthful response at all stages. With $e_i$
errors at stage $i$ the product image has size $F2^{-R e_i}$.

Flag the first stage with $e_i\ge\lambda w/h$. As $R\lambda/h=2q$,
even counting all $2^{qw}$ responses separately gives a total
image fraction at most $2^{qw}2^{-2qw}\le2^{-w/8}$ in~\eqref{flag}.
Without a flag there are fewer than $\lambda w$ errors in total.
Thus \cref{fewcl} gives the other bound for $\delta=2^{-w/8}$.

The choice $d_0=hR$ makes $h\log F=2hd_0wR=2m$. There are
at most $2^{4m}$ states per layer, $N^2$ decisions per state
and $F$ continuations per decision. The numbers of tests and
responses are $(d_0^2)^w$ and $2^{qw}$, each at most $2^m$.
Enumerate states, tests and responses to generate terminal arcs,
then add $2h$ private vertices per terminal. Since
$k\ge F^h=2^{2m}$, we have $\delta\ge1/k$ and $n\ge N$ even
before conversion to unit costs. Including \cref{bounded}, this
takes polynomial time and gives $N\le n\le N^a$ for an effective
absolute constant $a$.

Write $\omega$ for the clique number of the input graph. In the
unit-cost instance we have
\begin{equation}\label{clgap}
 \omega\ge q\ \Longrightarrow\ \OPT\le S(h+1)
 \quad\text{and}\quad
 \omega<q\ \Longrightarrow\ \OPT\ge S\,2^{w/8}/3 .
\end{equation}
In fact any solution below the second threshold yields a clique.
The same bounds hold on the normalized graph scaled to integral
costs, with $F^{h-1}$ in place of $S$.

\subsection{The parameterized consequence}

\begin{proof}[Proof of \cref{fptmain}]
Choose $b=\ceil{4096a q^{12}}$. For $N\ge t(b)$ as in
\cref{eff} and $L\ge d_0^2$, effectivity and~\eqref{clwidth} give
\[
            \log\rho(n)\le aL/b\le w/64 .
\]
Once $w\ge128(h+1)$, even a factor $2^{w/32}$ leaves the two
cases of~\eqref{clgap} separated. Run the approximation and
inspect the histories as in \cref{counting}. Accept only upon
finding an actual $q$-clique. A successful run on a positive
instance finds one, giving one-sided error in the randomized case.

If a size condition fails then $N<t(b)$, $L<d_0^2$ or
$L<64q^{12}\cdot128(h+1)$. These are computable cutoffs in
$q$ alone, so exhaustive search there keeps the total time
$f_0(q)N^{O(1)}$ for a computable $f_0$. The deterministic
conclusion follows from $\mathsf{W[1]}$-completeness of
parameterized Clique~\cite{marx}.

The integral-cost graph has $H=2h+1=q(q-1)+1$ transitions.
The factor $f(H)$ in time is absorbed into $f_0(q)$. Increase
the cutoff to ensure $\log g(H)\le w/64$. Then
$g(H)\rho(n)\le2^{w/32}$ and the same extraction works.
\end{proof}

Effectivity makes the cutoff uniform in $q$. Without it, an
$n^{o(1)}$ approximation still gives an absolute $a'$ such that
for every fixed $q$ some Clique algorithm runs in
$O_q(N^{a'})$ time, with a separate hardwired cutoff for each $q$.

\para{One quasipolynomial source problem.}
Take $N=2^L$ and $q=\ceil{L^{1/32}}$. Enumeration takes
$2^{O(L^{33/32})}$ time. Now $d_0^2=O(L^{3/8})$ and
$w=\Omega(L^{5/8})$, so a polynomial-time $2^{O(\sqrt{\log n})}$
approximation would solve this Clique problem in polynomial
time without any effectivity convention.

For comparison, reduce $s$-clause 3-SAT to this problem by
taking $L=\ceil{(8s)^{32/33}}$. Split the clauses as evenly as
possible into $q$ groups. Create one vertex per satisfying
assignment to the variables of each group and join consistent
assignments from different groups. For large $s$ the number
of vertices is at most $q2^{3\ceil{s/q}}\le2^L$, since $qL\ge8s$.
Pad with isolated vertices. A $q$-clique is equivalent to a
satisfying assignment. This reduction takes $2^{O(s^{32/33})}$
time. The direct reduction below improves the exponent for this
target to $2/3+o(1)$ and gives the full tradeoff.

\section{A direct reduction from 3-SAT}\label{curves}

The Clique construction uses a separate stage for each pair of
positions. To obtain the full time tradeoff we need only one
stage per clause group, with a single test checking all agreements.
We express consistency as a polynomial identity. Restricting the
identity to a curve makes a response short, yet forces a false
response to disagree at many evaluations.

\subsection{Consistency as a polynomial identity}\label{agreement}

Take $s\ge1$ clauses of at most three literals each, and index
the variables among the at most $3s$ occurrences. Partition the
clauses into $1\le h\le s$ nonempty groups of size at most
$\ceil{s/h}$. A choice in group $i$ assigns one bit per occurrence
and satisfies each of its clauses after applying the literal
signs. Repeated occurrences need not agree even within a group.
There are at most $2^{3\ceil{s/h}}$ choices. A group containing
an empty clause has none, in which case only private paths can
reach terminals.

Order the occurrences of each variable and link consecutive ones.
The fewer than $3s$ links suffice to enforce consistency. To give
each link its own monomial, put
\[
 L=\ceil{\log(4s)},\quad Q=2^L,\quad d=\ceil{L^{1/3}},\quad
 b=\ceil{(4s)^{1/d}},\quad D=db .
\]
Use $d$ indeterminates over $\F_Q$. Individual exponents below
$b$ give $b^d\ge4s$ monomials of total degree below $D$, with
$\log D=O(L^{2/3})$. Assign distinct monomials $m_e$ to the
links $e$.

For a choice in group $i$, form $P_i$ by adding, for each of
its occurrences, the chosen bit times $m_e$ for every incident
link $e$. In $P=\sum_{i=1}^h P_i$ the coefficient of $m_e$ is
the exclusive OR of the two endpoint bits, even if both endpoints
are in the same group. Thus $P=0$ formally exactly when these
choices give a satisfying assignment.

Use an $L$-bit polynomial basis for the field. We can find an
irreducible polynomial by enumerating monic binary polynomials
of degree $L$ and testing divisibility by all monic polynomials
of degrees $1$ through $\floor{L/2}$. Existence of finite fields
guarantees success, and both construction and field arithmetic
take polynomial time in $s$.

\subsection{Testing the identity on a curve}\label{test}

For an integer $U\ge1$ with $W=2DU\le Q$, fix distinct
$\alpha_1,\ldots,\alpha_W\in\F_Q$. A test $c$ is an ordered
list of $U$ points of $\F_Q^d$, with repetitions allowed.
Interpolate a curve $g_c:\F_Q\to\F_Q^d$ of coordinate degrees
below $U$ that takes $\alpha_1,\ldots,\alpha_U$ to these points
in order. There are $Q^{dU}$ tests.

The truthful answer of group $i$ is $p_{i,c}=P_i\circ g_c$,
of degree at most $(D-1)(U-1)<DU=W/2$ when nonzero. A response
consists of polynomials $a_1,\ldots,a_h$ of degree below $W/2$,
including the zero polynomial. There are $Q^{W/2}$ possibilities
per group. Accept when $\sum_i a_i=0$ formally.

\begin{lemma}\label{curve}
For fixed inconsistent choices, a uniform test accepts the
truthful response with probability at most $(D/Q)^U\le2^{-U}$.
For every test and choice, a false $a_i$ differs from $p_{i,c}$
on more than $W/2$ of the $W$ parameters.
\end{lemma}

\begin{proof}
A nonzero polynomial of total degree at most $D$ vanishes at
a uniform point with probability at most $D/Q$. Indeed, if its
degree in the last variable is $j$, its leading coefficient has
degree at most $D-j$ and vanishes with probability at most
$(D-j)/Q$ by induction. Otherwise there are at most $j$ roots
in the last variable. The univariate root bound starts the induction.

Truthful acceptance implies $P\circ g_c=0$, so the nonzero $P$
vanishes at all $U$ sampled points. Only these points need to be
independent. Since $2DU\le Q$, the probability is at most
$(D/Q)^U\le2^{-U}$. For a false answer, $a_i-p_{i,c}$ is nonzero
of degree below $W/2$, so it has fewer than $W/2$ roots.
\end{proof}

\subsection{Short local encodings}\label{stage}

We will test individual bits of the table of evaluations of $P_i$.
The matrix construction in \cref{matrix} takes $O(\sqrt M)$ bits
per encoding of an $M$-bit table. Here we need $M^{o(1)}$ bits.
\Cref{app} proves the next lemma using matching vectors and the
two-server retrieval method of Dvir and Gopi~\cite{p18-dg}.

\begin{lemma}\label{record}
For binary words $y$ of length $M\ge4$, there is a universe
$\mathcal Z_0$ and an output set $\mathcal X$ of size $F_0\ge2$.
Each word permits $F_0$ distinct encodings
$Z(y)\subseteq\mathcal Z_0$. For every index $j$ and proposed
bit $\beta$ a map $P_{j,\beta}:\mathcal Z_0\to\mathcal X$
independent of $y$ satisfies
\[
 |P_{j,\beta}(Z(y))|=
  \begin{cases}
     F_0 & \beta=y_j,\\
     F_0/2 & \beta\ne y_j .
  \end{cases}
\]
The bit length $\ell=\ceil{\log|\mathcal Z_0|}$ is at most
$2^{O(\sqrt{\log M\,\log\log M})}$. An unqueried map gives a
bijection on every $Z(y)$. Enumeration and map evaluation take
polynomial time in $M$ per encoding.
\end{lemma}

Let $y_i$ list the $L$-bit evaluations of $P_i$ on $\F_Q^d$.
Then $M=LQ^d$ and $\log M=O(L^{4/3})$, so \cref{record} gives
$\ell\le 2^{O(L^{2/3}\log L)}=s^{o(1)}$. Even polynomial work
in $M$ adds only $O(L^{4/3})$ to the logarithm of the running time.

Use one stage per group. Repeat each of the $WL$ queried bits
$R=4L$ times on independent encoding coordinates. With $J=WLR$,
the sets are
\[
 Z_i(v_i)=Z(y_i)^J,\quad \mathcal Z=\mathcal Z_0^J,\quad
 \mathcal W=\mathcal X^J,\quad F=F_0^J .
\]
The allowed tuples are fixed before any test. On coordinate
$(j,\ell',a)\in[W]\times[L]\times[R]$, query bit $\ell'$ at the
table address $g_c(\alpha_j)$ and claim bit $\ell'$ of
$a_i(\alpha_j)$. The product map $\pi_{c,a_i}$ uses only the
test and the claimed polynomial.

If the evaluations of $a_i$ and $p_{i,c}$ differ in $e$ of their
$WL$ bits, the product image has exactly $F2^{-Re}$ elements.
Even a constant curve uses different encoding coordinates for
all $W$ visits to the same address. Hence a truthful answer
gives a bijection and, by \cref{curve}, a false answer has
$e>W/2$ and image fraction at most $2^{-2LW}$.

\subsection{Counting false restrictions}

Flag the first stage with $a_i\ne p_{i,c}$. Fix the test and the
choices through $i$. Every response first flagged there has the
same truthful earlier polynomials. Hence $a_i$ alone determines
its map prefix. However many suffixes satisfy the formal sum
condition, the left side of~\eqref{flag} is at most
\[
                    \eta_1=Q^{W/2}2^{-2LW}=Q^{-3DU}.
\]
On a nonwitness, the only possible unflagged response is the
truthful one, accepted with probability at most $\eta_0=(D/Q)^U$.
On a witness the truthful response is always accepted and all
maps are bijections. Since $k=Q^{dU}F^h$ gives $1/k\le Q^{-dU}
\le\eta_0$, we can use
\[
 \Lambda=(D/Q)^U+Q^{-3DU}\le 2(D/Q)^U\le 2^{1-U}
\]
in \cref{counting}. Both individual errors also satisfy the
common bound $\delta=2^{-U}$.

\begin{theorem}[Two parameters for 3-SAT]\label{satred}
For $s$ clauses and integers $1\le h\le s$, $1\le U\le Q/(2D)$,
there is a deterministic construction of a unit-cost instance as
in \cref{bounded}, with budget $K=S(h+1)$ and construction time
$T_0$. For a uniform $E(s)=2^{O(L^{2/3}\log L)}=s^{o(1)}$,
\begin{equation}\label{satbounds}
 \log k\le hU E(s)
 \quad\text{and}\quad
 \max\{\log n,\log T_0\}\le O(s/h)+hU E(s).
\end{equation}
A satisfiable formula gives $\OPT\le K$. From a subgraph reaching
fraction $f>0$ at cost strictly below
\[
              \frac{fK}{(h+1)\big((D/Q)^U+Q^{-3DU}\big)}
\]
one can recover a satisfying assignment in deterministic time
polynomial in the construction size. For an unsatisfiable formula
this expression lower-bounds the cost of every subgraph reaching
that fraction.
\end{theorem}

\begin{proof}
A satisfying assignment supplies a witness. Conversely, the
threshold is $Sf/\Lambda$ in \cref{bounded}. Store the local
occurrence bits with each decision. For each history recovered
after pruning, check all the links and verify the induced
assignment against the clauses. Below the threshold at least
one history passes by \cref{counting}.

\emph{Size and uniform construction.}
Only the graph size pays for enumerating a local choice. The
terminal set depends just on the tests and output tuples, so
\[
           \log k=dUL+hJ\log F_0\le dUL+hJ\ell .
\]
A layer has at most $2^{hJ\ell}$ states, with at most
$2^{3\ceil{s/h}}$ choices per state and $F\le2^{J\ell}$
continuations per choice. At each final state enumerate the
$Q^{dU}$ tests and at most $Q^{hDU}$ response tuples per test.
Check the sum condition, evaluate the maps and suppress duplicate
arcs. This never enumerates a sequence of choices at a final
state. Private paths add $2h$ internal vertices per terminal.

Computing a local table by direct evaluation on $Q^d$ points
takes polynomial time in $M,s$. \Cref{app} enumerates the
universe by its fields and computes an allowed encoding from
an address in polynomial time in $M$. As $J=8DUL^2$ and
$2DU\le Q$, interpolation, encoding evaluation and indexing
take polynomial work in $M,s$ per tuple. Before the unit
conversion the logarithm of the work is bounded by
\[
          O(s/h+hJ\ell+dUL+hDUL+\log M+\log(2s)).
\]
Costs and indices have polynomial bit length in $s$. The unit
conversion raises size to at most a fixed power and preserves
$k$. A sufficiently large absolute constant times
$DL^2\ell+dL+\log M+L$ therefore suffices for $E(s)$, uniformly
over $h,U$.
\end{proof}

Since $\Lambda\le2(D/Q)^U$, the recovery threshold is at least
\[
        \frac{fK}{2(h+1)}(Q/D)^U\ge\frac{fK\,2^U}{2(h+1)} .
\]
For a common sufficient condition across reductions we will
often use the weaker threshold $fK\,2^U/(3(h+1))$.

\section{The time--approximation product}\label{product}

The reduction has two controls. Increasing $h$ shortens the list
of choices at each stage but increases the terminal count.
Increasing $U$ raises both the gap and the terminal count.
We want the largest gap for which the approximation still finishes
within a given time. The algorithm need not know its own worst-case
bounds, and they may jump between successive sizes. We try a
range of scales and use only the product bound to show that one
of them works.

Fix a single uniform algorithm on feasible unit-cost instances
as in \cref{bounded}, with consecutively numbered vertices and
explicit encodings of the graph and selected arc set. For an
instance $I$, let $T_I$ be its worst running time over random
tapes and $\rho_I$ the least $\rho\ge1$ for which it returns
a feasible solution of cost at most $\rho\OPT(I)$ with probability
at least $2/3$. For a deterministic algorithm $\rho_I$ is its
output cost divided by $\OPT(I)$. Assume both quantities finite.

Take $T(n,k)$ and $\rho(n,k)$ to be the separate maxima over
instances with at most $n$ vertices and at most $k$ terminals,
using one on an empty domain. Both are nondecreasing, even when
the maximizing instances differ. Write
\[
 \tau(n,k)=\log\max\{n,T(n,k)\}
 \quad\text{and}\quad
 \lambda(n,k)=\log(2\rho(n,k)).
\]
The floor $\tau\ge\log n$ accounts for polynomial processing.
Fix a rational $0<\theta\le1$. For integers $x\ge1$ let
\[
 \tau_x=\tau(2^x,2^{\ceil{x^\theta}})
 \quad\text{and}\quad
 \lambda_x=\lambda(2^x,2^{\ceil{x^\theta}}).
\]

\begin{theorem}[Product bound]\label{joint}
Suppose that for some rational $0<\epsilon\le\theta$ and all
sufficiently large $x$,
\begin{equation}\label{prodhyp}
                  \tau_x\lambda_x=O(x^{1+\theta-\epsilon}).
\end{equation}
Then 3-SAT on $s$ clauses is solvable in time
$2^{s^{1-\epsilon/(1+\theta)+o(1)}}$. A deterministic approximation
gives a deterministic algorithm. A randomized approximation gives
an algorithm accepting satisfiable inputs with probability at
least $2/3$ and never accepting an unsatisfiable input.
\end{theorem}

\begin{proof}
Put $\beta=1+\theta$, $L=\ceil{\log(4s)}$ and
\[
           A=2^{\ceil{L^{3/4}}}
           \quad\text{and}\quad
           Z=\ceil{s^{1-\epsilon/\beta}A^4}.
\]
We choose $A$ to dominate both $\log s$ and the overhead
in~\eqref{satbounds}. Indeed $L^{2/3}\log L=o(L^{3/4})$, so
$E(s)=A^{o(1)}$, $\log s=o(A)$ and $A=s^{o(1)}$.
In particular $Z<s$ eventually.

\emph{The trials.}
Let $\ell_0$ be the least power of two at least
$(sA^2)^{1/\beta}$. For each power of two $\ell$ from $\ell_0$
through $Z$, construct the instance of \cref{satred} with
\[
        h=\ceil{s/\ell}
        \quad\text{and}\quad
        U=\floor{\frac{\ell^\beta}{sA}} .
\]
Run the approximation for at most $2^Z$ of its steps, using
fresh coins in each trial. Discard timeouts and invalid outputs.
For any feasible output, project and inspect the histories as
in \cref{bounded,counting}. Accept only on verifying a satisfying
assignment. Reject if no trial succeeds. All estimates below
are for sufficiently large $s$, with smaller cases handled by
direct search.

\emph{Size at each scale.}
Since $\ell_0^\beta\ge sA^2$ and $A$ is integral, throughout
these trials
\[
 A\le U\le Z^\beta/(sA)=s^{\theta-\epsilon+o(1)},\qquad
 s/h\le\ell,\qquad h\le2s/\ell .
\]
Thus $2DU\le Q$ eventually, as $\theta-\epsilon<1$ and $D=s^{o(1)}$.
Furthermore,
\[
 hU E(s)\le 2\ell^\theta E(s)/A=o(\ell^\theta)
\]
uniformly in $\ell$. Only the vertex and construction bounds
in~\eqref{satbounds} include the extra $O(s/h)$ term. For a
fixed integer $a\ge1$ chosen in the analysis they give
\[
 \max\{\log n,\log T_0\}\le a\ell
 \quad\text{and}\quad
 \log k\le\ceil{(a\ell)^\theta}.
\]
Even when $a\ell>Z$, construction takes $2^{O(Z)}$ time.

\emph{The last scale within the cutoff.}
Call a dyadic $\ell\ge\ell_0$ fast if $\tau_{a\ell}\le Z$.
The first is fast. Indeed, $\lambda_x\ge1$ and
$\ell_0<2(sA^2)^{1/\beta}$ give
\[
 \tau_{a\ell_0}
 =O(\ell_0^{\beta-\epsilon})
 =O\big(s^{1-\epsilon/\beta}A^{2(1-\epsilon/\beta)}\big)< Z .
\]
Every fast scale satisfies $a\ell\le Z$, so the last fast
scale $\ell$ is among those tried. We know
$\tau_{2a\ell}>Z$ even if the next scale was never tried.
Apply~\eqref{prodhyp} on that larger domain. Monotonicity gives
\[
 \lambda_{a\ell}\le\lambda_{2a\ell}
         =O(\ell^{\beta-\epsilon}/Z).
\]
No bound on the jump in running time is needed. As
$U\ge\ell^\beta/(2sA)$ and $\ell\ge s^{1/\beta}$,
\begin{align*}
 \frac{\lambda_{a\ell}}{U}
   &=O\left(\frac{sA}{Z\ell^\epsilon}\right)=O(A^{-3}),\\
 \log\big(3(h+1)\rho(n,k)\big)
   &\le \log(3(h+1))+\lambda_{a\ell}=o(U).
\end{align*}
Here $h\le s$ and $U\ge A$. On a satisfiable formula this trial
finishes within the cutoff on every tape. A successful run costs
at most $\rho(n,k)K<K2^U/(3(h+1))$, so \cref{satred} recovers
an assignment with $f=1$. One such trial suffices. Verification
precludes false positives.

\emph{Uniformity.}
The algorithm computes neither worst-case bound nor the last fast
scale. Integer comparisons implement all rational powers and
roundings. Each of the $O(\log s)$ trials, including simulation,
output checks and recovery, takes time polynomial in $2^Z$ and
the construction size. The total is
$2^{O(Z)}=2^{s^{1-\epsilon/\beta+o(1)}}$.
\end{proof}

Decreasing any fixed real saving to a positive rational at most
$\theta$ gives the exclusion under \cref{sh}. The quantifier
in~\eqref{prodhyp} matters. We exclude bounds holding at all
sufficiently large $x$ and make no pointwise claim at each size.

\subsection{Fixed approximation targets}\label{fixed}

With a specified ratio we can choose a single scale and get
a stronger quantitative implication.

\begin{theorem}\label{fixedtarget}
Let $0\le\gamma<1$ be rational and $\eta\ge0$ with
$\gamma+\eta<1$. An algorithm of time
$2^{O((\log n)^{1+\eta})}$ and ratio
$2^{O((\log n)^\gamma)}(\log n)^{O(1)}$ gives an algorithm for
$s$-clause 3-SAT in time $2^{s^{(1+\eta)/(2-\gamma)+o(1)}}$,
with the error guarantee of \cref{joint}.
\end{theorem}

\begin{proof}
Put $p=1/(2-\gamma)$ and use $A$ from the preceding proof. Take
\[
 h=\ceil{s^{1-p}/A}\quad\text{and}\quad U=\ceil{s^{p\gamma}A}.
\]
Since $p\gamma<1$, eventually $2DU\le Q$. Both arguments of
the ceilings tend to infinity. The identity $1-p+p\gamma=p$
gives $hU=O(s^p)$, while $s/h\le s^p A$. As $E(s)\le A$
eventually, \cref{satred} gives $\log n,\log T_0=O(s^p A)$.
The gap suffices even at $\gamma=0$, since $A^\gamma=o(A)$
and $\log s=o(A)$ imply
\[
 \log\big(3(h+1)\rho(n,k)\big)
                 =O(s^{p\gamma}A^\gamma+\log s)=o(U).
\]
Recover and verify a satisfying assignment on a successful run.
The total time is $2^{O((s^p A)^{1+\eta})}$.
\end{proof}

For polynomial time, the implied 3-SAT exponents are $1/2+o(1)$
for a polylogarithmic ratio and $2/3+o(1)$ for
$2^{O(\sqrt{\log n})}$. The latter improves on the growing
Clique reduction in \cref{cliquep}. That reduction also handles
slower effective rates such as $n^{1/\log\log\log n}$, outside
\cref{fixedtarget}.

\begin{corollary}\label{ktermtime}
Assume the corresponding version of \cref{sh}. For constants
$c>0$ and $\eta,\gamma\ge0$ with $\eta+\gamma<1$, no algorithm
simultaneously achieves
\[
 T(n,k)=2^{O((\log k)^c)}n^{O((\log k)^\eta)}
 \quad\text{and}\quad
 \rho(n,k)=2^{O((\log k)^\gamma)}\log^{O(1)}(2k).
\]
\end{corollary}

\begin{proof}
Take rational $0<\theta\le1$ with $c\theta<1$. Then
$\tau_x=O(x^{1+\theta\eta})$ and
$\lambda_x\le x^{\theta\gamma+o(1)}$. Their product has exponent
at most $1+\theta(\eta+\gamma)+o(1)$. Apply \cref{joint} with
rational $0<\epsilon<\theta(1-\eta-\gamma)$.
\end{proof}

\para{Decision gaps.}
Under deterministic SH the same argument excludes a deterministic
algorithm distinguishing $\OPT\le K$ from $\OPT>g(n)K$ in the
times of \cref{fixedtarget} for polynomial-time computable integer
thresholds $g$ of the indicated magnitude, including
$2^{\ceil{\sqrt{\ceil{\log n}}}}$. The strict gap in the proof
ensures the promise in both cases.

A randomized distinguisher of error at most $1/3$ may err on
either side. To obtain the one-sided conclusion, fix variables
successively. Ask whether the current formula remains satisfiable
with the next variable set to zero. Set it to zero on a yes answer
and to one otherwise. Each restriction has at most $s$ clauses.
Reduce it afresh, handling trivial or bounded sizes directly.
With fresh coins, majority amplification in $O(\log(2s))$
repetitions bounds each conditional error by $1/(12s)$.
With probability at least $3/4$ all at most $3s$ answers are
correct. Verify the final assignment before accepting. This
costs only polynomial overhead. An approximation returning a
subgraph permits direct extraction.

\section{Matching upper bounds for Directed Steiner Tree}\label{lp}

The upper exponents were already attainable by recursive
greedy selection~\cite{char}. We give a cost-independent LP
and a direct implementation preserving the leading coefficient
in the exponent of $n$. The LP has a fixed feasible region
containing a representative of every inclusion-minimal tree
at exactly its cost, for all cost vectors. A factor $A$ means
that we can return a tree costing at most $A$ times the LP
value. This also gives the upper comparison for the formulation
model of \cref{models}.

We first combine a shallow representation of a tree
\cite{zel,hrz} with tree rounding~\cite{gkr}. The first bound
pays for reaching each terminal with constant probability and
then for enough repetitions to reach all terminals. We will
remove the latter loss by changing the representation from
round to round.

\begin{theorem}\label{up}
For any feasible directed graph with $n$ vertices and $k\ge2$
terminals and every integer $1\le j\le\ceil{\log k}$, there is
a cost-independent linear extended formulation of size
$n^{j+O(1)}$ and factor $O(j^2\ceil{k^{1/j}}\log(2k))$.
For rational costs it yields a deterministic approximation
of this factor in time $n^{O(j)}$ times a polynomial in the
input bit length.
\end{theorem}

\para{A tree of endpoint sequences.}
Append a private free sink for each terminal and move its label
to that sink. A step represents a path between two specified
vertices. Form a tree of all sequences of $j$ steps starting at
$r$. Each step may end at any reachable original vertex, including
its starting point, except that the last must end at a reachable
labeled sink. Share common prefixes and keep only prefixes of
complete sequences. The empty prefix $\varnothing$ is the root.
Each leaf bears one terminal label and the tree has at most
$(j+1)n^j$ nodes.

A label may occur at many leaves. Give leaf $o$ a nonnegative
mass $z_o$, with total mass one separately for each label.
For a node $a$ and label $t$, let $f_a(t)$ be the mass of
$t$ in the subtree rooted at $a$, including $a$. Give $a$ a
capacity $u_a\in[0,1]$ at least $f_a(t)$ for every $t$, with
capacities nonincreasing down paths. Thus $u_\varnothing=1$.
One unit of capacity can serve a unit of each label.

For every nonroot node $a$, route a nonnegative flow $F^a$
of value $u_a$ from the start of its step to its endpoint in
the augmented graph. A wait uses zero flow. To control the
total cost of these steps put $b=\ceil{k^{1/j}}$, $A_0=2bj+b$
and impose for each original arc $e$
\begin{equation}\label{charge}
                    0\le x_e\le1\quad\text{and}\quad
                    \sum_{a\ne\varnothing} F_e^a\le A_0 x_e .
\end{equation}
Arcs to the new sinks are free and have no congestion bounds.
Only the objective, minimizing $\sum_e c_e x_e$, uses the
original costs $c_e$. The variables and constraints per node
are polynomial in $n$, with coefficients of polynomial bit length.

\begin{proof}[Proof of \cref{up}]
\emph{Representing a tree.}
Take an inclusion-minimal arborescence and let $x$ be its
incidence vector. After attaching the sinks, the $k$ labeled
sinks are its leaves. Add private dummy leaves at the root
to make $b^j$ leaves and order them by depth-first search.
At depth $i$, group the list into consecutive blocks of size
$b^{j-i}$. Name each block by the lowest common ancestor of
its leaves, forcing the top name to be the root. Join each
parent name to its child names by downward paths in the tree.

The descendant leaves of an arc form an interval. If a step
uses the arc, the child block lies entirely inside this interval.
Unless the parent name was forced, its block cannot also lie
inside, since its lowest common ancestor would already be below
the arc. At most two parent blocks per depth cross the interval
boundaries, each with $b$ children. Allowing $b$ extra steps
for the forced root gives at most $2bj+b=A_0$ uses.

Remove dummy labels. Every internal block originally had at least
two leaves, so its name is an original vertex. The remaining
sequences belong to our fixed tree. Place one unit of mass on the
chosen leaf of each label, give the union of their ancestor paths
capacity one and use zero elsewhere. Route each used step on its
indicated path. Identical prefixes determine identical endpoints
and hence the same arborescence path. Sharing them can only reduce
congestion, proving~\eqref{charge}.

\emph{Opening steps.}
For any feasible point, write $\Delta_a$ for the shortest-path
distance of the step into $a$. By flow decomposition and
\eqref{charge},
\[
        Q:=\sum_{a\ne\varnothing}u_a\Delta_a
        \le\sum_e c_e\sum_{a\ne\varnothing}F_e^a
        \le A_0\sum_e c_e x_e .
\]
Open the root. Independently for each child $a$ of a
positive-capacity node $v$, toss a coin of probability $u_a/u_v$.
Open $a$ if $v$ is open and the coin succeeds. Keep zero capacities
closed. Each node opens with probability $u_a$, so expanding
the open steps into shortest paths costs $Q$ in expectation,
counting multiplicity.

\emph{Reaching one label.}
For label $t$, sum the scores $z_o/u_o$ of its open positive-mass
leaves to obtain $Y_t$. Then $\E Y_t=1$. Each score is at most
one, so the diagonal contribution to $\E Y_t^2$ is at most one.
Distinct positive-mass leaves $o,o'$ with last common ancestor
$a$ open together with probability $u_ou_{o'}/u_a$, by independence
below $a$ given that it opens (\cref{fig:rounding}). All ordered
pairs of label $t$ with this ancestor therefore contribute at most
$f_a(t)^2/u_a\le f_a(t)$, omitting zero capacities.
The masses of $t$ sum to one at each internal depth. Thus
\[
 \E Y_t^2\le j+1
 \quad\text{and}\quad
 \Prb\{Y_t>0\}\ge \frac{(\E Y_t)^2}{\E Y_t^2}\ge\frac1{j+1}
\]
by Cauchy--Schwarz.

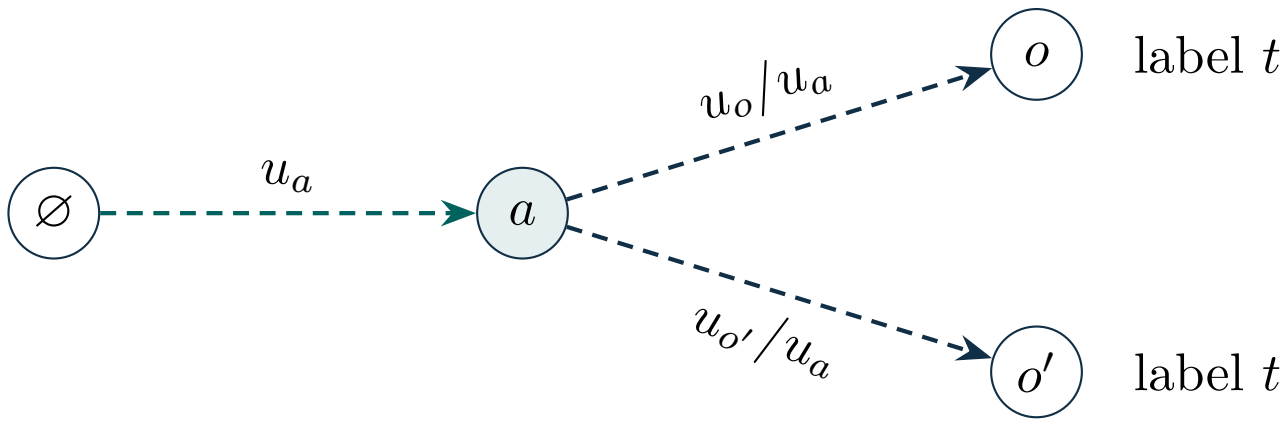
\begin{figure}[tbp]
\centering
\begin{tikzpicture}[>=Stealth,every node/.style={font=\small},
  vertex/.style={circle,draw=ink,fill=white,minimum size=6mm,inner sep=1pt},
  branch/.style={->,thick,densely dashed,draw=ink}]
  \node[vertex] (root) at (0,0) {$\varnothing$};
  \node[vertex,fill=teal!10] (a) at (3.1,0) {$a$};
  \node[vertex] (o) at (6.5,1.05) {$o$};
  \node[vertex] (op) at (6.5,-1.05) {$o'$};
  \draw[branch,draw=teal] (root) -- node[above] {$u_a$} (a);
  \draw[branch] (a) -- node[above,sloped] {$u_o/u_a$} (o);
  \draw[branch] (a) -- node[below,sloped] {$u_{o'}/u_a$} (op);
  \node[right=2mm of o] {label $t$};
  \node[right=2mm of op] {label $t$};
\end{tikzpicture}
\caption{Each dashed path is labeled by its opening probability
given its start. Conditional on $a$ opening, the two branches
are independent.}
\label{fig:rounding}
\end{figure}

\emph{Reaching all labels.}
Take $L_0=(j+1)\ceil{\log(4k)}$ independent repetitions.
A label is missed with probability at most
$\exp(-L_0/(j+1))\le1/(4k)$. Let $M_0$ count missed labels
and let $C_0$ be total cost. Since $\E M_0\le1/4$, for $Q>0$
\[
           \E[C_0+2L_0 Q M_0]\le\tfrac32 L_0 Q<2L_0 Q .
\]
A realization below the penalty $2L_0Q$ cannot miss a label.
For $Q=0$ every positive-mass path is free. Thus in either case
we can cover all terminals at cost at most
$2L_0 A_0\sum_e c_e x_e$. Expand paths, remove the new sink
arcs and prune to an arborescence.

\emph{Deterministic evaluation.}
For rational input take an optimal basic LP solution. Fix coins
one at a time without increasing the conditional expectation
above. Multiply probabilities along paths to get opening
probabilities. For a label $t$, let $\pi_v(t)$ be its avoidance
probability below $v$ when treating $v$ as open. At a leaf this
is zero for its label and one for the others. At an internal
node with children $a$ and current coin probabilities $p_a$, use
\[
                 \pi_v(t)=\prod_a(1-p_a+p_a \pi_a(t)).
\]
Fixed coins have probability zero or one. Multiply the root
avoidance probabilities over repetitions and sum over labels.
The joint denominator divides the product of the coin denominators,
so these computations have polynomial bit length in the explicit
LP and input. Solving the LP and fixing all coins therefore take
the stated time.
\end{proof}

\subsection{Removing the extra logarithm at fixed depth}\label{geometric}

The last step of a sequence serves just one label. We need it
only if that label was missed in all earlier rounds. This lets
us increase the congestion on last steps in later rounds while
decreasing the congestion on earlier steps. The probability of
still needing each last step will pay for its larger cost.
For fixed $j$ this leaves only the factor $k^{1/j}$ growing
with $k$.

\begin{theorem}\label{uniformup}
With the size and time bounds of \cref{up}, a single
cost-independent LP and deterministic rounding achieve factor
$O(j^3 k^{1/j})$.
\end{theorem}

\begin{proof}
\emph{A common arc vector.}
Set $m=\ceil{\log k}$. Use $m$ copies of the sequence tree,
one for each round $\ell=0,\ldots,m-1$, with separate flows
and masses but the same projected vector $x$. Put
\[
 q_\ell=2^{-\ell},\qquad b_\ell=\ceil{(kq_\ell)^{1/j}},
 \qquad d_\ell=\max\{2,\ceil{k/b_\ell^{j-1}}\}.
\]
Writing $|a|$ for depth, replace~\eqref{charge} in copy $\ell$
by the following bounds for each original arc $e$, keeping
$0\le x_e\le1$.
\[
 \sum_{1\le |a|<j} F_e^a\le 3(j-1)b_\ell x_e
 \quad\text{and}\quad
 \sum_{|a|=j} F_e^a\le 3d_\ell x_e .
\]
Use $b_\ell$ children per block for the first $j-1$ steps and
$d_\ell$ for the last, completing the ordered list to
$b_\ell^{j-1}d_\ell\ge k$ leaves. Both arities are at least two
since $kq_\ell>1$. The two-boundary argument of \cref{up} works
at each depth, including the allowance for the forced root.
Thus every arborescence has simultaneous representations with
the same $x$. The copies together have size $n^{j+O(1)}$.

For final repairs also require one unit flow from $r$ to each
terminal in the original graph, each separately bounded by $x_e$
on arc $e$. These flows may share the full capacity. The respective
tree paths witness feasibility and the added size is polynomial.

\emph{Discounting the last step.}
Let $V_x=\sum_e c_e x_e$ at a feasible point. In each copy take
$j+1$ independent repetitions of the rounding of \cref{up},
independently across rounds. A label is hit if a repetition opens
a leaf bearing that label. Incidental visits along expanded paths
do not count. Its miss probability per round is at most
$(1-1/(j+1))^{j+1}\le e^{-1}<1/2$.

Include every open step of depth below $j$. At depth $j$
include open steps for labels missed in all \emph{strictly earlier}
rounds. This connects each newly hit label, even for $j=1$.
The event of still needing a label at round $\ell$ is independent
of the coins in this copy and has probability at most $q_\ell$.
The expected cost of the round is therefore at most
\[
            3(j+1)\big((j-1)b_\ell+q_\ell d_\ell\big)V_x .
\]
For $X=k^{1/j}$ we have
\begin{align*}
 b_\ell&\le2Xq_\ell^{1/j},\\
 q_\ell d_\ell&\le2q_\ell+\frac{kq_\ell}{b_\ell^{j-1}}
                  \le3Xq_\ell^{1/j},\\
 \sum_{\ell=0}^{m-1}q_\ell^{1/j}
          &\le(1-2^{-1/j})^{-1}\le2j .
\end{align*}
The last bound follows from concavity of $1-2^{-x}$ on $[0,1]$.
Summing gives expected cost $O(j^3 k^{1/j})V_x$.

\emph{Repairs and derandomization.}
Each label is still missing with probability at most $2^{-m}\le1/k$.
Its extra unit flow costs at most $V_x$, so a shortest root
path to it costs at most $V_x$ by flow decomposition. Adding
such a path for every missing label costs at most $V_x$ in
expectation.

Minimize the conditional expected cost including repairs, as in
\cref{up}. For a last step multiply its cost by the conditional
probability it opens and the conditional probability of missing
its label in all prior rounds. The coin sets remain independent
after any fixing. The avoidance recursion also gives the repair
term. Every realization is feasible after repair, including
when $V_x=0$.
\end{proof}

\subsection{Keeping the leading coefficient in the time exponent}\label{fast}

Solving the explicit LP by a generic polynomial-time algorithm
could multiply $j$ in the time exponent. For given costs, it
suffices to find leaf masses whose rounding is cheap. We optimize
a convex upper bound on that cost by a polynomial number of tree
traversals. A second obstacle is that exact avoidance probabilities
can have denominators involving every coin in the tree. We
replace the avoidance calculation by a bound using pairs of paths.

\begin{theorem}\label{fastup}
For $k\ge2$ and every integer $1\le j\le\ceil{\log k}$, there is
a deterministic $O(j^3 k^{1/j})$ approximation in time $n^{j+O(1)}$
on unit-cost graphs. For nonnegative rational costs multiply this
time by a polynomial in the cost encoding length. The additive
constant and polynomial degree are independent of $j$.
\end{theorem}

\begin{proof}
Use the sequence tree of \cref{up} and the $m$ rounds with
parameters $q_\ell,b_\ell,d_\ell$ of \cref{uniformup}.
Precompute shortest paths. If free root paths reach all
terminals, return their pruned union. Otherwise try all powers
of two $P$ from the greatest power at most the smallest positive
cost through the least power at least the sum of all costs.
Return a cheapest feasible answer. There are polynomially many
guesses in the input bit length. Since the positive optimum
lies between these two costs, some guess has
$\OPT\le P<2\OPT$. Fix it for the analysis.

For each guess remove steps longer than $P$ and prune prefixes
with no remaining completion. Skip the guess if a label disappears
or any shortest root-to-terminal distance exceeds $P$. The fixed
guess survives because every comparison step and every root path
in an optimum tree costs at most $\OPT$.

\emph{A convex objective for each round.}
Charge the full distance $\Delta_a$ for a nonfinal step into $a$
and discount final distances by the probability bound $q_\ell$
that a label is still needed. For leaf masses summing to one
per label, set
\[
 w_a=\begin{cases}
      \Delta_a & 1\le |a|<j,\\
      q_\ell\Delta_a & |a|=j,
     \end{cases}
 \qquad
 u_a=\max_t f_a(t),\qquad
 \Phi_\ell(z)=\sum_{a\ne\varnothing}w_a u_a .
\]
The minimum admissible capacities $u_a$ decrease weakly down
paths, with $u_\varnothing=1$ and $u_o=z_o$ at leaves. The
objective is convex as a nonnegative sum of maxima of linear
forms. Place each label's mass on its comparison leaf in the
block representation of an optimum tree. Every used step has
capacity one. The two congestion bounds of \cref{uniformup} give
\begin{equation}\label{comparefast}
       \min\Phi_\ell\le3\big((j-1)b_\ell+q_\ell d_\ell\big)\OPT .
\end{equation}
This comparison lets us work directly with masses, without
computing the LP flows.

\emph{Multiplicative weights.}
Start every leaf weight at one. Normalize separately within
each label to obtain $z$. For each nonroot node $a$, choose
a maximizing label $t_a$ for $u_a$, breaking ties in a fixed
order. Write $a\preceq o$ if $a$ is a prefix of $o$, including
equality. Give a leaf $o$ of label $t$ loss
\[
       L_o=\frac1{jP}
              \sum_{\substack{\varnothing\ne a\preceq o\\ t_a=t}} w_a .
\]
Write $L=(L_o)_o$. These losses are in $[0,1]$ because each
of the $j$ steps costs at most $P$. Charging each step to the leaves of its maximizing
label gives, for any other feasible masses $z'$,
\[
 jP\langle L,z'\rangle
   =\sum_{a\ne\varnothing} w_a f'_a(t_a)\le\Phi_\ell(z')
 \quad\text{and}\quad jP\langle L,z\rangle=\Phi_\ell(z),
\]
where $f'_a$ is computed from $z'$. Thus a loss comparison with
a fixed minimizer of $\Phi_\ell$ bounds our optimization error.

Multiply each weight by $1-\lambda L_o$ and repeat, with $M$
the number of leaves and
\[
       \lambda=\frac1{4jk}
       \quad\text{and}\quad
       T=\ceil{4jk\ceil{\log(2M)}/\lambda}.
\]
For one label the natural logarithm of its total weight decreases
in each iteration by at least $\lambda$ times the current average
loss under its distribution. The log weight of an individual
leaf decreases by at most $\lambda L_o+\lambda^2$, using
$-\ln(1-x)\le x+x^2$ on $[0,1/2]$. This follows by integrating
$1/(1-x)\le1+2x$ there. The initial total is at most $M$ and
the final total dominates each final weight. Comparing log
decreases, our average loss exceeds that of any fixed leaf,
and hence any fixed distribution for this label, by at most
$\lambda+(\ln M)/(\lambda T)$. The comparison applies to the
actual losses even though they depend on the iterates.

Use one minimizer as comparator in all $T$ iterations. Sum
over labels and keep an iterate $z^{(\ell)}$ of minimum objective.
The two loss relations give
\begin{equation}\label{mwerr}
 \Phi_\ell(z^{(\ell)})-\min\Phi_\ell
   \le jkP\left(\lambda+\frac{\ln M}{\lambda T}\right)\le P/2 .
\end{equation}
Since $M\le n^j$ and $j\le\ceil{\log k}$, $T$ is polynomial
in $n$. Compute descendant masses from the leaves up and propagate
accumulated losses from the root down, with polynomial work
per node.

\emph{Bit lengths in the optimization.}
Let $D_c$ be the product of the input cost denominators. Every
distance has denominator dividing $D_c$. Write $P=P_+/P_-$ in
lowest terms. The learning rate, normalization by $jP$, dyadic
discount and distances give a common denominator for all updates,
\[
                       R=(4jk)\,jP_+2^mD_c .
\]
After $s$ updates the weights over $R^s$ have integer numerators
in $[1,R^s]$. For each label $t$ the sum $N_{\ell t}$ of these
numerators at the retained iterate is at most $MR^T$. Every
mass of that label has denominator dividing $N_{\ell t}$.
The same bound applies during optimization. There are just $k$
such denominators per iterate, so sums, maxima and objective
comparisons use polynomially many bits.

\emph{A quadratic bound for a missed label.}
Round each positive internal capacity up to the least power of
two at least its value. Leave leaf capacities and zeros unchanged.
The resulting capacities $\widehat u_a$ remain nonincreasing
and satisfy $u_a\le\widehat u_a\le2u_a$. Use the independent
edge coins of \cref{up} with these capacities, giving a child
of a zero-capacity parent probability zero. Assign coins even
to branches that may stay closed. Take $j+1$ independent
repetitions per round, also independent across rounds.

Index repetitions by $i$, and write $\ell(i)$ for the round
of $i$. Let $Y_{it}$ count its open leaves of label $t$.
Since $\widehat u_o=z_o$ at leaves, the score of each open
positive-mass leaf is one. The calculation of \cref{up} gives
$\E Y_{it}=1$ and $\E Y_{it}^2\le j+1$, since the contribution
at each last common ancestor $a$ is still bounded by
$f_a(t)^2/\widehat u_a\le f_a(t)$. Expanding the square gives
\begin{equation}\label{quadmiss}
 Q_{it}=\left(1-\frac{Y_{it}}{j+1}\right)^2,\qquad
 \1_{\{Y_{it}=0\}}\le Q_{it},\qquad
 \E Q_{it}\le1-\frac1{j+1}.
\end{equation}
The square can exceed one on an outcome. We need its expectation
bound only before fixing coins.

Include all open nonfinal steps. Include open final steps of
a label in round $\ell$ only if all strictly earlier rounds
missed it. Repair every label missed throughout by a shortest
root path. This connects each label at its first hit or at
repair. Let $C_i^\circ$ count the cost of open nonfinal steps
and $C_{it}$ that of all open final steps of label $t$ in
repetition $i$, before any omissions. Let $d'_t$ be the repair
distance. Replacing the miss indicators by the nonnegative
bounds in~\eqref{quadmiss} gives a pointwise upper bound on cost,
counting paths with multiplicity,
\begin{equation}\label{majorant}
 \Psi=\sum_i C_i^\circ
   +\sum_{i,t} C_{it}\prod_{i':\,\ell(i')<\ell(i)} Q_{i't}
   +\sum_t d'_t\prod_i Q_{it}.
\end{equation}
Each product uses different repetitions, including in the
middle term where $C_{it}$ is independent of the earlier coins.
No independence across labels in one repetition is needed.

For round $\ell$ the expected product over earlier repetitions
is at most $(1-1/(j+1))^{\ell(j+1)}\le2^{-\ell}=q_\ell$.
For repairs it is at most $2^{-m}\le1/k$, and $d'_t\le\OPT$.
Only internal capacities have increased, by at most a factor
of two. Set $X=k^{1/j}$. The geometric estimates of
\cref{uniformup} give
\[
 \sum_{\ell=0}^{m-1}3\big((j-1)b_\ell+q_\ell d_\ell\big)
       \le 6j(2j+1)X\le18j^2 X .
\]
Using~\eqref{comparefast} and~\eqref{mwerr}, we obtain
\begin{align*}
 \E\Psi
 &\le2(j+1)\sum_{\ell=0}^{m-1}\Phi_\ell(z^{(\ell)})+\OPT\\
 &\le2(j+1)\big(18j^2X\OPT+mP/2\big)+\OPT\\
 &\le81j^3 X\OPT ,
\end{align*}
where $P<2\OPT$, $j+1\le2j$ and
$m=\ceil{j\log X}\le2jX$.

\emph{Fixing the coins.}
Process the coins in any fixed order. Choose an outcome of
positive probability minimizing the conditional expectation
of $\Psi$. This never increases it, since the current expectation
averages over those outcomes. Unfixed coins remain independent.

At a node $v$, treat $v$ as open even if a fixed ancestor
prevents reaching it. For each label store the first and second
moments $\mu_v,\nu_v$ of its number of open leaves in this
experiment. At a leaf both are the indicator of its label.
For children $a$ with current coin probabilities $p_a$ (zero
or one if fixed), independence of the subtrees gives
\begin{align*}
 \mu_v &= \sum_a p_a\mu_a,\\
 \nu_v &= \sum_a p_a\nu_a
                 +\sum_{a\ne b}p_a\mu_a\,p_b\mu_b ,
\end{align*}
with ordered pairs in the second sum. Store also a vector $V_v$
of expected costs below $v$, one component for nonfinal steps
and one per label for final steps. Leaves have zero vector.
Writing $e(a)$ for the unit vector of the entering step's type,
we have
\[
                 V_v=\sum_a p_a\big(V_a+\Delta_a e(a)\big).
\]
At each repetition root these data give the conditional means
of $C_i^\circ,C_{it}$ and $Q_{it}$. Substituting the means
into~\eqref{majorant} is exact because each product uses distinct
repetitions. Changing one coin affects only its parent's summaries
and those of the parent's ancestors.

\emph{Arithmetic and total time.}
Set
\[
 b_*=\max_{\ell,t}\ceil{\log N_{\ell t}}
 \quad\text{and}\quad
 D_*=2^{b_*}\prod_{\ell,t}N_{\ell t}.
\]
Every positive internal capacity dominates a positive leaf mass
and hence is at least $2^{-b_*}$. Its rounded value is
$2^{-a}$ for some $0\le a\le b_*$. Internal coin denominators
divide $2^{b_*}$. A leaf coin denominator divides $N_{\ell t}$
because dividing by its rounded parent multiplies by a power
of two. Thus $D_*$ has polynomial bit length and is a common
denominator for all coins.

Even after arbitrary fixings, a path event uses at most $j$
coins and a pair of paths at most $2j$ distinct coins. The
moment denominators divide $D_*^{2j}$ and the cost denominators
divide $D_cD_*^j$. A common denominator for the conditional
expectation in~\eqref{majorant} is
\[
            D_cD_*^j\big((j+1)^2D_*^{2j}\big)^{m(j+1)} .
\]
Use reduced fractions or these common denominators. Numerators
also have polynomial bit length. Counts are at most $M$, a
repetition has at most $(j+1)n^j$ steps, distances are at most
$P$ and products have at most $m(j+1)$ quadratic factors.

Initialize by one traversal per repetition. Across repetitions
there are at most $m(j+1)^2n^j$ nodes with at most one entering
coin each. Trying an outcome updates at most $j$ ancestors, each
with at most $n$ children and $k$ labels, and combines a
polynomial number of root summaries. Expand the selected paths,
add repairs and prune the union. Its cost is at most the initial
$\E\Psi$. With polynomially many guesses and iterations this
gives time $n^{j+O(1)}$ times a polynomial in the cost encoding
length.
\end{proof}

\Cref{alg-fastup} records the order of the optimization, coin
fixing and last-step selection. In particular all repetitions
in a label's first successful round may contribute final steps.
\begin{algorithm}[htbp]
\caption{Deterministic approximation from endpoint sequences}\label{alg-fastup}
\small
\begin{algorithmic}[1]
\Require A feasible DST instance with nonnegative rational costs,
  $k\ge2$ and $1\le j\le\ceil{\log k}$.
\Ensure An arborescence of cost at most $81j^3 k^{1/j}\OPT$.
\State Append the free sinks and precompute shortest paths.
\If{every sink is reachable for free}
  \State \Return the pruned union of free root paths with sink arcs removed.
\EndIf
\State Build the sequence tree of \cref{up} and set $m\gets\ceil{\log k}$.
\For{each power of two $P$ in the budget range}
  \State Delete steps longer than $P$ and prefixes with no completion.
    Work on a fresh tree for each guess.
  \If{some label disappears or some root distance to a sink exceeds $P$}
    \State \textbf{continue}
  \EndIf
  \State Let $M$ count surviving leaves. Set $\lambda\gets 1/(4jk)$ and
   $T\gets\ceil{4jk\ceil{\log(2M)}/\lambda}$.
  \For{$\ell=0,\ldots,m-1$}
    \State Set $q_\ell\gets 2^{-\ell}$ and initialize all leaf weights to one.
    \State Run $T$ updates with losses scaled by $1/(jP)$.
      Keep an iterate minimizing $\Phi_\ell$.
    \State Round positive internal capacities up to powers of two.
      Keep the leaf masses.
    \State Prepare $j+1$ independent repetitions of this round.
  \EndFor
  \For{each coin in a fixed order}
    \State Fix an outcome of positive probability minimizing the conditional
      expectation of~\eqref{majorant}.
  \EndFor
  \State Take all open nonfinal steps and all open final steps for labels
     missed in every earlier round.
  \State Expand the steps, add shortest root paths for missed labels and
     save the pruned union.
\EndFor
\State \Return a cheapest saved arborescence with sink arcs removed.
\end{algorithmic}
\end{algorithm}

\subsection{Reading off the tradeoff}\label{upperprod}

Write $K_1=\log(2k)$. For $1\le j\le\log k/\log\log(2k)$,
the logarithm of twice the ratio is
$O(K_1/j+\log(2K_1))=O(K_1/j)$. On unit-cost inputs
the log running time of \cref{fastup} is at most
$(j+O(1))\log n$. Thus the product is $O(\log n\log(2k))$,
also with log formulation size in place of log time.

For worst-case envelopes, one may fix $j$ for the size limits
and use $\min\{j,\ceil{\log k'}\}$ on an input with $k'\le k$
terminals. When the cap binds, $(k')^{1/\ceil{\log k'}}\le2$,
so the ratio bound still holds at the larger limits. The two
choices below also work with the actual terminal count, clipping
$j$ to $[1,\ceil{\log k}]$. In each case both $j$ and
$(\log k)/j$ are within constant factors of nondecreasing
functions of $k$. Thus each logarithm in the product can be
bounded separately at the size limit.
\begin{itemize}
\item For a polylogarithmic ratio take $j$ of order
$\log k/\log\log k$. This takes time $n^{O(\log k/\log\log k)}$.
\item For rational $0<\gamma<1$ take $j$ of order
$(\log k)^{1-\gamma}$. This gives ratio $2^{O((\log k)^\gamma)}$
in time $n^{O((\log k)^{1-\gamma})}$. Increasing the constant
in $j$ attains any fixed positive coefficient in the exponent
of the ratio for sufficiently large $k$.
\end{itemize}
For implementation, replace logarithms in these choices by
their ceilings and round rational powers by integer comparisons.
For general costs include the polynomial bit factor of
\cref{fastup}. Since $k\le n$, these choices prove the upper
bounds in \cref{tab:tradeoff}, including $\gamma=1/2$. Rational
exponents just below a real $0<\gamma<1$ give the same infimum
of time exponents. At $\gamma=0$ the optimal power of
$\log\log n$ in the running time remains open.

\para{Few layers.}
On a layered graph of height $H$, use the prefix tree of
actual paths from $r$ to terminals. Route each step on its own
arc. If a terminal occurs before depth $H$, append a private
chain of free steps to its path in this tree to place the label
at depth $H$. These chains add at most a polynomial factor to
the number of prefixes. An arborescence has unique root paths,
so its representation has congestion $A_0=1$. The argument of
\cref{up} gives a cost-independent LP
of size $n^{H+O(1)}$ and factor $O(H\log(2k))$ for any such $H$,
even beyond $\ceil{\log k}$. This recovers the layered guarantee
of~\cite{roth,fr,laek} used in \cref{layertrade}.

\subsection{A single LP at the quasipolynomial endpoint}\label{endpoint}

The endpoint-sequence representation can charge the same arc
to several steps. At quasipolynomial size we can instead partition
the arcs, following the balanced decompositions and simultaneous
guesses of~\cite{gll,gn}. We must distinguish choosing one
partition from requiring \emph{all} its pieces. Only the latter
creates branches that can contribute pairs of leaves to the
second moment.

\begin{theorem}\label{endupper}
Let $D=\ceil{\log_{3/2}(2k)}$. For every integer $1\le s\le D$
there is a cost-independent LP of size $n^{O(2^s\ceil{D/s})}$
and factor $O(\ceil{D/s}\log(2k))$, with deterministic rounding
in time polynomial in its size and the input bit length.
\begin{enumerate}
\item For $s=1$ the factor is $O(\log^2 k)$ and the size is
$n^{O(\log k)}$.
\item For fixed rational $0<\epsilon<1$, take
$s=\max\{1,\floor{\epsilon\log\log(2k)}\}$. The factor and size
are respectively
\[
 O\!\left(\frac{\log^2(2k)}{\epsilon\log\log(2k)}\right)
 \quad\text{and}\quad
 n^{O\left(\frac{\log^{1+\epsilon}(2k)}{\epsilon\log\log(2k)}\right)} .
\]
\end{enumerate}
\end{theorem}

\begin{proof}
Append the private sinks. In an inclusion-minimal arborescence,
suppress each nonroot vertex of outdegree one, representing the
resulting path by an abstract edge. The $k$ sinks are the leaves.
Every internal vertex except possibly the root has at least two
children, so the compressed tree has at most $2k$ edges, using
each original arc at most once.

\emph{What a piece must connect.}
A piece $(v,Y)$ has root $v$ and must reach every vertex in $Y$.
It may contribute additional terminal labels. Start with
$(r,\varnothing)$. We allow either of the following expansions.
\begin{itemize}
\item Finish with an abstract edge $(v,w)$ to a reachable
$w\ne v$ such that $Y\subseteq\{v,w\}$. Contribute the label
of $w$ if it is a private sink.
\item Guess an attachment vertex $z$ and a partition $Y_1,Y_2$
of $Y$, allowing empty parts. Require both
$(v,Y_1\cup\{z\})$ and $(z,Y_2)$.
\end{itemize}
Allow at most $D$ splits along a path. By induction a completed
expansion reaches its requirements and all its contributed
labels, since the first piece reaches the root of the second.

\emph{Balancing the split.}
Consider a rooted piece of $m\ge2$ compressed edges. Count a
child branch including its entering edge. Descend through a
branch larger than $2m/3$ as long as possible. At the stopping
vertex $z$ at least $m/3$ edges remain below it. This is immediate
at the root. Otherwise deleting the last entering edge leaves
at least $\floor{2m/3}\ge\ceil{m/3}$ edges, also when $m=2$.

If some branch has at least $m/3$ edges, take it. Otherwise
accumulate branches until their total reaches $m/3$. The
selected branches have between $m/3$ and $2m/3$ edges. Use
them as the second piece and the remainder as the first.
They partition the edges, are connected and share just $z$.
Assign each old requirement to a piece containing it and add
$z$ to the first piece's requirements. Both edge counts are
positive and at most $2m/3$. Since $2k(2/3)^D\le1$, this
represents every compressed arborescence within the depth bound.

\emph{Grouping splits.}
A choice node selects one alternative, and a joint node takes
every child. At a choice node enumerate all binary expansions
through the next $s$ levels of splits, stopping a branch earlier
if it chooses an edge or reaches depth $D$. Include the mandatory
edge choices at depth $D$ in the last block. Make a joint node
for each alternative and attach an edge leaf for each finished
piece and a new choice node for each unfinished one. Copy repeated
occurrences separately and discard alternatives without completions
bottom-up.

Each requirement set has size at most $D$. Thus there are at
most $(n+k)2^D=n^{O(1)}$ options for a split and at most $n+k$
edge endpoints. A block specifies $O(2^s)$ such choices, so has
at most $n^{O(2^s)}$ alternatives with at most $2^s$ children
each. A path has at most $m_0=\ceil{D/s}$ joint nodes. Even
with separate copies, the tree size is $n^{O(2^s m_0)}$.

\emph{Formulation.}
Use capacities $u_a\in[0,1]$ with root capacity one. At a
choice node the capacities of its alternatives sum to its
capacity. At a joint node each child has its parent's capacity.
Give labeled edge leaves nonnegative masses summing to one
per label, and unlabeled leaves zero mass. At every node bound
the descendant mass of each label by its capacity. For every
edge leaf route a flow of its capacity between its endpoints,
using~\eqref{charge} with $A_0=1$ and objective $\sum_e c_e x_e$.

Give the selected nodes of a compressed expansion capacity one,
all others zero, and put one unit of mass on the unique leaf
contributing each label. The original paths for the abstract
edges are arc-disjoint. They furnish the flows with $x$ equal
to the incidence vector, at the exact tree cost.

\emph{Rounding.}
Visit the root. At each visited choice node select one alternative
with probability proportional to its capacity, independently at
different choice nodes. At a visited joint node visit every child.
Ignore zero-capacity nodes. Each node is visited with probability
equal to its capacity. Expanding the selected edge leaves into
shortest paths connects every contributed label. Flow decomposition
and unit congestion bound the expected cost, counting multiplicity,
by $\sum_e c_e x_e$.

Use the score $Y_t$ from \cref{up}. Two leaves with a choice
node as last common ancestor cannot both be visited. Below a
visited joint node, different children have independent future
choices. The ordered pairs with that ancestor contribute at
most the descendant mass of $t$, just as in \cref{up}. At each
joint depth the subtrees are disjoint, so these masses sum to
at most one. Hence $\E Y_t=1$, $\E Y_t^2\le m_0+1$ and the hit
probability is at least $1/(m_0+1)$.

For positive expected cost take $(m_0+1)\ceil{\log(4k)}$
repetitions with the missed-label penalty of \cref{up}, using
the expected cost per repetition in place of $Q$. For zero
expected cost all positive-capacity edge leaves are free.
Each label has a positive-mass leaf whose path extends to a
completed expansion using only positive capacities. Take the
union of one such free expansion per label.

For deterministic rounding compute avoidance by a weighted
average at choice nodes and a product at joint nodes, assigning
probability one to an alternative once fixed. The bit complexity
argument of \cref{up} applies. Substituting $s=1$ or
$2^s=O(\log^\epsilon(2k))$ with
$m_0=O(\log(2k)/(\epsilon\log\log(2k)))$ gives the stated
specializations.
\end{proof}

Thus the sharper quasipolynomial ratio of~\cite{gll,gn} is
also attainable by a single explicit relaxation. Partitioning
the arcs preserves their cost, while the number of joint levels
determines the loss in coverage.

\clearpage
\part{Polynomial degrees, reoptimization and unconditional bounds}\label{part:models}
\section{The exponent at a fixed polynomial running time}\label{polydeg}

We now fix a large constant $a$ and ask for the best ratio in
time $O(n^a)$. The reduction in \cref{curves} loses a factor
depending on the input size in the exponent of the ratio. We
need this loss to depend on $a$ alone. We first obtain such a
bound from a sparse average-case problem. The test we develop
will also give the unconditional lower bounds in \cref{models}.

\begin{hypothesis}[Sparse average-case XOR, even orders]\label{xorhyp}
For every sufficiently large fixed even $p$ and every fixed
$\delta>0$, no classical randomized algorithm of expected time
$O(N^{p/2-\delta})$ finds $p$ distinct positions summing to zero
in a list of $N=2^L$ independent uniform vectors of $\F_2^{pL}$
with probability bounded below by a positive constant depending
only on $p$.
\end{hypothesis}

The probability includes the draw of the list. This is the
even-order case of the sparse average-case XOR conjecture of
Dinur, Keller and Klein~\cite[Conjecture~1.4]{dkk}, with universe
size $N^p$ and list length $N$. It suffices here that time
$N^{p/3}$ be insufficient. This is a separate assumption from
\cref{sh}.

\begin{theorem}\label{degree}
There are absolute $c,C,A>0$ such that for each sufficiently
large constant integer $a$ the following hold on the unit-cost
instances of \cref{fptmain}.
\begin{enumerate}
\item Under \cref{xorhyp}, no randomized algorithm in time
$O(n^a)$ achieves ratio
\[
                    n^{c/(a\,2^{A\sqrt{\log a\,\log\log a}})} .
\]
\item A deterministic algorithm in time $O(n^a)$ achieves ratio
$O(a^3 k^{1/(a-C)})$, in particular $n^{(1+o_a(1))/a}$ for
sufficiently large $n$ depending on $a$.
\end{enumerate}
\end{theorem}

Thus the exponent of the ratio is $a^{-1+o(1)}$ as $a$ grows.
The lower bound excludes $n^{o(1)}$ even without an effective
rate. We also give a version with fewer terminals.

\subsection{A linear test over a field of fixed size}

A symbol is a bit string of a common length at most $p^4w$,
where $w\ge1$ can grow at fixed $p$. We want collision
probability $2^{-w}$ and a local table size bounded in terms
of $p$ alone. Interpolating through $w$ independent points as
in \cref{curve} would require a field of size at least $w$.

Instead we encode the coefficients and the query by a linear
code and evaluate a small polynomial at each code position.
We will find $w$ independent evaluations among the positions
where two symbols differ. To penalize false answers, we need
the \emph{entire} truthful answer to lie in a code of large
distance. This follows from a product property of
algebraic-geometric codes.

\begin{lemma}\label{ag}
For integers $D_1,w\ge1$, let $q_0$ be the least power of two
at least $16(D_1+1)$ and put $Q=q_0^2$. There is a linear
injection $\mathcal E:\F_Q^w\to\F_Q^m$ with
$w\le m\le q_0^3 w$ and a linear code
$\mathcal A\subseteq\F_Q^m$ of minimum distance at least $3m/4$
containing every coordinatewise product of at most $D_1+1$
words of $\mathcal E$, including the empty product.
\end{lemma}

\begin{proof}
At level $e\ge2$ the Garcia--Stichtenoth tower over
$\F_{q_0^2}$ has genus $g_e\le q_0^e$ and at least
$(q_0-1)q_0^e+1$ rational places~\cite{gs,gx}. Take the least
such $e$ with $q_0^e\ge w$. Reserve a rational place $P$ and
evaluate at $m=(q_0-1)q_0^e$ distinct other rational places.
Then $m\ge w$. If $e>2$, minimality gives $m<q_0^2w$, and
if $e=2$, we have $m<q_0^3$.

Let $u=w+g_e$. The Riemann--Roch space $\mathcal L(uP)$ of
functions with no poles outside $P$ and pole order at most $u$
there has dimension at least $u+1-g_e=w+1$. Evaluate a
$w$-dimensional subspace to obtain $\mathcal E$. For $\mathcal A$
evaluate $\mathcal L((D_1+1)uP)$. Pole orders add under products,
and the larger space contains the constants. The zero and pole
divisors of a nonzero function have the same degree. Thus at
most
\[
             (D_1+1)u\le2(D_1+1)q_0^e\le m/4
\]
of its evaluations can vanish, since $q_0-1\ge8(D_1+1)$.
This gives both injectivity and distance.

For the construction take $P$ at infinity and use the split
rational places for evaluation. The algorithms of Shum et
al.~\cite{shum}, as described in~\cite[Sections~4.4.1--4.4.3]{gx},
compute bases of these one-point spaces and evaluate them there
in polynomial time. The pole orders are at most $m/4$. We need
polynomial time in $w$ for each fixed $D_1$. Our use for growing
$D_1$ in \cref{models} is nonuniform.
\end{proof}

\para{Encoding a symbol.}
Put
\[
 d_1=\ceil{\sqrt{\log p}},\qquad b_1=\ceil{(p^4)^{1/d_1}},
 \qquad D_1=d_1 b_1 .
\]
For each exponent vector $v\in\{0,\ldots,b_1-1\}^{d_1}$ allocate
a coefficient vector $x_v\in\F_Q^w$. Write the bits of a symbol
$x$ into these vectors in a fixed order, padding with zeros.
There is room since $b_1^{d_1}\ge p^4$. Using \cref{ag}, form
one polynomial per code position $j\in[m]$,
\[
             P_{x,j}(Z)=\sum_v \mathcal E(x_v)_j Z^v
                         \qquad(Z\in\F_Q^{d_1}).
\]
A query consists of independent uniform vectors
$y_1,\ldots,y_{d_1}\in\F_Q^w$. The truthful answer is
\[
 \big(P_{x,j}(\mathcal E(y_1)_j,\ldots,\mathcal E(y_{d_1})_j)
                                                    \big)_{j=1}^m .
\]
Each monomial contributes the product of an encoded coefficient
and at most $d_1(b_1-1)$ encoded query vectors, with repetitions
allowed. Hence the answer lies in $\mathcal A$.

\begin{lemma}\label{few}
For a fixed query, the truthful answer is binary linear in the
symbol. Two different symbols have equal answers to a uniform
query with probability at most $2^{-w}$. Any answer in
$\mathcal A$ different from the truth changes at least $3m/4$
field entries.
\end{lemma}

\begin{proof}
Linearity follows from characteristic two, and the distance
assertion from \cref{ag}. For different symbols, choose a
monomial whose coefficient vectors differ. Their encodings
differ on a set $J$ of at least $3m/4$ coordinates, since the
nonzero encoded difference belongs to $\mathcal A$. Restricting
$\mathcal E$ to $J$ retains rank $w$. Otherwise a nonzero
codeword would have weight at most $m/4$.

Select $w$ independent coordinate functionals in $J$. For each
$i$ their values on $y_i$ are independent uniform field elements.
Thus the difference polynomials at the selected positions are
nonzero and receive independent uniform evaluation points.
The polynomial zero bound in the proof of \cref{curve} gives
collision probability at most $(D_1/Q)^w\le2^{-w}$.
\end{proof}
\subsection{From lists of vectors to directed trees}\label{lists}

We are given $p$ lists of at most $N$ binary vectors each, all
of the same dimension at most $p^4w$. The goal is to choose
one vector per list with zero sum. The number of lists controls
the time exponent, while $w$ controls the gap. For a sufficiently
large absolute constant $A_0$, write
\[
                      g_1(p)=2^{A_0\sqrt{\log p\,\log\log p}} .
\]
We use $\poly_p$ for a polynomial whose degree and coefficients
may depend on $p$.

\begin{theorem}\label{xorgraph}
For sufficiently large $p$ and $w\ge1$, the construction gives
a unit-cost graph as in \cref{bounded} and a budget $K$ with
\[
       \log k\le pwg_1(p)
       \quad\text{and}\quad
       \log n\le C_0\log(2N)+pwg_1(p)
\]
for an absolute $C_0$. For fixed $p$ construction and recovery
together take time at most
\[
                    2^{C_0\log(2N)+pwg_1(p)}\,\poly_p(w).
\]
A zero sum gives $\OPT\le K$. From any feasible solution of cost
less than $K2^w/(3(p+1))$ one can recover a zero sum.
\end{theorem}

\begin{proof}
Use the lists as stages and a single shared query as the test.
A response gives one word of $\mathcal A$ per stage. Accept
when their sum in $\F_Q^m$ is zero. By linearity, a zero sum
passes every test. For a fixed nonzero sum, truthful acceptance
has probability at most $2^{-w}$ by \cref{few} applied to that
sum and zero.

\emph{Charging a false word.}
Write $\ell_Q=\log Q$. At position $j$ the table for symbol $x$
lists the $\ell_Q$-bit evaluations of $P_{x,j}$ on $\F_Q^{d_1}$.
Use $R=8\ell_Q$ independent copies of \cref{record} for each
of the $m\ell_Q$ requested bits, taking the corresponding table
for that position. Thus $F=F_0^{m\ell_Q R}\ge2^w$.
A truthful word acts bijectively. Flag the first false word.
It changes at least $3m/4$ field entries, hence at least that
many bits. Each changed bit halves the image in $R$ copies.

For fixed choices through that stage and a fixed test, only the
current word varies in the map prefix. The sum in~\eqref{flag}
is therefore at most
\[
                Q^m 2^{-3mR/4}=2^{-5m\ell_Q}\le2^{-w}.
\]
Apply \cref{counting,bounded} with $\delta=2^{-w}$.

\emph{Size and construction time.}
Both $d_1$ and $\log q_0$ are $O(\sqrt{\log p})$. A table has
$M=\ell_Q Q^{d_1}$ bits, so $\log M=O(\log p)$. By
$m\le q_0^3 w$ and \cref{record}, the total encoding length
at a stage is at most
\[
 m\ell_Q R\,2^{O(\sqrt{\log M\,\log\log M})}
                \le w\,2^{O(\sqrt{\log p\,\log\log p})}.
\]
A test takes $d_1w\ell_Q$ bits and a full response at most
$pm\ell_Q$ bits. Enumerate encoding tuples with at most $N$
decisions per state. At every final state enumerate tests and
response tuples, checking membership in $\mathcal A$ by linear
algebra. The terminals depend only on tests and outputs.

At fixed $p$, constructing the code and processing each table
and encoding take polynomial time in $w$. The powers of $N$
in enumeration, unit conversion and witness recovery are absolute.
Enlarging $C_0,A_0$ absorbs the fixed multipliers and gives the
stated bounds.
\end{proof}

\begin{proof}[Proof of \cref{degree}]
\emph{A zero sum survives splitting.}
Split the $N=2^L$ independent uniform vectors in $\F_2^{pL}$
in a fixed order into $p$ disjoint lists of nearly equal sizes
$N_i$. Retain separate positions for equal values. Let $Z$
count zero sums choosing one index per list. Distinct selections
give independent sums, even if they share some entries. Condition
on all common entries. Each selection has at least one fresh
uniform entry, and the remaining sets are disjoint. Hence
\begin{align*}
 \E Z&=2^{-pL}\prod_{i=1}^p N_i\longrightarrow p^{-p},\\
 \E Z^2&\le\E Z+(\E Z)^2,\qquad
 \Prb(Z>0)\ge(\E Z)^2/\E Z^2=\Omega_p(1)
\end{align*}
by Cauchy--Schwarz.

\emph{Setting the gap.}
Choose an integer $g_*$ between $g_1(p)$ and $2g_1(p)$ and take
$w=\floor{L/(pg_*)}$. All parameters depending only on $p$ can
be fixed in the algorithm. For sufficiently large $p$ and then
large $L$,
\[
 w\ge L/(4pg_1(p)),\qquad pL\le p^4 w,\qquad pwg_1(p)\le L .
\]
Indeed $g_1(p)=p^{o(1)}$ and the floor costs at most a factor
of two. By \cref{xorgraph} the graph size and the time for
construction and recovery are at most $N^{C_1}$ for an absolute
$C_1\ge1$. At fixed $p$ even $\poly_p(w)$ is at most $N$ for
large $L$.

Take $p$ to be the least even integer at least $6C_1 a$. For
$A$ sufficiently large and $c$ sufficiently small, the logarithm
of the proposed ratio is at most
\[
       \frac{cC_1L}{a\,2^{A\sqrt{\log a\,\log\log a}}}
                \le\frac{L}{8pg_1(p)}\le w/2 ,
\]
since $p=\Theta(a)$. For large $L$, $2^{w/2}<2^w/(3(p+1))$.
On the event $Z>0$, a successful approximation therefore recovers
a zero sum, which we verify. This finds $p$ distinct positions
with probability $\Omega_p(1)$ in time
$O(N^{C_1a})=O(N^{p/6})$, contradicting \cref{xorhyp} even
with the weaker time exclusion.

\emph{Upper bound.}
Use \cref{fastup} with $j=\min\{a-C,\ceil{\log k}\}$, taking
the absolute integer $C$ large enough to absorb the additive
constant in the time exponent. When the cap is active we have
$k^{1/j}\le2$. Thus the factor is $O(a^3 k^{1/(a-C)})$ in
time $O(n^a)$. Since $a/(a-C)\to1$, the polynomial prefactor
can be absorbed for sufficiently large $n$ at each fixed $a$.
One can solve the finitely many small cases exactly.
\end{proof}

\para{Fewer terminals.}
For each fixed $0<\lambda\le1$ and all sufficiently large $a$
depending on $\lambda$, the same lower bound with $k$ in place
of $n$ in the ratio holds even when $k\le n^\lambda$.
Use $w=\floor{\lambda L/(2pg_*)}$, replacing $\lambda$ in this
choice by a fixed rational in $(\lambda/2,\lambda)$ if needed.
The dimension still fits because $g_1(p)=p^{o(1)}$.
Keeping a separate decision for every index gives
$n\ge\floor{N/p}$, while $\log k\le\lambda L/2$. Hence
$\log k\le\lambda\log n$ eventually. Use $\log k\le pwg_1(p)$
in the ratio comparison. This bound in units of $w$ leaves
the constants in the exclusion independent of $\lambda$.

\subsection{One worst-case assumption for both ranges}\label{sd}

Binary syndrome decoding gives both the polynomial-degree lower
bound and a finer product theorem. The input consists of a binary
matrix $A$ with $s$ columns and at most $s$ rows, a right side $b$
and a weight bound $v$. We seek a binary vector $z$ with
\[
                       Az=b\quad\text{and}\quad |z|\le v ,
\]
where arithmetic is over $\F_2$ and $|z|$ is Hamming weight.
Gaussian elimination reduces the number of rows or detects
inconsistency. Berlekamp, McEliece and van Tilborg~\cite{bmt}
proved $\mathsf{NP}$-completeness. We need a separate quantitative
assumption.

\begin{hypothesis}\label{sdhyp}
For some constant $\beta>0$, no algorithm solves binary syndrome
decoding in time $O(2^{\beta s})$. For randomized exclusions use
the same assumption with one-sided error as in \cref{sh}.
\end{hypothesis}

This worst-case assumption concerns arbitrary binary matrices.
Neither $\mathsf{NP}$-completeness nor our assumption on 3-SAT
is used to infer it.

\para{Enforcing the weight bound.}
Partition the columns into $p$ parts of size at most $\ceil{s/p}$.
Enumerate the local weights, one per part, each between zero and
the size of its part and with total at most $v$. For each such
vector of weights, make one list per part. Its entries are the
sums of the subsets of the prescribed size, with the subset
retained at each index. Add $b$ to every entry in the first list.
The union of the chosen subsets supports a solution exactly when
the selected entries sum to zero. We have at most
$(1+\ceil{s/p})^p$ weight vectors. Each list has length at most
$N=2^{\ceil{s/p}}$ and each entry has at most $s$ bits.

\begin{corollary}\label{sddegree}
The degree exclusion of \cref{degree} also holds under
\cref{sdhyp}, with constants allowed to depend on $\beta$.
\end{corollary}

\begin{proof}
For fixed $p$ take $w=\floor{\log N/(pg_*)}$ as in the proof
of \cref{degree}. Since $s\le p\log N$, the dimension fits.
By \cref{xorgraph}, the graph size and construction and recovery
times are at most $N^{C_1}$ for large $s$. Take $p$ a sufficiently
large constant multiple of $a/\beta$ so that $C_1 a/p<\beta$.
The same gap comparison applies, with constants depending on
$\beta$. Running the approximation for every weight vector and
checking recovered solutions takes time
\[
                 \poly_p(s)\,2^{C_1 a\ceil{s/p}}=O(2^{\beta s}).
\]
Success for one correct vector suffices, and verification rules
out false positives. This contradicts \cref{sdhyp}.
\end{proof}

\para{A sharper product bound.}
Recall the logarithms $\tau_x,\lambda_x$ of the time and ratio
bounds in \cref{product} at $n=2^x$ and $k=2^{\ceil{x^\theta}}$.
For $x\ge2$ define
\[
 \psi_0(x)=(\log(4x))^{2/3}\log\log(4x)
 \quad\text{and}\quad
 \psi_1(x)=(\log\log(4x))^2 .
\]
We obtain the first loss using the construction proved in
\cref{app}, and the second using either retrieval result in
\cref{better}. With $x=\log n$ the exponent in
$2^{O(\psi_1(x))}$ involves the square of the \emph{third}
iterated logarithm of $n$.

\begin{theorem}\label{sdproduct}
For each $\psi\in\{\psi_0,\psi_1\}$ there is an absolute $C$
with the following property for every fixed rational
$0<\theta\le1$. If an approximation algorithm satisfies
\[
              \tau_x\lambda_x=O\big(x^{1+\theta}/2^{C\psi(x)}\big)
\]
for all large integers $x$, then binary syndrome decoding has
a $2^{o(s)}$-time algorithm. The implication preserves the
error guarantee of \cref{joint}.
\end{theorem}

\begin{proof}
\emph{Testing the syndrome.}
Use the reduction to lists with $h$ parts. For each vector of
weights, apply the proof of \cref{satred} without clause checks.
Give the at most $s$ coordinates distinct monomials. Each stage
chooses one vector and uses its bits as coefficients. The formal
sum vanishes exactly for a zero sum. The tests, image estimates
and recovery are unchanged. Thus~\eqref{satbounds} holds per
weight vector, with $E(s)\le2^{O(\psi(s))}$, using the multilinear
parameters of \cref{better} for $\psi_1$.

Choose a computable integer $L_*=2^{\Theta(\psi(s))}$ dominating
both $E(s)$ and the degree bound $D$. Rounding the logarithms and
rational powers up suffices. For either choice of $\psi$ we have
$L_*=s^{o(1)}$, yet $L_*$ dominates every fixed power of $\log s$.

\emph{Scales and cutoff.}
Put $Z=\floor{s/L_*}$. Starting at the least power of two
$\ell_0\ge(sL_*^3)^{1/(1+\theta)}$, consider powers of two
$\ell$ through $Z$. Set
\[
 h=\ceil{s/\ell}
 \quad\text{and}\quad U=\floor{\frac{\ell^{1+\theta}}{sL_*^2}} .
\]
Since $\ell^{1+\theta}\le(s/L_*)^2$ and $h\le2s/\ell$,
\[
 L_*\le U\le s/L_*^4
 \quad\text{and}\quad hU E(s)\le2\ell^\theta/L_* .
\]
In particular $2DU\le Q$. With $s/h\le\ell$,
\eqref{satbounds} fits the two input limits at $x=a\ell$ and
gives construction time at most $2^{a\ell}$ per vector of
weights, for a sufficiently large fixed integer $a$.

\emph{Finding a fast trial.}
As $\ell\ge\sqrt{s}$, an absolute $C$ suffices for
$2^{C\psi(a\ell)}\ge L_*^7$ throughout the range and at the
next scale. The product bound and $\lambda_x\ge1$ give
$\tau_{a\ell_0}=O(sL_*^3/L_*^7)<Z$. Let $\ell$ be the last
dyadic scale with $\tau_{a\ell}\le Z$. Then $a\ell\le Z$, and
at the next scale $\tau_{2a\ell}>Z$. As in \cref{joint},
\begin{align*}
 \lambda_{a\ell}&\le\lambda_{2a\ell}
           =O\big(\ell^{1+\theta}/(ZL_*^7)\big),\\
 \frac{\lambda_{a\ell}}{U}
           &=O\left(\frac{s}{ZL_*^5}\right)=o(1).
\end{align*}
Since $\log h=o(U)$, this suffices for recovery.

Try all scales from $\ell_0$ with $a\ell\le Z$ and all their
weight vectors, allowing $2^Z$ steps per approximation.
The logarithm of the number of vectors at any scale is
$O((s/\ell_0)\log(2s))=o(Z)$ since $\ell_0\ge\sqrt s$.
There are $O(\log s)$ scales. Including construction and checks,
the total time is $2^{O(Z)}=2^{o(s)}$. Accept only after verifying
the recovered vector. A successful run at the last fast scale
for one correct weight vector suffices.
\end{proof}

\section{An exact threshold when a unit optimum is given}\label{reopt}

Suppose we are given a minimum tree $T_0$ of cardinality $M_0$
for unit costs. Raise the cost of exactly its arcs to an integer
$\Gamma\ge2$, leaving all others at one. The change affects an
entire optimum at once. Reoptimization after local changes has
also been studied for undirected Steiner trees~\cite{bilo}.

Keeping $T_0$ gives a linear-time $\Gamma$-approximation. Its
new cost is $\Gamma M_0$, and every solution still costs at
least $M_0$. We show that any strict improvement on this ratio,
however small, can reveal a witness. The difficulty is to certify
the old optimum independently of the witness and to rule out
savings from using just part of the old tree.

\begin{theorem}\label{reopthm}
The following hold on layered acyclic graphs of maximum total
degree three with all terminals in the last layer. A unit optimum
$T_0$ and a certificate of its optimality are given. The new
optimum is promised to be either $M_0$ or $\Gamma M_0$.
\begin{enumerate}
\item For every fixed integer $\Gamma\ge2$, distinguishing the
two values is $\mathsf{NP}$-hard.
\item For fixed rational $0<\gamma<1$ and
$\Gamma=2^{\ceil{(\ceil{\log n})^\gamma}}$, time
$2^{O((\log n)^{2-\gamma})}$ suffices for a ratio strictly
below $\Gamma$. Under \cref{sh}, no time
$2^{O((\log n)^{2-\gamma-\epsilon})}$ suffices for any
fixed $\epsilon>0$.
\item For $\Gamma=\ceil{\log n}^4$ the corresponding upper
time is $2^{O(\log^2 n/\log\log n)}$ and the excluded times
are $2^{O((\log n)^{2-\epsilon})}$ for any fixed $\epsilon>0$.
\end{enumerate}
In the last two assertions the lower bounds concern producing a
solution of ratio strictly below $\Gamma$, with one-sided randomized
SH for randomized algorithms. No uniform lower bound on the
improvement is required.
\end{theorem}

\para{Certifying the old optimum.}
In both reductions the graph has two branches, sharing only the
root and terminals. One is $T_0$ and the other is the \emph{main
branch}. We distinguish real and auxiliary terminals. Each arc
of $T_0$ lies on a path to an auxiliary terminal or on a private
final path to a real terminal.

We map arcs to arcs of $T_0$, fixing $T_0$ itself. Map every
main path to an auxiliary terminal arc by arc to its supplied
path. For a real terminal map just the final connections to its
private final path in order of depth. These connections are
disjoint from auxiliary paths, and each belongs to just one
terminal. Other arcs can remain unmapped.

The preimages form disjoint arc sets, one per arc of $T_0$.
For each arc choose an auxiliary descendant terminal if possible
and otherwise its own real terminal. Every path to that terminal
uses the corresponding set. Deleting the set and computing
reachability verifies this claim and exhibits a directed cut
contained in the set. Thus even the usual cut relaxation assigns
capacity at least one to each set. Summing certifies the unit
optimum $M_0$ in either case of the promise.

\para{Routing convention.}
Use binary trees with specified leaf indices at a common positive
depth, for instance tries of equal-length binary strings. A
single leaf uses a path. Orient the trees outward to branch and
inward to merge, inserting a joining arc between a merge and a
split. All copies for the same operation have matching depths.
A port is a leaf with one entering arc, and its outgoing
connections have distinct first arcs.

\subsection{Constant cost changes}

\begin{proof}[Proof of \cref{reopthm}, part 1]
We encode a set cover in the main branch. Repeating the universe
will force a full cover as soon as the solution omits one of
the expensive paths in the supplied tree.

Use the Set Cover gap of Dinur and Steurer~\cite[Corollary~1.5
and Section~6.2]{ds}. For fixed $\Gamma$ it is $\mathsf{NP}$-hard
to distinguish a cover by at most $s$ sets from instances requiring
at least $(\Gamma+1)s$ sets. In their construction $s$ is the
size of the vertex side indexing the sets. Completeness uses
one set per such vertex and the soundness multiplier grows with
the universe size. Take $s\ge1$, a nonempty universe $U$ and
a nonempty family covering $U$.

\emph{The main branch.}
Make $s$ slots and $s$ copies of $U$. There is a real terminal
for each $j\in[s]\times U$. After the first arc a binary tree
reaches the slots. At each slot a binary tree selects a set.
Each selection has its own path of length $L_0$, to be fixed
below, followed by a tree with a port for each $j$. This port
can reach the auxiliary terminal indexed by its slot and $j$.
It can also reach real terminal $j$ if the selected set contains
the corresponding element, regardless of the copy index.

For each terminal use a separate incoming binary tree rooted
at the terminal. A port connects by one arc to a distinct assigned
leaf and then follows the tree to its root. Use the same total
length $d$ for all such connections, taking the depth large
enough for the maximum number of incoming connections.

\emph{The supplied branch.}
After its first arc use the same slot tree. Replace each
set-selection tree by a single path of the same depth followed
by one length-$L_0$ path and the same port tree. Attach each
port to its auxiliary terminal by a private length-$d$ path.
At slot $i$ also attach each port $j=(i,e)$ to real terminal
$j$ by a private length-$d$ path. This gives $T_0$. A port
has at most two outgoing arcs. The last arc of the supplied
path gives each terminal at most three incoming arcs in total.

For the certificate, match the slot trees, collapse each
selection path to the one for its slot and preserve indices
in the port trees. In a final connection the terminal and
depth determine the image of an arc, even at a merge.
Let $E_0$ count the arcs of $T_0$ outside its $s$ long paths.
It is independent of $L_0$. Take
\[
            L_0=\Gamma(E_0+1)+1
            \quad\text{and}\quad M_0=sL_0+E_0 .
\]
The construction is polynomial for fixed $\Gamma$.

\emph{After the increase.}
Given a cover of size at most $s$, choose one set per slot,
repeating sets as needed. Use every port for its auxiliary
terminal and exactly one incoming connection to each real
terminal from a set covering its element. The main tree uses
exactly $M_0$ arcs, all of new cost one.

Conversely, prune to a union of terminal paths. If a long path
of $T_0$ is omitted, all real terminals of its copy need main
selections. Their sets cover $U$. In the negative case this
alone costs at least $(\Gamma+1)sL_0>\Gamma M_0$, since
$sL_0>\Gamma E_0$. If all supplied long paths remain, the most
one can save elsewhere is $\Gamma E_0<L_0$, less than the cost
of one main selection. Without a main selection the entire
supplied tree is necessary. The negative optimum is therefore
$\Gamma M_0$.
\end{proof}
\subsection{An exact transformation of the counting construction}

For growing thresholds, we need to represent all histories of
a witness with exactly the same number of arcs as $T_0$.
An \emph{unqueried map} $U_i:\mathcal Z\to\mathcal W$ is
independent of the choice and bijective on every $Z_i(v_i)$.
The matrix test has such a map by retaining $x$, as does the
encoding of \cref{record}. Products preserve this property.
We will index the supplied tree by prefixes of these outputs.

\begin{lemma}\label{exactthreshold}
Consider \cref{master} with unqueried maps. Let
$\Gamma_{\max}\ge2$ be an integer with
$6\delta h\Gamma_{\max}\le1$. A single graph and certified
$T_0$ as in \cref{reopthm} satisfy the following for every
integer $2\le\Gamma\le\Gamma_{\max}$.
\begin{enumerate}
\item A witness gives a tree of cost $M_0$ after the change.
\item Every feasible subgraph of cost strictly less than
$\Gamma M_0$ after the change yields a witness.
\end{enumerate}
The overhead is polynomial in the explicit counting graph, tests,
responses and $\Gamma_{\max}$. The terminal count and number
of ports per final state are respectively
\[
          F^h(|\mathcal C|+P)
 \quad\text{and}\quad
 P=\max\left\{1,|\mathcal C|,
                          \sum_{c\in\mathcal C}|\mathcal R(c)|\right\}.
\]
\end{lemma}

\begin{proof}
Use the ordinary graph without its private paths. The supplied
tree ensures feasibility. For any prefix of encodings let
$U(z_{\le i})=(U_1(z_1),\ldots,U_i(z_i))$. The real terminals
are $(c,t)\in\mathcal C\times\mathcal W^h$ and the auxiliary
ones are $(t,j)\in\mathcal W^h\times[P]$. Use the routing
convention above, making identical trees for identical index
lists. We choose an integer scale $S$ below.

\emph{The main branch.}
The first arc reaches the empty state. At each state before
stage $i$ a binary tree leads to the possible decisions. Each
decision uses a chain of length $SF^{1-i}$ followed by a tree
with $F$ ports indexed by $b\in\mathcal W$. Port $b$ leads
to the state appending the unique allowed $z_i$ with $U_i(z_i)=b$.
Uniqueness holds for this particular decision. Merge incoming
connections at each state by a binary tree and include the
joining arc to its outgoing tree. An empty choice set gives
no path onward. Pad depths as necessary in both branches.

At each final state $z$ branch to $P$ ports. Assign every
accepted pair $(c,b)$ to its own port, leaving the excess ports
unassigned. Port $j$ reaches $(U(z),j)$ and, if assigned a pair,
also reaches the real terminal specified by~\eqref{public}.
There may be several ports for the same real terminal. Use a
separate incoming tree per terminal with distinct connections
and common length $d$ from port to terminal. A terminal with
no main connection needs no incoming tree.

\emph{The supplied branch.}
After its first arc the states are output prefixes in
$\mathcal W^i$, starting at the empty prefix. At stage $i$
each state has a single path of the choice-tree depth, one
chain of length $SF^{1-i}$ and a copy of the $F$-port tree.
Port $b$ appends $b$ to the prefix. Replace the incoming
connection and merge by a single path of matching length,
including the corresponding join.

At each final state $t$ use the same $P$-port tree. Attach
$(t,j)$ to port $j$ and attach the real terminals $(c,t)$ at
distinct ports, one per test, using private length-$d$ paths.
Any fixed assignment of the tests to ports works. This defines
$T_0$. Every terminal has just one supplied path. Ports have
outdegree at most two and terminals have indegree at most three.
Matching depths give the layering.

\emph{Projection and completeness.}
Map main states $z_{\le i}$ to $U(z_{\le i})$. Collapse the
choice and merge trees by depth to the corresponding single
paths and preserve port indices in the $F$- and $P$-port trees.
Every main path to an auxiliary terminal maps to its supplied
path. For each real terminal map only the final incoming
connections as in the certificate above. This proves unit
optimality.

Given a witness, follow its choice at every reached state
and use all permitted continuations. The reached states project
bijectively onto the supplied states at every depth. Use every
port at the last level for its auxiliary terminal. For each test
fix one accepted response giving bijections, and also use its
port at every reached final state. The product map reaches each
real terminal once. Thus the tree uses the same number of states
and port trees as $T_0$, matching lengths for all connecting
paths and just one incoming connection per terminal. It has
$M_0$ arcs, all of new cost one.

\emph{Scaling.}
At stage $i$ the $F^{i-1}$ supplied chains have total length
$S$. Let $E_0$ count the remaining arcs of $T_0$ independently
of $S$. Put
\[
 S=4\Gamma_{\max}(E_0+1)F^{h-1}
 \quad\text{and}\quad M_0=Sh+E_0 .
\]
Every chain length is integral. Since $F^h$ is bounded by the
original terminal count, all expansions have polynomial size
in the indicated parameters.

\emph{Using both branches.}
Prune a feasible subgraph to an arborescence without unused
arcs. Let $f$ be the fraction of real terminals served through
the main branch. A supplied chain at stage $i$ fixes the first
$i-1$ outputs, so it has $|\mathcal C|F^{h-i+1}$ real terminal
descendants. These equal-sized sets partition the real terminals.
Omitting a chain requires serving every one of its descendants
from the main branch. Thus at most a fraction $f$ of the chains
can be omitted at each stage. The saving on $T_0$ is at most
\begin{equation}\label{reserve}
                            \Gamma(fSh+E_0).
\end{equation}

If the main branch is unused, all of $T_0$ is necessary.
Otherwise its cost $C$ is at least $S$ for a first decision.
Its paths to real terminals project to the ordinary graph
at normalized cost at most $C/S$. If inspection finds no
witness, the ordinary part of the proof of \cref{counting}
gives $f\le2\delta C/S\le3\delta C/S$. There is no private-path
term. Thus even for $\delta=0$ or $f=0$,
\[
             \Gamma fSh\le3\delta h\Gamma C\le C/2
             \quad\text{and}\quad
             \Gamma E_0<S/2\le C/2 .
\]
The main cost strictly exceeds~\eqref{reserve}. Any strict
improvement therefore yields a witness.
\end{proof}

\begin{proof}[Proof of \cref{reopthm}, parts 2 and 3]
Use the parameters of \cref{fixedtarget}, with $\gamma=0$ for
part~3. Take $\Gamma_{\max}=2^{\floor{U/2}}$ in
\cref{exactthreshold}. Here $\delta=2^{-U}$ and $U$ grows
faster than $\log s$, so $6\delta h\Gamma_{\max}\le1$ eventually.

The estimates in~\eqref{satbounds} still hold with enlarged
constants. The $P$ ports were already budgeted for by enumerating
tests and responses, $E_0$ is polynomial in the construction size
and $\log\Gamma_{\max}\le U$. Even the new terminal count has
logarithm at most $hU E(s)$ for $E(s)$ of the same order.

Now $n$ is known. For either prescribed threshold,
$\log\Gamma=o(U)$ by the calculation in \cref{fixedtarget}.
Thus $\Gamma\le\Gamma_{\max}$ for large inputs. Both cases
satisfy the promise, and any successful strict improvement on
a positive instance gives a verifiable assignment. The time
and error analysis of \cref{fixedtarget} applies.

For the upper bound in part~2 use \cref{fastup} with
$j=\min\{\ceil{\log k},\ceil{2L^{1-\gamma}}\}$ for
$L=\ceil{\log n}$. Then $\log(k^{1/j})\le\max\{1,L^\gamma/2\}$
and $\log(j^3)=o(L^\gamma)$, so the ratio is strictly below
$\Gamma$ eventually. For part~3 apply \cref{up} with
$j=\min\{\ceil{\log k},\ceil{4L/\floor{\log L}}\}$.
In both cases of this minimum $k^{1/j}=O(L^{1/4})$,
so the ratio is $o(L^4)$. The respective times are
$2^{O((\log n)^{2-\gamma})}$ and
$2^{O(\log^2 n/\log\log n)}$. Solve the finitely many small
instances exactly.
\end{proof}

The supplied optimum and the two possible new values belong
to the reoptimization promise. The time exponents for ordinary
DST in \cref{product,lp} apply without this information.

\section{Unconditional lower bounds for two models}\label{models}

A single graph will support many choices of arc costs or available
arcs. We ask how large a relaxation or a monotone circuit must
be to approximate all these instances. Both lower bounds will
use a system of parity equations that is locally consistent even
though every assignment violates almost all blocks of equations.
We encode a local assignment by a decision in the graph.
A violated block makes the decision expensive or unavailable.
We will then use the two forms of local consistency, one for a
matrix of costs and trees and one for a search problem.

\para{Common formulations.}
On a fixed graph a semidefinite extended formulation of size
$s_0$ has a feasible region
\[
          \mathcal S=\{Y\in\mathbb S^{s_0}_+:\mathcal L(Y)=b\},
\]
where $\mathbb S^{s_0}_+$ is the cone of real symmetric positive
semidefinite matrices of order $s_0$, $\mathcal L$ is linear
and $b$ is fixed. Every inclusion-minimal feasible arborescence
$T$ has a representative $Y_T\in\mathcal S$ independent of costs.
For each allowed nonnegative cost vector $w$ there is an affine
objective $\ell_w$ with $\ell_w(Y_T)=w(T)$ for all $T$, where
$w(T)$ is the cost of $T$. Factor $\rho$ requires
\[
                \inf_{Y\in\mathcal S}\ell_w(Y)\ge\OPT(w)/\rho .
\]
An affine projection to arc variables suffices for defining the
objectives. We allow arbitrary affine objectives agreeing on the
representatives. Linear formulations with $s_0$ inequalities
are included by using diagonal matrices of slacks (\cref{psd}).

\para{Monotone real circuits.}
In the availability model the graph has unit costs and designated
optional arcs. One input bit per optional arc indicates whether
it is available. In the discount model costs are in
$\{1,\Gamma\}$ and a one means that the arc costs one instead
of $\Gamma$. Terminals are always reachable. A gate computes any
real function of at most two real arguments that is nondecreasing
in each argument. Constants are allowed. Size counts gates and
input nodes. Use a Boolean output, or equivalently apply a fixed
nondecreasing threshold to a real output. At an integer budget
$K$ a factor-$\rho$ gap circuit must accept if $\OPT\le K$
and reject if $\OPT>\rho K$.

\begin{theorem}\label{both}
Fix $0<\xi<1/2$. There are constants $A,C,c>0$ depending only
on $\xi$ with the following property. For a sufficiently large
multiple of six $p$, put
\[
                 g(p)=\ceil{2^{A\sqrt{\log p\,\log\log p}}}.
\]
Let $N$ be a power of two with $\log N\ge Cp g(p)\log p$.
There is a layered graph of maximum total degree three with
$N\le n\le N^C$ vertices, fixed root and fixed terminals in
the last layer, satisfying both assertions below.
\begin{enumerate}
\item For each integer $2\le\Gamma\le n^{c/(p g(p))}$, even
restricting costs to $\{1,\Gamma\}$, factor $(1-\xi)\Gamma$
requires size at least $n^{cp}$ for a common LP or SDP. The
same holds for monotone real circuits on discount bits at a
fixed budget.
\item With unit costs and optional arcs, factor $n^{c/(p g(p))}$
requires monotone real circuit size at least $n^{cp}$, again
at a fixed budget.
\end{enumerate}
There is also a graph with $2p+1$ transitions and nonnegative
integral costs on which factor $n^{c/(p g(p))}$ requires
formulation size at least $n^{cp}$. One can instead use costs
in $\{0,1\}$ and polynomially many transitions.
\end{theorem}

\para{Why the threshold is sharp.}
Let $m_*$ be the fewest arcs in a feasible tree on the fixed
graph. For costs in $[1,\Gamma]$, the relaxation $0\le x\le1$,
$\sum_e x_e\ge m_*$ has value at least $m_*$ and
$\OPT\le\Gamma m_*$. Nonuniformly we can build $m_*$ into this
polynomial-size LP. Similarly, the constant circuit accepting
exactly when $m_*\le K$ works at factor $\Gamma$. The theorem
precludes a fixed fractional improvement at small sizes, even
for $\Gamma=2$. A vanishing improvement is possible
(\cref{vanishing}).

To get close to $\Gamma$ we need to charge \emph{nearly every}
decision on most paths. We first use the counting argument to
rule out many paths with false answers. On the remaining paths
we charge all the invalid decisions. Throughout the proof we
may increase $C$ and decrease $c$ to satisfy finitely many
requirements.

\subsection{A sparse parity system and its moments}\label{xor}

Write $p=6q$ and $u=3q$. Put $\zeta=\xi/10$ and fix an integer
$b\ge3/\zeta$. We use $p$ blocks of $b$ parity equations on
$u$ bits divided into three sets of $q$ variables. Each equation
uses one variable from each set, and each variable occurs in
$6b$ equations. Write the equations as $A_i\cdot y=b_i$ over
$\F_2$. For $T\subseteq[bp]$, put $A_T=\sum_{i\in T}A_i$
and $b_T=\sum_{i\in T}b_i$ in characteristic two.

We want small sets of rows to behave consistently when added.
This will let us assign moments as if all equations held.
A degree-$d$ \emph{pseudodensity} is a real function $D$ on
the Boolean cube with $\E D=1$ and $\E[D P^2]\ge0$ for every
polynomial $P$ of degree at most $d/2$, under uniform measure.
The function itself may have negative values.

\begin{lemma}\label{system}
There are constants $\sigma,\alpha_0>0$ such that for all
sufficiently large $p$ divisible by six one can arrange the
following, with $K_0=\floor{\sigma p}$ and
$d=4\floor{\alpha_0 p/4}\le u$.
\begin{enumerate}
\item Every assignment violates at least $(1-\zeta)p$ blocks.
A block is violated if any of its equations fails.
\item $A_T\ne0$ for $1\le|T|\le2K_0$, and $|A_T|>d$ for
$K_0<|T|\le2K_0$, where $|A_T|$ is Hamming weight.
\item There is a degree-$d$ pseudodensity $D$ with
$\|D\|_\infty\le2^u$ and
\[
             \E[D(y)(-1)^{A_T\cdot y}]=(-1)^{b_T}
                                      \qquad(|T|\le K_0).
\]
\end{enumerate}
\end{lemma}

\begin{proof}
\emph{Choosing the rows.}
Form $6b$ classes of $q$ rows each and partition the $bp$ rows
into blocks in any fixed way. In each class assign the names
from each variable set to the rows by an independent uniform
permutation. This gives the required occurrence counts.

Fix $j$ rows, with $j\le2K_0\le q/2$, and one variable set.
To obtain a specified parity vector of weight $a\le j$,
distinguish one occurrence of each odd name, pair the remaining
occurrences with equal names and assign a name to each pair.
There are at most $j^a j^{(j-a)/2}q^{(j-a)/2}$ sequences,
counting with multiplicity. Incompatible weights have probability
zero. In the permutation model there are at least
$(q-j)^j\ge(q/2)^j$ equally likely sequences. The probability
of the specified parity is at most
$2^j(j/q)^{(j+a)/2}\le2^j(j/q)^{j/2}$.

By independence across the three sets, for each fixed $v$
\[
 \Prb\{\exists\,T:\ |T|=j,\ A_T=v\}
 \le\binom{bp}{j}8^j(j/q)^{3j/2}
 \le(C_1\sqrt{j/p})^j ,
\]
using $\binom{bp}{j}\le(ebp/j)^j$ and $q=p/6$, with $C_1$
depending only on $b$. Choose $\sigma$ small enough that
$2K_0\le q/2$ and $C_1\sqrt{2\sigma}\le1/4$.
For $v=0$ the sum over $j$ is $o(1)$, using the geometric
bound with ratio $C_1p^{-1/4}$ through $\sqrt p$ and $4^{-j}$
thereafter.

Choose $\alpha_0$ so small that the number of vectors of weight
at most $d$ is at most $2^{\sigma p}$. Indeed, for $0<a\le1/2$,
\[
 \sum_{i\le au}\binom ui\le2^{u\Hh_2(a)}
 \quad\text{and}\quad
 \Hh_2(a)=-a\log a-(1-a)\log(1-a).
\]
The inequality follows by weighting the sum by
$a^i(1-a)^{u-i}\ge2^{-u\Hh_2(a)}$. For these vectors and
$K_0<j\le2K_0$ the total failure probability is at most
$2^{\sigma p}4^{-K_0}=o(1)$. Fix rows satisfying part~2.

\emph{Forcing violations.}
Choose the right sides independently and uniformly. A given
assignment satisfies any specified $\ceil{\zeta p}$ blocks
with probability at most $2^{-b\zeta p}$. A union bound over
assignments and sets of blocks gives failure probability at most
$2^{u+p-b\zeta p}=o(1)$. Fix right sides satisfying part~1.

\emph{Local parity moments.}
Following the parity argument of Schoenebeck~\cite{schoen},
put $\chi_v(y)=(-1)^{v\cdot y}$. Set $a_v=(-1)^{b_T}$ if
$A_T=v$ for some $|T|\le K_0$, and zero otherwise.
The witness $T$ is unique by part~2 applied to a symmetric
difference. Put
\[
                         D(y)=\sum_{v\in\F_2^u}a_v\chi_v(y).
\]
Character orthogonality gives the prescribed moments and
normalization, and summation gives $\|D\|_\infty\le2^u$.

Index $(a_{v+w})_{v,w}$ by vectors of weight at most $d/2$.
If $a_{v+w}$ and $a_{w+z}$ are nonzero, the symmetric difference
of their witnesses represents $v+z$ with at most $2K_0$ rows.
Since $|v+z|\le d$, part~2 forces at most $K_0$ rows. Hence
$a_{v+z}=a_{v+w}a_{w+z}$. The nonzero entries define equivalence
classes, and each diagonal block is the outer product of one
sign vector with itself. The matrix is positive semidefinite.
The indexed characters span polynomials on the cube of degree
at most $d/2$, so this proves positivity on their squares.
\end{proof}

Let $z(y)$ count the violated blocks. The satisfaction indicator
of a block $J$ is
\[
               \prod_{i\in J}\frac{1+(-1)^{b_i}\chi_{A_i}(y)}{2}.
\]
Expand the product. Since $b\le K_0$ for large $p$, every
signed character has expectation one against $D$. Thus each
violation indicator has expectation zero against $D$, whereas
every actual assignment violates nearly all blocks. In symbols,
\begin{equation}\label{moments}
                (1-\zeta)p\le z(y)\le p
                \quad\text{and}\quad \E[D z]=0 .
\end{equation}
\subsection{A test with a unique truthful prefix}\label{coding}

Each of the $u$ variables now takes a symbol in $[N]$. There
is one stage per block. A choice specifies one symbol per
variable in the block, at most $3b$ symbols. A predicate
declares which tuples are valid. The instance is \emph{negative}
if every consistent assignment of symbols violates at least
$(1-\zeta)p$ predicates. The predicates will depend on the cost
or availability input. The test will be fixed.

On a negative instance, consider a sequence with fewer than
$(1-2\zeta)p$ invalid tuples. At least $\zeta p/(6b)$ variables
receive two different symbols. Indeed, choosing one occurrence
per variable to obtain a consistent assignment creates more than
$\zeta p$ new violations. Each needs a disagreement, and each
variable occurs in at most $6b$ blocks.

\para{How many variables to query.}
Put $L=\log N$ and choose
\[
             t=\floor{\frac{L}{p g(p)}},\qquad
             w=\ceil{t/u},\qquad a=\min\{t,u\}.
\]
We seek error $2^{-\Omega(t)}$. We can query $t$ different
variables when $t\le u$. For larger $t$ we query all variables
and use \cref{few} to get collision probability at most $2^{-w}$
from a single query per variable. In both cases $t\le aw\le2t$. The $L$ bits of
a symbol fit the code with parameters $p,w$ since
\[
              L/w\le2upg(p)=p^{2+o(1)}\le p^4
\]
for large $p$, using $t\ge L/(2pg(p))$. Even for arbitrarily
large $w$, a false word must change $\Omega(w)$ field entries.

\para{Sharing a query.}
Choose a uniform $a$-subset of the variables. Give each selected
variable an independent query, shared over all its occurrences.
A response supplies one word of $\mathcal A$ per selected
variable, again shared over its occurrences. Accept every response.
There is at most one completely truthful response, since every
variable occurs. More generally, on a truthful prefix the maps
already used are fixed, even if the response can depend on
future choices.

For the sequence above, the probability that a completely
truthful response exists is at most $2^{-\kappa t}$ for some
$0<\kappa<1$ depending only on the block parameters. To see
this, at least a $\zeta/(3b)$ fraction of variables have a
disagreement. If $a=u$, \cref{few} and independence give the
bound $2^{-wu\zeta/(3b)}$. If $a<u$ then $w=1$. Give weight
$1/2$ to variables with a disagreement and one to the others.
The conditional probability is bounded by the product of the
sampled weights. Its average over the $a$-subsets is at most
the $a$th power of the mean weight, at most $(1-\zeta/(6b))^t$.
Indeed, repeatedly replacing the largest and smallest weights
by their mean preserves the sum of products containing just
one of the pair and can only increase products containing both.
The weights converge to their common mean since each step
decreases the sum of squares by half the squared range.

\subsection{Charging many invalid decisions}\label{records}

A false answer must cost enough in lost outputs that most paths
of a cheap solution are truthful. We first choose the repetition
count to ensure this. Then the unique truthful prefixes let us
charge each invalid decision on the remaining paths.

For each symbol use the $m$ tables of the polynomials $P_{x,j}$
of \cref{polydeg}, of length $M=\ell_Q Q^{d_1}$ with
$\ell_Q=\log Q$. For every output bit of every position take
$R$ independent copies of \cref{record} on its table, where
\[
                         R=\ceil{16(b+1)(\ell_Q+t/m)} .
\]
Pad the $3b$ slots per stage with fixed symbols as needed.
Thus $F=F_0^{3bm\ell_Q R}$. Use the public maps for the queried
bits and their claims. Unselected variables and padding use the
unqueried map. Truthful local answers act bijectively.

Flag the first stage where any claim differs from the word
for its symbol. By \cref{few} the image fraction is at most
$2^{-3mR/4}$. Fix the test and the choices through this flag.
All earlier queried words are truthful. Only the current tuple
can introduce new claimed words, so there are at most $Q^{3bm}$
distinct map prefixes. The sum in~\eqref{flag} is at most
\[
                 Q^{3bm}2^{-3mR/4}
                 =2^{3bm\ell_Q-3mR/4}\le2^{-t}.
\]

\para{Costs and availability.}
Use the graph of \cref{master} with all tuples as choices.
In the cost version multiply the decision cost by $\Gamma$
on invalid tuples. In the availability version delete the
decision arcs of invalid tuples. All other costs and the
private paths are unchanged.

\begin{proposition}\label{tree}
Each consistent symbol assignment gives a fixed inclusion-minimal
feasible tree in the cost version. Its normalized cost is
$p+(\Gamma-1)z_0$ if it violates $z_0$ predicates. If it
violates none, the same tree exists in the availability version
and costs $p$.
\end{proposition}

\begin{proof}
Use the assigned tuple at every reached state and take all
allowed continuations. The $F^{i-1}$ states before stage $i$
pay one in total at a valid stage and $\Gamma$ at an invalid
one. The truthful answers give bijections. Use the corresponding
final arcs to give each terminal one parent. Every reached
final state is used for every test, and every earlier arc lies
on a terminal path. This tree depends only on the assignment.
\end{proof}

\begin{proposition}\label{sound}
Put $J_0=2^{\kappa t}$. On a negative instance the normalized
optimum is at least $J_0/3$ in the availability version and at
least $(1-3\zeta)p\Gamma$ in the cost version, uniformly for
$2\le\Gamma\le\sqrt{J_0}$.
\end{proposition}

\begin{proof}
\emph{Exceptional paths.}
Prune a feasible subgraph of normalized cost $C_*$ as in
\cref{counting}. Select one retained path per terminal and a
certifying response for each ordinary path. The fraction of
terminals reached by private paths, by flagged paths, or by
unflagged paths with fewer than $(1-2\zeta)p$ invalid decisions
is at most $3C_*/J_0$. Indeed $k\ge F^p\ge2^t$ by the choice
of $R$, and decision costs never decrease. The private and flag
charges are therefore each at most $2^{-t}C_*$. For the third
charge, at every final state with such a history the mean number
of completely truthful responses is at most $1/J_0$ by
\cref{coding}. Counting as in~\eqref{charged} gives at most
$C_*/J_0$. In the availability version these cases exhaust the
terminals, proving its bound.

\emph{Counting incidences.}
On each remaining path count one incidence with each invalid
decision it uses. Fix a test and a reached decision at stage $i$.
On unflagged paths the first $i-1$ outputs are determined by
the pruned prefix, since the maps are truthful or unqueried.
Thus this decision can account for at most a fraction $F^{1-i}$
of all output tuples, and an invalid one costs $\Gamma F^{1-i}$.
Counting incidences by decisions and by paths and averaging over
tests gives
\begin{align*}
 C_*/\Gamma&\ge(1-2\zeta)p(1-3C_*/J_0),\\
 C_*&\ge\frac{(1-2\zeta)p\Gamma}{1+3p\Gamma/J_0}
       \ge(1-3\zeta)p\Gamma .
\end{align*}
For the last bound take $C$ in \cref{both} large enough that
$t\ge(C/2)\log p$ implies $3p/\sqrt{J_0}\le\zeta$, and use
$\Gamma\le\sqrt{J_0}$.
\end{proof}

\subsection{Size, degree and two positive costs}\label{sizes}

The expansion must be fixed before we choose predicates. We
first bound its size and then specify which arcs carry the input.

\para{Counting states.}
By \cref{ag} and the parameters of the linear test,
\[
       \log q_0=O(\sqrt{\log p}),\qquad
       \log M=O(\log p),\qquad m\le q_0^3w .
\]
Let $d_M$ be the bit length in \cref{record}. Using
$mR=O_b(m\ell_Q+t)$ and $w\le t$ gives
\[
      p\cdot3bm\ell_Q R\,d_M
         \le pt\,2^{O(\sqrt{\log p\,\log\log p})}=O(L).
\]
The constant in the exponent is independent of $A$ because
the monomial count $b_1^{d_1}$ depends only on $p$. We can
therefore choose $A$ in $g(p)$ to absorb this factor.
There are at most $N^{3b}$ decisions per state. A test takes
at most $u+aw d_1\ell_Q$ bits and a response at most
$am\ell_Q$ bits, both $O(L)$. The original graph, including
private paths, has $N\le N_0\le N^{O(1)}$ vertices and
$k\ge F^p\ge2^t$ terminals.

\para{One graph for both inputs.}
Apply \cref{bounded} before setting the predicates. For
availability only the first arc of each decision chain is
optional. With $K=S(p+1)$ a valid assignment costs at most
$K$ after expansion by \cref{tree}, while projection gives
a lower bound of $SJ_0/3$ on negative instances.

For the cost version start at unit costs. On an invalid
decision of base cost $F^{1-i}$ raise the cost of the first
$SF^{1-i}$ arcs of its chain to $\Gamma$. A projected solution
now costs at most the expanded cost divided by $S$ when invalid
decisions have normalized cost $\Gamma F^{1-i}$. Thus negative
instances cost at least $S(1-3\zeta)p\Gamma$.

Expand a fixed assignment tree from \cref{tree}. Its union
of paths is inclusion-minimal, since each used original vertex
has a unique incoming path and every arc serves a terminal.
For this expanded tree $T$ the new cost is
\begin{equation}\label{expanded}
        S\big(p+(\Gamma-1)z_0\big)+\Delta_T ,
        \qquad 0\le\Delta_T\le S .
\end{equation}
The overhead $\Delta_T$ counts port connections and the extra
arc on each chain. It is independent of the predicates and
$\Gamma$ and bounded as in \cref{bounded}. These graphs still
have at most $N^{O(1)}$ vertices.

\para{Fewer transitions or zero costs.}
To keep $2p+1$ transitions, scale the normalized graph by
$F^{p-1}$, retaining zero costs on free arcs. Then~\eqref{expanded}
holds with $S=F^{p-1}$ and $\Delta_T=0$. For costs in $\{0,1\}$
give each arc its own chain, of length the maximum possible
scaled cost between its layers or one, whichever is larger.
Give the desired number of initial arcs cost one and the
remaining arcs cost zero. Lengths are independent of the
predicates and at most $\Gamma F^{p-1}+1=N^{O(1)}$. Complete
chains project to original arcs, preserving the cost formula.

\para{Common parameters.}
Since $t\ge L/(2pg(p))$ and $\log n=O(L)$, we can take $c>0$
small enough in all these constructions that
\[
       n^{c/(p g(p))}\le
       \min\{(1-\xi)\floor{\sqrt{J_0}},\,J_0/(4(p+1))\}.
\]
For the last assertion of \cref{both} take
$\Gamma=\floor{\sqrt{J_0}}$. The second term ensures a strict
gap in the availability model.

\section{The formulation lower bound}\label{psd}

We compare costs of the fixed trees in \cref{tree} with lower
bounds on the optimum. A common formulation gives a small
factorization of the resulting matrix. We will index costs by
bit strings and trees by subsets of their coordinates, so that
the moments of \cref{system} rule out such a factorization.

Write $\tr$ for the trace. For a nonnegative matrix $M$,
its positive semidefinite rank
$\rankpsd M$ is the smallest $s$ for which there are matrices
$A_i,B_j\in\mathbb S^s_+$ with $M_{ij}=\tr(A_i B_j)$.

\begin{lemma}\label{factor}
Suppose a size-$s_0$ formulation attains factor $\rho$. Take
finitely many costs $w_i$, numbers $a_i\le\OPT(w_i)/\rho$ and
inclusion-minimal feasible trees $T_j$ on the same graph. Then
the matrix with entries $w_i(T_j)-a_i$ has positive semidefinite
rank at most $s_0+1$.
\end{lemma}

\begin{proof}
\emph{Restricting the cone.}
Work on the span of the ranges of the feasible matrices.
Finitely many of their ranges span this space, so their average
$Y_*$ is feasible and positive definite on it. The dimension
is at most $s_0$. In dimension zero the objectives are constant
and the assertion is immediate.

\emph{Representing a nonnegative objective.}
On the affine space $\mathcal L(Y)=b$ in the restricted matrix
space, consider the cone of restrictions of functions
\[
                 Y\longmapsto\tr(PY)+u,\qquad P\succeq0,\quad u\ge0 .
\]
This convex cone is closed. For a convergent sequence of
restrictions, evaluation at $Y_*$ bounds $u$ and, by its
positive minimum eigenvalue, $\tr P$. The representing pairs
therefore have a convergent subsequence.

Suppose an affine function nonnegative on $\mathcal S$ were
outside the cone. A separating linear functional on the
restrictions would be negative on this function and nonnegative
on the cone. Write its value on the constant one as $t\ge0$
and on $\tr(PY)$ as $\tr(PZ)$. Testing rank-one $P\succeq0$
gives $Z\succeq0$. Since the functional annihilates the equations
of the affine space, $\mathcal L(Z)=tb$. For $t>0$ it acts as
$t$ times evaluation at the feasible point $Z/t$. For $t=0$
its value is the slope along the feasible ray $Y_*+sZ$,
$s\ge0$. Neither case permits a negative value on the proposed
function.

Apply this representation to each $\ell_{w_i}-a_i$. Appending
$u_i$ and $1$ as last diagonal entries of $P_i$ and $Y_{T_j}$
respectively gives the factorization.
\end{proof}

For an LP use the vector of its $s_0$ nonnegative slacks.
The possible slack vectors form an affine space intersected
with the nonnegative orthant. An objective bounded below is
constant on each fiber of the slack map, since the fiber
directions are lineality directions. Thus it factors through an
affine objective on the slack space. Diagonal positive semidefinite
matrices give the required representation.

\subsection{The matrix of costs and trees}

For $x\in\{0,1\}^N$ assign bit $x_a$ to symbol $a$. Require
each stage's tuple to satisfy all the block's parity equations
on the bits of its symbols. Every consistent assignment gives
one bit per variable, so~\eqref{moments} makes this a negative
instance. For $2\le\Gamma\le\sqrt{J_0}$ its expanded optimum
is at least $S(1-3\zeta)p\Gamma$.

Order the $u$ variables. For a subset $I=\{i_1<\cdots<i_u\}$
of $[N]$, give variable $j$ symbol $i_j$. Let $T_I$ be the
corresponding expanded tree from \cref{tree}. It violates
$z(x_I)$ blocks under the costs indexed by $x$, where
$x_I=(x_{i_1},\ldots,x_{i_u})$.

Suppose a size-$s_0$ formulation achieves factor
$(1-\xi)\Gamma$. Since $\zeta=\xi/10$, for large $p$
\[
       \frac{\OPT}{(1-\xi)\Gamma}
                \ge S\frac{1-3\zeta}{1-\xi}p\ge S(p+2).
\]
Use $S(p+2)$ in \cref{factor}. Transpose the matrix and divide
by $Sp(\Gamma-1)$, preserving positive semidefinite rank. By
\eqref{expanded} the result satisfies
\[
 M(I,x)=\frac{z(x_I)}p-\frac{2-\Delta_{T_I}/S}{p(\Gamma-1)}
 \quad\text{and}\quad \rankpsd M\le s_0+1 .
\]
For large $p$, \eqref{moments} and $0\le\Delta_{T_I}\le S$
put the entries in $[1/(2p),1]$. Crucially, the overhead is
constant across each row. For uniform independent $I,x$, the
first term has zero expectation against $D(x_I)$ and the
second subtracts at least $1/(p(\Gamma-1))$ in expectation.
Indeed, conditional on $I$, the string $x_I$ is uniform and
$\E D=1$. Hence
\[
             \E_{I,x}[D(x_I)M(I,x)]\le-\frac1{p(\Gamma-1)} .
\]

\subsection{Applying the quantitative rank bound}

We use the contrapositive of Lee, Raghavendra and Steurer's
rank bound~\cite[Theorem~3.1]{lrs}. Let $u,d>1$, $N>2u$
and $0<\varepsilon\le1$. The matrix has rows indexed by
$u$-subsets of $[N]$, columns indexed by $N$-bit strings and
entries in $[0,1]$. For a degree-$d$ pseudodensity $D$ on $u$
bits, if $\E_{I,x}[D(x_I)M(I,x)]<-\varepsilon$, then
\begin{equation}\label{rank}
 \frac{(\rankpsd M)^2}{\E M}>
 \left(\frac{c_0\varepsilon N}{d u^2\|D\|_\infty\log N}\right)^{d/2}
 \left(\frac{\varepsilon}{\|D\|_\infty}\right)^3 .
\end{equation}
Here $\E M$ is the average entry and $c_0>0$ is universal,
adjusting for the logarithm base. Their theorem bounds the
correlation below by $-\varepsilon$ whenever the left side
does not exceed the right side.

Take $\varepsilon=1/(2p(\Gamma-1))$. Using $\|D\|_\infty\le2^u$,
$\Gamma\le\sqrt{J_0}$ and $t\le L/(p g(p))$, we have
\[
    \log(2p(\Gamma-1)\|D\|_\infty)
             \le\log(2p)+2t+u\le L/8
\]
for large $p$, since $u=p/2$ and $L\ge Cp g(p)\log p$.
Thus $\varepsilon/\|D\|_\infty\ge N^{-1/8}$. As $d,u\le L$,
the polynomial factors in $L$ cost at most another $N^{1/8}$
in the first base of~\eqref{rank}. This base is at least
$N^{3/4}$. With $\E M\ge1/(2p)$ we get
\[
            (\rankpsd M)^2\ge(2p)^{-1}N^{3d/8-3/8}.
\]
Since $d=\Omega(p)$ and $n\le N^{O(1)}$, the bound
$s_0+1\ge N^{\Omega(p)}$ proves the formulation assertion,
with constants depending only on $\xi$. The same argument uses
\eqref{expanded} with zero overhead in the other two cost
representations of \cref{sizes}.

\section{The monotone circuit lower bound}\label{circuit}

Compare an input selecting a consistent assignment with one
testing parity blocks. A monotone circuit separating the two
can be followed from the output to an input bit that identifies
a violated block. We first show that finding such a block
requires remembering many variables, then turn this width bound
into a size bound for the circuit.

\subsection{A search problem of large width}

A search problem $\mathcal P$ assigns one or more valid outputs
to each input. A directed acyclic graph solving it associates
a set of inputs with each node. The root set is the full domain.
Each internal node has two children whose sets together cover
its set. Each leaf specifies an output valid throughout its set.

On $v$ bits a conjunction is the set of assignments extending a
partial assignment. Its width is the number of fixed bits. We
also allow the empty set. Let $w(\mathcal P)$ be the minimum
possible maximum width in a solving graph using conjunctions.

On a product domain a \emph{triangle} has the form
$\{(x,y):a(x)>b(y)\}$ for arbitrary real functions on the
respective inputs. Negating both functions gives the equivalent
convention with $<$. A triangle graph uses these sets and its
size is its number of nodes.

\para{Index composition.}
For an alphabet of size $m_{\mathrm{ind}}$, the first input
chooses $x_j\in[m_{\mathrm{ind}}]$ for each $j\in[v]$. The
second supplies a table $y_j:[m_{\mathrm{ind}}]\to\{0,1\}$
per coordinate. The task is to solve $\mathcal P$ on
$(y_1(x_1),\ldots,y_v(x_v))$. For a sufficiently large fixed
integer $C_{\mathrm{ind}}$ and $m_{\mathrm{ind}}=v^{C_{\mathrm{ind}}}$,
the lifting theorem of Garg, G\"o\"os, Kamath and
Sokolov~\cite[Theorem~2]{ggks} gives a lower bound on the
size of every triangle graph for this composition of
\begin{equation}\label{ggks}
                          v^{\Omega(w(\mathcal P))}.
\end{equation}

Take $v=\floor{N^{1/C_{\mathrm{ind}}}}$ and ask for a violated
block of the system in \cref{xor} on the first $u$ bits. Ignore
the other bits. The size condition in \cref{both} gives $v\ge u$
for large $p$. Then $m_{\mathrm{ind}}\le N$ and
$\log v=\Omega(\log N)$. Padding cannot reduce the necessary
width, since fixing the unused bits to zero in a solving graph
never increases its width.

\begin{lemma}\label{width}
For this violated-block search problem, $w(\mathcal P)>d/3$.
\end{lemma}

\begin{proof}
\emph{Which assignments extend.}
It suffices to work on the first $u$ bits. For a set $X$ of
at most $d$ variables, impose all equations
\[
 A_T\cdot y=b_T \qquad
 (|T|\le K_0,\ \operatorname{supp}(A_T)\subseteq X),
\]
where the support consists of nonzero coordinates. The left
sides form a vector space. Adding two witnesses uses at most
$2K_0$ rows, and the sum has weight at most $d$. By \cref{system}
the symmetric difference thus has at most $K_0$ rows. Witness
uniqueness makes the right side a linear functional, so the
equations are consistent.

Every satisfying assignment on $X$ extends to one satisfying
the corresponding equations on any $Y\supseteq X$ of size at
most $d$. The prescribed values on the coordinate unit vectors
of $X$ define a linear functional on their span. It agrees with
the equation functional on the intersection with the equation
space on $Y$, since every vector in that intersection already
specifies an equation on $X$. Combine the two functionals and
extend to the full coordinate space on $Y$.

\emph{Following a path.}
Suppose the graph has width at most $d/3$. Starting at the root,
maintain an assignment to the variables of the current conjunction
satisfying both it and the imposed equations. Extend to the
union of the current and both children's variable sets, of size
at most $d$. Complete arbitrarily outside this union. Some child
contains this input. Restrict to its variables to preserve the
invariant. Empty sets are never selected.

At a leaf extend also to the variables of its claimed violated
block. This uses at most $d/3+3b\le d$ variables for large $p$.
Every row of that block is imposed. Completing arbitrarily now
gives an input of the leaf satisfying the entire block, a
contradiction.
\end{proof}

By~\eqref{ggks} and $d=\Omega(p)$ the lifted problem requires
triangle graph size $N^{\Omega(p)}$.

\subsection{From two circuit inputs to a search graph}

On the graph of \cref{sizes} set $K=S(p+1)$. To permit a tuple,
enable its decision chains in the availability model or discount
the designated arcs of those chains in the cost model. All other
arcs are available at cost one.
\begin{itemize}
\item From the first input $x$ form $P_x$ by permitting only
the tuple specified by $x$ on the incident variables of each
stage. This is a consistent assignment, so $\OPT(P_x)\le K$.
\item From the second input $y$ form $Q_y$ by extending each
table to $[N]$ by zeros. Permit a tuple at a stage exactly when
evaluating the incident variables' tables at their assigned
symbols satisfies that block. Every consistent assignment gives
one bit per variable, so at least $(1-\zeta)p$ predicates fail
by \cref{system}. Hence $\OPT(Q_y)$ is at least $SJ_0/3$ for
availability and $S(1-3\zeta)p\Gamma$ for discounts.
\end{itemize}
Both inputs ignore padded positions. The lower bounds strictly
exceed the corresponding gap thresholds by \cref{sizes} and
$(1-3\zeta)p>(1-\xi)(p+1)$ for large $p$.

A separating monotone real circuit gives a triangle at each
gate $g$, consisting of the pairs for which $g(P_x)>g(Q_y)$.
At the output the triangle is the full product. Each internal
triangle is covered by its children's triangles, since if neither
input increased then neither could the output. Use the same
child twice at a unary gate. Constants have empty triangles.

At an input node in a nonempty triangle the arc is enabled or
discounted on $P_x$ and disabled or expensive on $Q_y$. It belongs
to a decision chain for the tuple selected by $x$ that fails
the predicate of $y$. Its block is violated by the composed bits
$y_j(x_j)$ throughout this triangle. Label the leaf by that
block and assign arbitrary labels to empty leaves. This gives a
triangle graph of at most the circuit size. By \cref{width}
and~\eqref{ggks} the circuit has size $N^{\Omega(p)}$.

\begin{proof}[Conclusion of \cref{both}]
\Cref{sizes} gives $N\le n\le N^{O(1)}$ and ensures that the
ranges in \cref{psd,circuit} contain the asserted factors.
Their lower bounds $N^{\Omega(p)}$ are $n^{\Omega(p)}$, with
constants depending only on $\xi$. Choose $c$ small enough
for all the conclusions simultaneously.
\end{proof}

\section{Formulation size and hierarchy rounds}\label{scope}

First compare the two models of \cref{models} with unrestricted
algorithms. An algorithm that changes its relaxation with the
costs need not give common tree representatives. For such
algorithms \cref{fptmain,joint} use computational assumptions.
For common formulations and monotone circuits the following
bounds are unconditional.

\begin{corollary}
For every fixed $\nu>0$ and every sufficiently large constant $a$,
size $n^a$ is insufficient for factor $n^{1/a^{1+\nu}}$ in either
model. No polynomial-size family achieves factor $n^{o(1)}$.
\end{corollary}

\begin{proof}
Fix $\xi=1/4$ and choose a multiple of six $p$ with
$2a/c\le p<2a/c+6$. Then $cp\ge2a$ and
$c/(p g(p))=a^{-1+o(1)}$ since $g(p)=p^{o(1)}$.
Apply \cref{both} to the integral costs for formulations and
availability for circuits. For two costs take
$\Gamma=\floor{n^{c/(p g(p))}}$. The strict slack above
$1/a^{1+\nu}$ absorbs rounding and the factor $1-\xi$.
For any fixed polynomial size choose $a$ larger than its degree.
\end{proof}

\begin{corollary}
For fixed $\eta,\gamma\ge0$ with $\eta+\gamma<1$, neither model
permits size $2^{O((\log n)^{1+\eta})}$ and factor
$2^{O((\log n)^\gamma)}$ simultaneously.
\end{corollary}

\begin{proof}
Fix $\xi=1/4$ and $\eta<\theta<1-\gamma$. Round
$p=(\log N)^\theta$ up to a multiple of six. The size condition
of \cref{both} holds because $p g(p)\log p=(\log N)^{\theta+o(1)}$.
As $\log n=\Theta(\log N)$, the log factor is
$(\log n)^{1-\theta+o(1)}$ and the log size lower bound is
$\Omega((\log n)^{1+\theta})$. Both exceed the proposed bounds
on the respective logarithms.
\end{proof}

\subsection{Linearly many levels on shallow graphs}\label{depthcor}

The number $H$ of layer transitions also determines the number
of rounds needed to achieve the layered guarantee. Allow
nonnegative integer costs with $O(\log n)$ bits, including zero.
The flow formulation has binary variables $x_e$ for selected
arcs and a binary unit flow $f^t$ from $r$ to each terminal $t$.
In addition to flow conservation, impose
\[
 f_e^t\le x_e
 \quad\text{and}\quad
 \sum_{e\in\delta^-(v)} x_e\le1\quad(v\ne r),
\]
where $\delta^-(v)$ and $\delta^+(v)$ denote the incoming and
outgoing arcs. Every arborescence gives such a point via its
unique paths. For a sufficiently large absolute $A$ set
\[
                  g_0(H)=2^{A\sqrt{\log H\,\log\log H}} .
\]

\begin{corollary}\label{layertrade}
For absolute constants $A$ sufficiently large and $c>0$
sufficiently small, the following hold for all sufficiently
large integers $H$.
\begin{enumerate}
\item On graphs with $H$ transitions there is a common LP of
size $n^{H+O(1)}$ and a deterministic $n^{O(H)}$-time algorithm,
both of factor $O(H\log(2k))$.
\item For arbitrarily large $n$ there are such graphs on which
factor $n^{c/(H g_0(H))}$ requires size $n^{cH}$ in every
common LP or SDP. In particular, guaranteeing $O(H\log(2k))$
for all costs on these inputs requires $\Omega(H)$ rounds of
Sherali--Adams or Lasserre on the flow formulation with indegree
bounds.
\item Under \cref{xorhyp}, for any positive functions $f_1,f_2$
of $H$, no algorithm in time $f_1(H)n^{cH}$ attains factor
$f_2(H)n^{c/(H g_0(H))}$ on these graphs. \Cref{sdhyp} gives
the same exclusion, with constants allowed to depend on $\beta$.
\end{enumerate}
With \cref{better} one can instead use
$g_0(H)=2^{A(\log\log(4H))^2}$.
\end{corollary}

\begin{proof}
\emph{Size.}
Part~1 uses the actual path tree of \cref{upperprod}. For part~2
choose $p$ the largest multiple of six with $2p+1\le H$. Start
with the graph of $2p+1$ transitions in \cref{both} and prepend
a mandatory free path for the remaining transitions. This
preserves optima and all tree costs. A common formulation on
the new graph would serve on the old one by extending each
representative tree along this path. The sizes differ by at
most a constant factor and $p=\Theta(H)$. Scaling the normalized
costs by $F^{p-1}$ uses $F^p\le k\le n$, and the multiplier
in \cref{sizes} is polynomial in $n$. Thus the integral costs
have $O(\log n)$ bits. Adjusting $A,c$ gives the stated bound.

\emph{Levels.}
The formulation has polynomially many variables and constraints
independent of costs. At round $\ell$, Sherali--Adams uses
products of $O(\ell+1)$ literals with the base constraints.
Lasserre uses moment and localizing matrices indexed by monomials
of degree $O(\ell+1)$ in polynomially many blocks. Counting
monomials gives size $n^{O(\ell+1)}$ in either case, taking a
block diagonal SDP in the latter. Evaluation moments of the
tree points give common representatives. The size comparison
also applies to continuous flow variables whenever the lift
retains these representatives.

For fixed $H$ and arbitrarily large $n$, the excluded factor
exceeds any fixed multiple of $H\log(2k)$ since $k\le n$.
Comparing sizes gives $\ell=\Omega(H)$. The comparison also
works on the families of \cref{both} with growing
$H\le(\log n)^{1-\delta}$ for fixed $\delta>0$. Indeed
$\log n/(H g_0(H))\ge(\log n)^{\delta-o(1)}$ dominates
$\log\log n$.

\emph{Unrestricted algorithms.}
For part~3 use the proof of \cref{degree} with this $p$ before
unit conversion. \Cref{counting} already gives a gap of at least
$2^w/(3p)$. Scale by $F^{p-1}$ and prepend the same path.
For fixed $p$ and large $N$, size and reduction time are at
most $N^{C_1}$ and the log gap is at least
$\log N/(C_2pg_1(p))$ for absolute $C_1,C_2$. Since $p=\Theta(H)$
we may choose $A$ large and $c$ small enough that
\[
          C_1 cH\le p/6
          \quad\text{and}\quad
          \frac{C_1 c}{H g_0(H)}\le\frac1{2C_2pg_1(p)} .
\]
At fixed $H$ the slack absorbs $f_1(H),f_2(H)$ as $N$ grows.
Including the fixed reduction exponent gives the prohibited
XOR search in time $O(N^{p/3})$. For decoding use \cref{sd}
and decrease $c$ so that $C_1 cH/p<\beta/2$.
With $N=2^{\ceil{s/p}}$ even polynomially many trials at this
fixed $p$ take time $O(2^{\beta s})$. \Cref{better} improves
both $g_1$ and $g_0$ by the same substitution.
\end{proof}

\para{Why linearly many rounds suffice.}
For completeness we give the moment argument relating the
hierarchies to the path tree~\cite{roth,fr}. We need capacities
whose total charge to an original arc is at most its fractional
value, and path masses summing to one separately for each
terminal. The indegree bound will give both properties.

Let $\widetilde{\E}$ be the lifted moment functional. For
each path prefix $P$ from $r$ put
\[
 u_P=\widetilde{\E}\prod_{e\in P}x_e
 \quad\text{and}\quad
 m_P^t=\widetilde{\E}\prod_{e\in P}f_e^t ,
\]
with empty products one. We use nonnegativity of monomial
moments and the original constraints multiplied by monomials
of degree at most $H$, reducing squares by the Boolean equations.
These hold after $O(H)$ levels in both hierarchies.
Sherali--Adams includes the lifted inequalities. For Lasserre
a monomial equals its square on the Boolean cube, so the moment
and localizing matrices through degree $2H+2$ suffice.

Replacing flow factors by arc factors one at a time, using
$f_e^t\le x_e$ times the remaining product, gives
$0\le m_P^t\le u_P$. Capacities decrease weakly under extension
by $x_e\le1$. For terminal $t$ in layer $h_t$, the unit flow
at the root gives $\sum_{e\in\delta^+(r)}m_{(e)}^t=1$.
Take a nonempty prefix $P$ of length less than $h_t$, ending
at $v$. Write $F_P^t=\prod_{a\in P}f_a^t$. The last arc
of $P$ already occurs in this product. Idempotence and the
indegree bound give
\[
 m_P^t
 \le\sum_{e\in\delta^-(v)}\widetilde{\E}[F_P^t f_e^t]
 \le\sum_{e\in\delta^-(v)}\widetilde{\E}[F_P^t x_e]
 \le m_P^t .
\]
Multiplying conservation by $F_P^t$ now gives
$\sum_{e\in\delta^+(v)}m_{Pe}^t=m_P^t$. At layer $h_t$ the
unit flow has already delivered its demand. Summing conservation
through that layer gives zero outgoing flow in expectation,
so every incoming flow moment there at a vertex other than $t$
is zero by conservation and nonnegativity. Hence the path
masses ending at $t$ sum to one and satisfy the descendant
constraints. Carry them unchanged along any free padding chains.

Finally let $\mathcal P_e$ consist of root paths whose last arc
is $e$. Then
\[
                   \sum_{P\in\mathcal P_e}u_P\le\widetilde{\E}x_e .
\]
For each fixed suffix, sum over one-arc extensions backwards.
The indegree inequality multiplied by the suffix product bounds
this sum of moments by the suffix moment. Iterate back to layer
zero. Discard unusable prefixes and apply the rounding of
\cref{upperprod} with congestion one. This proves the lifted
$O(H\log(2k))$ bound, also with zero costs, and gives the
claimed $\Theta(H)$ order together with \cref{layertrade}.

\section{Selecting a formulation after seeing the costs}\label{advice}

How much can we gain by adapting a formulation to its inputs?
First let the selection depend on both the costs and a proposed
tree. We measure this dependence by communication, with unrestricted
local computation. Then we obtain a sharper bound for a selector
that sees only the costs.

\para{A protocol for selecting the formulation.}
Fix a target factor $\rho\ge1$.
\begin{enumerate}
\item A party holding $w$ and a party holding $T$ exchange at
most $b_0$ bits in a deterministic binary protocol tree. At
each internal node the designated party sends one bit depending
on its own input and the transcript so far.
\item Each complete transcript selects an SDP of size at most
$s_0$. At this transcript the affine objective may depend on
$w$, and the feasible representative may depend on $T$. Only
for pairs reaching the transcript must the objective at the
representative equal $w(T)$. For every cost vector reaching it,
the infimum must be at least $\OPT(w)/\rho$.
\end{enumerate}
The same tree may have different representatives under different
transcripts. For example, a procedure may branch on cost information
and then choose a different LP for each class of trees. All bits
specifying the branch count toward $b_0$.

\begin{corollary}\label{interactive}
On the graphs and costs of \cref{both}, part~1, with
$\rho=(1-\xi)\Gamma$, every such scheme satisfies
\[
                        b_0+\log(s_0+1)\ge c' p\log n
\]
for a constant $c'>0$ depending only on $\xi$. This includes
a selection using $b_0$ bits from the cost input alone and a
common LP or SDP with $b_0$ extra binary variables constrained
to be integral.
\end{corollary}

\begin{proof}
Each transcript selects a rectangle of costs and trees. Initially
the product is unrestricted and a message restricts only the
sender's set. On each nonempty final rectangle apply
\cref{factor} with the thresholds of \cref{psd}. Its proof needs
only the local tree representatives. Extend the factors by zero
on other rows and columns. The rectangles partition the entries,
so direct sums of the factors give the whole matrix. At most
$2^{b_0}$ transcripts give positive semidefinite rank at most
$2^{b_0}(s_0+1)$. Now apply the rank lower bound in \cref{psd}.

For binary variables the tree party sends the values in its
representative. Fixing them leaves a convex formulation whose
infimum can only increase. The same argument applies to bounded
integer variables by counting the bits specifying their values.
\end{proof}

\subsection{How many cost strings can one formulation handle?}\label{pricevc}

In \cref{psd} a string of just $N$ bits specifies every cost.
We will show that essentially all $N$ bits are needed to select
a small formulation. A large family of successful strings has high VC dimension.
It realizes every pattern on a large subset of positions.
There we recover the earlier rank or search lower bound.

\begin{theorem}\label{shattered}
Use the graphs and parameter range of \cref{both}. Fix
$0<\lambda<1$. There is an $a_\xi>0$ depending only on $\xi$
such that the following hold for all sufficiently large $p$
depending on $\lambda,\xi$. Use one string $x\in\{0,1\}^N$
to assign bits to symbols for every variable as in \cref{psd}.
Write $w(x)$ for the resulting costs and fix any $\Gamma$ in
part~1 of \cref{both}.
\begin{enumerate}
\item A common LP or SDP of size at most $n^{a_\xi\lambda p}$
can achieve factor $(1-\xi)\Gamma$ on at most $2^{N^\lambda}$
of the $2^N$ strings. The same holds for a protocol of
\cref{advice} if $2^{b_0}(s_0+1)\le n^{a_\xi\lambda p}$.
Exact representation and the lower bound on the objective
are required only for costs on which the scheme succeeds.
\item A monotone real circuit of this size accepting the
positive inputs of \cref{circuit} for every consistent assignment
in $[N]^u$ can reject at most $2^{N^\lambda}$ of the negative
inputs indexed by these strings. This holds for discounts and
availability at the respective gaps of \cref{both}. Each negative
input uses the same bit table $x$ at all variables with the
predicate of the corresponding stage.
\end{enumerate}
\end{theorem}

\begin{proof}
\emph{Shattering.}
Suppose $\mathcal U\subseteq\{0,1\}^N$ contains more than
$2^{N^\lambda}$ strings handled correctly. A set of positions
is \emph{shattered} if every pattern on it occurs in the family.
By the Sauer--Shelah bound~\cite{sauer}, some $J\subseteq[N]$
of size $M=\floor{N^{\lambda/2}}$ is shattered.

Indeed, every family shatters at least as many sets as it has
strings. Split by the last bit and delete that bit. Any set
shattered by the union of the two resulting families was already
shattered, and a set shattered by their intersection also gives
a shattered set including the last position. Induction from
dimension zero and inclusion--exclusion prove the assertion.
Without such a $J$, the family would therefore have size at most
\[
             \sum_{i<M}\binom Ni\le N^M<2^{N^\lambda}
\]
for large $N$, since $M\log N=o(N^\lambda)$.

\emph{Formulations.}
Keep one extension in $\mathcal U$ of each pattern on $J$.
Restrict the trees to the $u$-subsets of $J$, ordering $J$
increasingly. Entry $(I,x)$ reads only $x_I$ and the overhead
is fixed by $I$. Thus the restricted matrix has exactly the
form of \cref{psd} with $M$ in place of $N$. Every retained
objective satisfies the required lower bound.

The code and graph are unchanged. As $t\le L/(p g(p))$,
$u=p/2$ and $L=\log N\ge Cp g(p)\log p$, for large $p$
depending on $\lambda$ we have
\[
 \log(2p(\Gamma-1)\|D\|_\infty)
            \le\log(2p)+2t+u\le(\log M)/8 .
\]
Also $M>2u$ and $d,u\le\log M$. Applying~\eqref{rank} as before
gives rank at least $M^{\Omega_\xi(p)}=n^{\Omega_\xi(\lambda p)}$.
For protocols use the rectangle factorization of \cref{interactive}.
Taking $a_\xi$ small enough gives the contradiction.

\emph{Circuits.}
To represent $u$ different tables by one string, give each
variable a disjoint set of $\floor{M/u}$ positions in $J$.
Use~\eqref{ggks} with
\[
 v=\floor{\floor{M/u}^{1/C_{\mathrm{ind}}}}
 \quad\text{and}\quad m_{\mathrm{ind}}=v^{C_{\mathrm{ind}}}.
\]
Since $\log u=o(\log M)$, we have $v\ge u$ and
$\log v=\Omega(\lambda\log N)$. The first party's index at
each variable chooses a symbol in its set. The second party
fills the first $m_{\mathrm{ind}}$ positions of that set with
its table, puts zeros in the unused positions of $J$ and
extends to a string in $\mathcal U$. Ignore the padded
variables as in \cref{circuit}.

The circuit accepts the positive input by assumption and rejects
the chosen extension. On the selected symbols the global string
implements the separate tables. The triangle graph therefore
solves the same lifted problem and has size at least
$v^{\Omega_\xi(p)}=n^{\Omega_\xi(\lambda p)}$, again a
contradiction.
\end{proof}

\begin{corollary}\label{menu}
On the two-cost family of \cref{shattered}, let $b_*$ be the
minimum number of bits sufficient to select a formulation of
size at most $n^{a_\xi\lambda p}$ giving factor $(1-\xi)\Gamma$
on every input. For large enough $p$,
\[
                        N-N^\lambda\le b_*\le N .
\]
The upper bound gives the exact optimum value nonuniformly.
A formulation chosen at random independently of the costs
succeeds on a uniform string with probability at most
$2^{-N+N^\lambda}$.
\end{corollary}

\begin{proof}
The $2^{b_*}$ choices cover at most $2^{b_*+N^\lambda}$ strings
by \cref{shattered}. Conversely, specify a generating string in
$N$ bits, choosing any preimage if necessary. For each resulting
$w$, use the box $0\le x_e\le1$ with one additional inequality
$\sum_e w_e x_e\ge\OPT(w)$. This polynomial-size LP contains
all feasible tree incidence vectors and is exact at these costs.
It uses a separate nonuniform description for each choice.
For the probability bound, divide the number of successful
strings for a fixed formulation by $2^N$ and average over
the independent randomness.
\end{proof}

In particular, the lifted LPs and SDPs of \cref{depthcor}
have gap exceeding $(1-\xi)\Gamma$ on a uniform string with
probability at least $1-2^{-N+N^\lambda}$ whenever their
size is within the stated limit.

\section{The size--approximation product at every pair of limits}\label{modprod}

The time bound in \cref{joint} concerns a single algorithm over
a sequence of input limits. For the two models of \cref{models}
we obtain an unconditional bound separately at each pair of
limits, even allowing a different nonuniform choice for each.
The key is to let the length of a symbol grow independently
of the number of terminals.

\begin{theorem}\label{envsize}
Fix one of the two models of \cref{models}, including either
circuit variant. Suppose size $S$ and factor $\rho\ge1$ suffice
on all graphs with at most $n$ vertices and at most $k$ terminals
of the corresponding type in \cref{both}. Use all integer
$\Gamma\ge2$ in the two-cost setting and all budgets for circuits.
There is an absolute $C$ such that for all sufficiently large
$n$ and every $2\le k\le n$,
\[
          \log\max\{n,S\}\,\log(2\rho)
              \ge\frac{\log n\log k}{2^{C\psi(\log n)}} ,
\]
where $\psi$ is either function in \cref{sd}, with the same
choice of encoding construction. For the protocols of
\cref{interactive} replace $S$ by $2^{b_0}(s_0+1)$.
\end{theorem}

\begin{proof}
Write $x=\log n$, $y=\log k$, $R_0=\log(2\rho)$ and fix
$\xi=1/4$ so that all constants in \cref{both} are absolute.
We choose the symbol length $L$ to use a constant fraction of
$x$ and the test parameter $t$ to overcome the requested ratio.
The terminal limit determines the number of blocks $p$. With
sufficiently large absolute $C_L,C_t,C_A$, set
\[
 L=\floor{x/C_L},\quad N=2^L,\quad
 t=\ceil{C_t(R_0+\log(2x))},\quad
 A=2^{C_A\psi(x)},\quad p=6\floor{\frac{y}{6tA}} .
\]
If $p$ is below a fixed threshold, then
$y=O(tA)=O(R_0 A\log(2x))$. The trivial
$\log\max\{n,S\}\ge x$ gives the result by increasing $C$.
Assume henceforth that $p$ exceeds the constant thresholds
of the construction.

\emph{Fitting both limits.}
Keep $u=p/2$, $a=\min\{t,u\}$ and $w=\ceil{t/u}$ for the
sparse system and test. In the \emph{code only}, replace $p$
by $\ceil{x}$. Even with $w=1$ this accommodates an $L$-bit
symbol. Use the original code and encodings for $\psi_0$ or
the parameters of \cref{better} for $\psi_1$. In either case
$mR=O_b(m\log Q+t)$ for the repetition count of \cref{records}.
Thus the logarithms of the encoding and output universe sizes
per stage are at most $t2^{O(\psi(x))}$. As $aw\le2t$, the
test and response lengths of \cref{sizes} are at most
$O(p)+t2^{O(\psi(x))}$. Distance and collision still give
the flag and truthful-response bounds $2^{-t}$ and
$2^{-\kappa t}$ with the same $\kappa$.

Only encodings persist between stages. The choices at any state
take at most $3bL$ bits. Thus for an absolute $C_0$, the
terminal and expanded vertex counts $k',n'$ satisfy
\[
       \log k'\le pt2^{O(\psi(x))}
       \quad\text{and}\quad
       \log n'\le C_0 L+pt2^{O(\psi(x))}.
\]
Choose $C_L>2C_0$ and $C_A$ large enough that both terms
of the form $pt2^{O(\psi(x))}$ are at most $y/2$. This gives
$k'\le k$ and $n'\le n$ since $ptA\le y\le x$.

\emph{Applying the lower bounds.}
Put $J_0=2^{\kappa t}$. For sufficiently large $C_t$, the
$R_0$ and $\log(2x)$ terms in $t$ ensure, using $p\le x$,
\[
 \rho\le\min\{(1-\xi)\floor{\sqrt{J_0}},\,J_0/(4(p+1))\}
 \quad\text{and}\quad 3p/\sqrt{J_0}\le\zeta .
\]
Use $\Gamma=\floor{\sqrt{J_0}}$ for costs. Since $ptA\le x$
and $A$ tends to infinity, $t+p=o(L)$ uniformly in this case.
Thus $\log(2p)+2t+u\le L/8$ for the rank estimate, and
$\floor{N^{1/C_{\mathrm{ind}}}}\ge u$ with
$\log\floor{N^{1/C_{\mathrm{ind}}}}=\Omega(L)$ for lifting.
The proofs of \cref{psd,circuit} give $\log S=\Omega(pL)$.
For protocols use the rectangle factorization in \cref{interactive}.

Now $p=\Omega(y/(tA))$ and $t=O(R_0\log(2x))$, since $R_0\ge1$.
Multiplying by $R_0$ yields the bound after absorbing $A\log(2x)$
and constants into $2^{C\psi(x)}$.
\end{proof}

The fixed graphs in the proof use just two positive costs, or
unit costs with optional arcs for the availability model.

\section{Strict improvements for two costs}\label{vanish}

The exact computational threshold of \cref{reopt} and the
nonuniform size lower bound of \cref{both} have different scopes.
Even for $\Gamma=2$, a nonuniform formulation can improve the
factor strictly on every fixed graph. We first quantify what
preprocessing makes this possible and then bound the size needed
as a function of the improvement.

\begin{proposition}\label{vanishing}
Let $m\ge1$ be the minimum number of arcs in a feasible tree of
a fixed graph. For $1\le d\le m$ there is a common LP of size
$n^{O(d)}$ for costs in $[1,\Gamma]$ with factor at most
\[
            \frac{\Gamma m}{m+(1-1/\Gamma)d}
                 \le\Gamma-\frac{(\Gamma-1)d}{m+d}.
\]
For two costs the same bound holds for a monotone gap circuit
of size $n^{O(d)}$. In particular, polynomial size suffices for
a strict improvement when $\Gamma>1$.
\end{proposition}

\begin{proof}
For each $d$-arc set $J$ and each cardinality $s$ for which some
inclusion-minimal feasible tree of size $s$ contains $J$, store
one such tree $T_{J,s}$. Also store one tree of size $m$. This
preprocessing is independent of costs and need not be efficient.

Take a simplex over the stored pairs $(J,s)$, projecting its
vertices to $(s/d)\1_J$. A tree of size $s$ is represented by
the uniform distribution on its $d$-subsets at that size. Each
of its arcs has inclusion probability $d/s$, so this gives the
exact incidence vector. Individual projected vertices can have
coordinates above one. Optional box constraints preserve the
tree representatives and only strengthen the lower bound.

For a minimizing pair in the simplex write $V_*=(s/d)w(J)$.
Since $w(J)\ge d$, we have $V_*\ge s$. The stored extension costs
at most $w(J)+\Gamma(s-d)$ and the stored minimum-cardinality
tree costs at most $\Gamma m$. Thus
\begin{align*}
 \frac{\OPT}{V_*}
   &\le\min\left\{\frac{w(J)+\Gamma(s-d)}{V_*},
                              \frac{\Gamma m}{V_*}\right\}\\
   &\le\min\left\{\Gamma-\frac{(\Gamma-1)d}{s},
                              \frac{\Gamma m}{s}\right\}.
\end{align*}
The first function of $s$ is nondecreasing and the second
decreasing. Their intersection at $s=m+(1-1/\Gamma)d$ bounds
the minimum from above. The resulting saving is
$(\Gamma-1)d/(m+(1-1/\Gamma)d)\ge(\Gamma-1)d/(m+d)$.

There are at most $n\binom{|E|}d$ pairs. For a circuit accept
if some pair has $(s/d)w(J)\le K$. With $\Gamma>1$ this is a
threshold on the number of discounts in $J$, followed by an OR
over pairs. Use binary addition and nondecreasing threshold
gates. For $\Gamma=1$ the answer is constant. The simplex
value is at most $\OPT$, and the ratio bound ensures rejection
above the claimed gap.
\end{proof}

The input of \cref{reopt} supplies one optimum and a certificate.
It provides no information on which other arc sets extend to
feasible trees of each cardinality.

\subsection{The size needed for a vanishing fractional improvement}\label{saving}

The constants in \cref{both} depend on a fixed fractional
improvement $\xi$. We now allow the requested improvement to
tend to zero. To keep the estimates uniform we increase the
number of variables per equation and test every variable by
sampling bits of a codeword.

\begin{theorem}\label{smallsave}
Let $x=\log n$, $0<\epsilon\le1/4$, and let $2\le\Gamma\le x^2$
be an integer. Suppose size $S$ suffices on every graph with
at most $n$ vertices of the two-cost type in \cref{both} for
factor $(1-\epsilon)\Gamma$ at costs $\{1,\Gamma\}$. Use common
LPs or SDPs, or monotone real circuits on discount bits for
all budgets. For an absolute $C$ and all sufficiently large $n$,
\[
          \log\max\{n,S\}\ge\frac{\epsilon x^2}{2^{C\psi(x)}} ,
\]
with either choice of $\psi$ and the corresponding encodings
of \cref{sdproduct}.
\end{theorem}

Already for costs one and two, saving a fraction
$1/(\log n)^\alpha$ for fixed $0<\alpha<1$ requires size
at least $2^{(\log n)^{2-\alpha-o(1)}}$. Thus the worst-case
fractional improvement guaranteed by any polynomial-size family
is at most $(\log n)^{-1+o(1)}$.

\begin{proof}
Choose a sufficiently large absolute $C_0$ and put
$A=2^{C_0\psi(x)}$. If $\epsilon x\le A^3$, the trivial lower
bound $x$ suffices for $C\ge3C_0$. Otherwise take
\[
 p=\floor{x/A},\quad N=2^p,\quad \ell=\ceil{\log p},\quad
 b=4\ell,\quad q=\floor{\epsilon p/(32\ell)},\quad u=\ell q .
\]
For both choices of $\psi$, $A=x^{o(1)}$ dominates every fixed
power of $\log x$. As $\epsilon p=\Omega(A^2)$, $q$ grows
faster than every fixed power of $\ell$, uniformly in this case.

\emph{The parity system.}
Use $p$ blocks of $b$ equations on $\ell$ disjoint groups of
$q$ variables. For every row choose one uniform variable in each
group and a uniform right side, all independently. Set
\[
              K_0=\floor{q/1024},\qquad
              d=4\floor{K_0/4},\qquad \zeta=\epsilon/8 .
\]
We verify all three conclusions of \cref{system}. Put
$a=\ceil{\zeta p}$. A union bound over assignments and sets of
$a$ blocks bounds the probability that any assignment satisfies
that many blocks by
\[
                  2^u p^a 2^{-ba}\le2^{a/4-3\ell a}=o(1),
\]
since $u\le a/4$. For $1\le j\le2K_0$ the pairing count of
\cref{system} now has $q^j$ equally likely sequences in one
group. For a specified parity vector of weight $a'$ it gives
probability at most $(j/q)^{(j+a')/2}\le(j/q)^{j/2}$.
Independence across groups and $j/q\le2^{-9}$ give, for every
fixed full parity vector $v$,
\begin{align*}
 \Prb\{\exists\,T:\ |T|=j,\ A_T=v\}
    &\le \big(bp(j/q)^{\ell/2}\big)^j\\
    &\le \big(4\ell p\,2^{-9\ell/2}\big)^j\le p^{-2j}.
\end{align*}
Sum over $j$ for $v=0$. For $j>K_0$ sum also over the at most
$(u+1)^d\le p^{K_0}$ possible vectors of weight at most $d$,
listing their supports with padding. Both geometric tails are
$o(1)$. Thus the row conditions and the block violation bound
hold simultaneously for some choice.

Since $b\le K_0$, the character argument of \cref{system}
gives the degree-$d$ pseudodensity and~\eqref{moments}. The
proof of \cref{width} applies with $b\ell$ variables per block
in place of $3b$, since $b\ell=o(d)$.

\emph{Checking all variables.}
Give each stage $s_{\mathrm{blk}}=b\ell$ symbol slots, one per occurrence.
Require the same symbol on repeated occurrences within a block.
Give each symbol in $[N]$ a binary word of length $16p$ and
distance at least $4p$ by the greedy construction of \cref{cliquep}.
For each variable that occurs, choose $w=40\ell$ independent
uniform word positions with replacement, shared across all its
occurrences. A response specifies their bits, also shared, and
all responses are accepted.

An inconsistent sequence disagrees on two occurrences of some
variable. The probability of a completely truthful response
is at most $(3/4)^w\le p^{-12}$. At most one such response
exists because we omit absent variables. A consistent sequence
violates at least $(1-\zeta)p$ predicates on a negative input.

For each queried bit at a slot take $R=2s_{\mathrm{blk}}w$ copies of the
word encoding of \cref{record} or \cref{better}. At the first
false answer, earlier maps are determined by truth and at
least one bit is false. Thus the sum in~\eqref{flag} is at most
\[
                     2^{s_{\mathrm{blk}} w}2^{-R}=2^{-s_{\mathrm{blk}} w}\le p^{-12}.
\]
There are at least $F^p\ge2^p\ge p^{12}$ terminals for large
$p$. For a feasible subgraph of normalized cost $C_*$,
private paths, flagged paths and truthful paths on inconsistent
histories account for a fraction at most $3C_*/p^{12}$ by
\cref{sound}. Charge each invalid decision on the remaining
paths. This gives
\begin{align*}
 C_*/\Gamma&\ge(1-\zeta)p(1-3C_*/p^{12}),\\
 C_*&\ge\frac{(1-\zeta)p\Gamma}{1+3p\Gamma/p^{12}}
                    \ge(1-2\zeta)p\Gamma .
\end{align*}
Here $\Gamma\le x^2\le p^3$ eventually since $A=x^{o(1)}$,
and $\zeta p\to\infty$. The denominator's excess is therefore
at most $\zeta$. Positive trees and the two-cost expansion are
unchanged.

\emph{Size and separation.}
Each stage has at most $N^{s_{\mathrm{blk}}}$ choices and uses $s_{\mathrm{blk}} wR$
encodings of length $2^{O(\psi(p))}$. Tests and responses
take $O(uw\log p)$ bits to index. Since only encodings persist,
the log expanded size is at most $p\,2^{O(\psi(p))}\le x$
for large enough $C_0$, uniformly in $\epsilon$.

Write $S_1$ for the scale of~\eqref{expanded}. The shift
$S_1(p+2)$ is still valid because
\[
                       \frac{1-2\zeta}{1-\epsilon}p\ge p+2
\]
by $\zeta=\epsilon/8$ and $\epsilon p\to\infty$. The expectation
calculation in \cref{psd} uses only~\eqref{moments}
and~\eqref{expanded}. Here $L=\log N=p$, $u\le p/128$ and
$\log(2p\Gamma)+u\le p/8$ for large $p$. Thus~\eqref{rank}
gives $\log S=\Omega(dp)$. For circuits the same shift
inequality gives strict separation at budget $S_1(p+1)$.
As $\floor{N^{1/C_{\mathrm{ind}}}}\ge u$, the width bound
and~\eqref{ggks} again give $\log S=\Omega(dp)$.

Finally $d=\Theta(q)$, so
\[
             dp=\Omega(\epsilon p^2/\ell)
                         =\Omega(\epsilon x^2/(A^2\ell)).
\]
Increase $C$ to absorb $A^2\ell$ and the absolute constants.
\end{proof}
\subsection{The special role of costs one and two}\label{twoone}

When the high cost is two, a block of cost strictly less than
two has a single selected tuple and that tuple is valid.
We can force these single choices to agree directly. A terminal
for each disagreeing pair will require at least one of the two
blocks to make a different choice. This removes the encodings
and polynomial tests from the construction.

\begin{theorem}\label{singleton}
Use the size limit and models of \cref{smallsave} with costs
one and two. Put $x=\log n$.
\begin{enumerate}
\item For every fixed $0<\gamma<1/5$, factor $2-2^{-x^\gamma}$
requires $\log S=\Omega(x^{2-5\gamma})$ in all these models.
\item For monotone real circuits there is a constant $c>0$
such that factor $2-2^{-c\sqrt x}$ requires size at least
$2^{2^{c\sqrt x}}$. For every fixed $0<\eta<1$, factor
$2-\eta$ requires size $2^{n^{\Omega_\eta(1)}}$.
\end{enumerate}
All bounds hold for all sufficiently large size limits on
layered acyclic graphs of maximum total degree three with
all terminals in the last layer.
\end{theorem}

\begin{proof}
Start with a parity system on $u$ bits in $p$ blocks with
at most $s_{\mathrm{blk}}$ variables per block, and an alphabet $[N]$.
Suppose every bit assignment satisfies at most $a$ blocks.
As in \cref{psd,circuit}, a table converts the symbol of each
variable to a bit. A tuple is valid if the resulting bits
satisfy its block's equations.

\emph{Enforcing consistency.}
Use two transitions before expansion. A decision arc from the
root selects one tuple at one block, at cost one if valid and
two otherwise. The tuple assigns one symbol to each distinct
variable, even if repeated in the block. Give decisions free
arcs to the following terminals.
\begin{enumerate}
\item For each block a terminal is reached from all its tuples.
\item For each pair of different blocks $i,j$ and tuples $y,z$
there that disagree on a shared variable, a terminal is reached
from all tuples of $i$ except $y$ and all tuples of $j$ except $z$.
\end{enumerate}
A consistent assignment covers all terminals by selecting one
tuple per block. Fix one incoming arc per terminal from those
tuples independently of costs. Every decision is needed by a
terminal of the first kind.

Conversely, each block must select at least one tuple.
At total selected cost below two it selects exactly one valid
tuple. Any two such choices agree wherever they intersect,
since otherwise their pair terminal has no selected predecessor.
Extend the agreeing symbols arbitrarily to all other variables.
The tables give a bit assignment satisfying each such block.
At most $a$ blocks can therefore cost less than two, and
$\OPT\ge2p-a$.

\emph{Expansion and the required margin.}
Use the port and chain expansion of \cref{bounded} with base
costs one and zero on the two transitions. Take
$S_1=N_1+N_0^2$ in its notation. Each decision chain has length
$S_1+1$ and its first $S_1$ arcs have the cost of the tuple.
All other arcs cost one. Projection gives the lower bound
$S_1(2p-a)$. A consistent assignment violating $z_0$ blocks
gives a fixed inclusion-minimal tree $T$ costing
\[
                  S_1(p+z_0)+\Delta_T,\qquad 0\le\Delta_T\le S_1 ,
\]
where the overhead is independent of the predicates. Enumerating
pairs of decisions and expanding give log size at most
$C_1(\log p+s_{\mathrm{blk}} L)$ for an absolute $C_1$ and $L=\log N$.
No private paths are needed.

For a target $2-\eta$, $0<\eta<1$, it suffices that
\begin{equation}\label{singlemargin}
                              \eta p\ge a+4 .
\end{equation}
Indeed $(2p-a)/(2-\eta)\ge p+2$. Thus we can use a common
bit table in \cref{psd} with $\Gamma=2$ and shift $S_1(p+2)$
whenever the moment and rank conditions hold. For circuits use
separate tables and budget $S_1(p+1)$ as in \cref{circuit}.
The positive input discounts exactly the choices of a consistent
assignment, and the negative input discounts exactly the valid
tuples. A separating input bit identifies a violated block,
so this argument needs just the width and lifting conditions.

\emph{Part 1.}
For a sufficiently small absolute constant $c_1>0$, choose
$\ell=\ceil{4x^\gamma}$, $p=2^\ell$, $b=4\ell$, $s_{\mathrm{blk}}=b\ell$ and
\[
        L=\floor{c_1x/\ell^2},\quad N=2^L,\quad
        q=\floor{L/(128\ell)},\quad u=\ell q,\quad a=4u .
\]
Then $C_1(\log p+s_{\mathrm{blk}} L)\le x$ since $s_{\mathrm{blk}}L\le4c_1x$ and
$\ell=o(x)$. Use the random parity system of \cref{smallsave},
with $K_0=\floor{q/1024}$ and $d=4\floor{K_0/4}$. Again
$2^u p^a 2^{-ba}=o(1)$ and the probability bound for each
specified parity is $p^{-2j}$ for $j\le2K_0$, since
$j/q\le2^{-9}$. We have $u+1\le p$, so the same support
count and union bounds apply. Moreover
\[
      q=\Theta(x/\ell^3),\qquad d=\Theta(q),\qquad
      s_{\mathrm{blk}}=4\ell^2=o(d)
\]
because $\ell^5=o(x)$. Thus $b\le K_0$ and $d/3+s_{\mathrm{blk}}\le d$,
as required by the moment and width proofs.

With $\eta=2^{-x^\gamma}$, $\eta p\ge2^{3x^\gamma}$ dominates
$a+4$, giving~\eqref{singlemargin}. For rank,
$\log(2p)+u\le L/8$ since $u\le L/128$ and $\ell=o(L)$,
and $d,u\le L$. For lifting,
$\floor{N^{1/C_{\mathrm{ind}}}}\ge u$. Both arguments give
\[
              \log S=\Omega(dL)=\Omega(x^2/\ell^5)
                              =\Omega(x^{2-5\gamma}).
\]

\emph{Part 2, a vanishing saving.}
For circuits we need no bound on the pseudodensity norm. Fix
an integer $D>4C_{\mathrm{ind}}+4$ and a small $c_2>0$. Take
$L=\floor{c_2\sqrt x}$ and
\[
    N=p=2^L,\quad \ell=32D,\quad b=4L,\quad
    q=\floor{2^{L/D}},\quad u=\ell q,\quad a=4u .
\]
Now $s_{\mathrm{blk}}=b\ell=O_D(L)$, so the graph fits for small enough
$c_2$. Use $\ell$ groups of $q$ variables, this time with
$K_0=\floor{\sqrt q}$ and $d=4\floor{K_0/4}$. For $j\le2K_0$,
\[
      bp(j/q)^{\ell/2}\le bp(2/\sqrt q)^{16D}\le p^{-2}
\]
for large $L$, as $q^{-8D}=O_D(p^{-8})$. The preceding union
bounds and width proof still apply. Indeed $u+1\le p$,
$2^u p^a 2^{-ba}=o(1)$ and $s_{\mathrm{blk}}=o(d)$. The lifting dimension
$\floor{N^{1/C_{\mathrm{ind}}}}$ exceeds $u$, and
\eqref{singlemargin} holds for $\eta=2^{-L/2}$ since
$2^{L/2}$ dominates $4u+4$. Thus
$\log S=\Omega(dL)=2^{\Omega(L)}$. Choose $c>0$ small enough
that $c\sqrt x\le L/2$ and $\log S\ge2^{c\sqrt x}$.
The requested saving $2^{-c\sqrt x}$ is at least $2^{-L/2}$.

\emph{Part 2, a constant saving.}
Use \cref{system} with $\zeta<\eta/2$ and $a=\floor{\zeta p}$.
Now $s_{\mathrm{blk}}=3b$ is constant and $d=\Omega_\eta(p)$. Take
$N=p^{2C_{\mathrm{ind}}}$, giving lifting dimension $p^2$
and expanded size $p^{O_\eta(1)}$. Choose a multiple of six
$p$ of order $n^{c_3}$ for a sufficiently small $c_3>0$
depending on $\eta$. The graph fits and~\eqref{singlemargin}
holds eventually. The circuit size bound
$N^{\Omega_\eta(p)}$ is at least $2^{n^{\Omega_\eta(1)}}$.
\end{proof}

\clearpage
\section{Conclusions and open questions}\label{sec:conclusions}

The polynomial-time guarantee for undirected groups and the
directed barrier concern integral solutions. For directed
terminals, allowing more time recovers the quasipolynomial
guarantee shared by the two problems. \Cref{tab:summary}
separates the assumptions on algorithms from the restrictions
on formulations and circuits. All algorithmic upper bounds
are unconditional. The randomized satisfiability implications
have one-sided error.

\begin{table}[!htbp]
\centering
\small
\renewcommand{\arraystretch}{1.28}
\begin{tabular}{@{}p{.31\linewidth}p{.645\linewidth}@{}}
\toprule
Setting or assumption & Conclusion\\
\midrule
Undirected groups &
Deterministic polynomial-time $O(\log n\log k)$ approximation
relative to the integral optimum (\cref{thm:main}).\\
\midrule
Directed terminals &
Factor $O(j^3 k^{1/j})$ in time $n^{j+O(1)}$ and by a common
LP of that size (\cref{uniformup,fastup}).\\
$\mathsf{FPT}\ne\mathsf{W[1]}$ &
No deterministic polynomial-time effectively subpolynomial
approximation, even at unit costs (\cref{fptmain}).\\
Size form of SH &
The optimal power of $\log n$ in the time exponent in
\cref{tab:tradeoff} is $2-\gamma$ (\cref{fixedtarget,fastup}).\\
Sparse average-case XOR or the integer sum hypothesis &
At unit costs the optimal exponent in $n$ for time
$O(n^a)$ is $a^{-1+o(1)}$ as $a$ grows (\cref{degree} and \cref{integerdegree}).\\
Exponential hardness of binary syndrome decoding &
The same degree exclusion and a finer product bound
(\cref{sddegree,sdproduct}).\\
A supplied unit optimum whose arcs now cost $\Gamma$ &
Distinguishing the extreme costs is $\mathsf{NP}$-hard for
fixed integers $\Gamma\ge2$ (\cref{reopthm}).\\
Common LPs, SDPs and\newline monotone gap circuits &
Size lower bounds even with two costs
(\cref{both,envsize,smallsave,singleton}).\\
Flow formulation with indegree bounds &
$\Theta(H)$ rounds of Sherali--Adams or Lasserre for factor
$O(H\log(2k))$ in the worst case (\cref{layertrade}).\\
Directed tree orienteering &
The time exponents of \cref{tab:tradeoff} extend to unit costs
and an exact budget (\cref{budgettrade}).\\
\bottomrule
\end{tabular}
\caption{Scope of the results. All rows after the first concern
directed graphs. Time bounds for rational costs include a
polynomial factor in the cost encoding length.}
\label{tab:summary}
\end{table}

The tradeoff in \cref{tab:tradeoff} uses the construction in
\cref{master,curves}, the analysis in \cref{product,lp} and
the encoding proved in \cref{app}. The recent retrieval results
in \cref{better} improve lower-order terms.

\para{Open questions.}
Can we determine the time--approximation product up to constant
factors? Even the power of $\log\log k$ in the fastest time for
a polylogarithmic ratio is open.

Can we attain $O(\log^2 k/\log\log k)$ in time
$n^{O(\log k/\log\log k)}$? The formulation of \cref{endpoint}
enumerates all choices in a binary expansion. Can shorter
descriptions preserve its second moment bound?

For formulations selected after seeing the costs, what is the
sharp tradeoff between the number of extra binary variables
and the size of the remaining convex formulation?

\clearpage
\appendix
\crefalias{section}{appendix}
\crefalias{subsection}{appendix}
\part*{Appendices}
\addcontentsline{toc}{part}{Appendices}
\section{Short encodings and public maps}\label{app}

We prove \cref{record} for a binary word $x$ of length $M\ge4$.
The goal is a pair of queries whose answers determine $x_j$
by a binary sum. We will tag the two sides of each pair so that
a true claim separates their outputs and a false claim identifies
them. First we construct the vectors that specify the queries.

\subsection{Matching vectors modulo six}\label{p18-mv}

We use the restricted intersections of Grolmusz~\cite{p18-gro}.
The decoding calculation needs both a small dimension and a
specific set of off-diagonal inner products.

\begin{lemma}\label{p18-vectors}
For $M\ge4$ one can construct in $\poly(M)$ time vectors
$u_j,v_j\in(\mathbb Z/6\mathbb Z)^D$, $j\in[M]$, with
$D=2^{O(\sqrt{\log M\,\log\log M})}$ and
\[
 \langle u_j,v_j\rangle=0
 \quad\text{and}\quad
 \langle u_i,v_j\rangle\in\{1,3,4\}\quad(i\ne j).
\]
\end{lemma}

\begin{proof}
Let $a$ be the least integer at least two with $a^a\ge M$.
Trying $\ceil{2\log M/\log\log M}$ for large $M$ gives
$a=O(\log M/\log\log M)$. Let $P_2,P_3$ be the smallest
powers of two and three respectively at least $\sqrt{a+1}$.
Index the bits by distinct $a$-subsets of $[a^2]$ choosing
one element from each of $a$ parts of size $a$. This gives
$a^a$ available indices. For two indices $I,J$ put
$z=|I\setminus J|\le a<P_2P_3$.

\emph{Detecting a nonzero difference.}
For $p\in\{2,3\}$ the indicator of $P_p\nmid z$ modulo $p$
is
\[
            1-[X^{P_p-1}](1+X)^{z+P_p-1},
\]
where the brackets extract a coefficient. In characteristic $p$,
$(1+X)^{P_p}=1+X^{P_p}$. In degrees below $P_p$ we can thus
reduce the exponent modulo $P_p$. The indicated coefficient is
one when $P_p\mid z$ and zero otherwise.

\emph{Separating the two indices.}
Expanding $(1+X)^z(1+X)^{P_p-1}$ expresses the indicator as
a linear combination of $\binom zj$ for $0\le j<P_p$. Each
term counts subsets of the difference,
\[
       \binom zj=\sum_{\substack{J'\subseteq[a^2]\\|J'|=j}}
         \1_{\{J'\subseteq I\}}\1_{\{J'\cap J=\varnothing\}} .
\]
Take one coordinate for each $J'$ of size below
$\max(P_2,P_3)$. For each size combine the two coefficients
modulo six by the Chinese remainder theorem, padding missing
coefficients with zero. Multiply the $I$-side indicator by this
coefficient and use the other indicator on the $J$ side.

The resulting inner product has residues in $\{0,1\}$ at
both primes. Both vanish exactly when $z=0$, since the prime
powers are coprime and $z<P_2P_3$. This means $I=J$. The
other residue pairs give $1,3,4$ modulo six. Both prime powers
are $O(\sqrt a)$, so the number of explicitly enumerable
coordinates is at most
\[
                   (a^2)^{O(\sqrt a)}
                         =2^{O(\sqrt{\log M\,\log\log M})}.
\]
\end{proof}

\subsection{Reading a bit from two queries}\label{p18-code}

We adapt the matching-vector and derivative construction of
Dvir and Gopi~\cite{p18-dg}. The vector part of an answer will
let us cancel the terms with odd inner product. A shift will
then separate the remaining terms.

Let $\mathcal Q=(\mathbb Z/6\mathbb Z)^D$ and use
$\F_4=\F_2[\omega]/(\omega^2+\omega+1)$, so $\omega^3=1$.
Write $\bar u$ for coordinatewise reduction modulo two.
At address $q\in\mathcal Q$, store
\[
 Y_x(q)=
 \left(\sum_{i=1}^M x_i\omega^{\langle u_i,q\rangle},\
       \sum_{i=1}^M x_i\bar u_i\,\omega^{\langle u_i,q\rangle}\right)
                 \in\F_4\times\F_4^D .
\]
Exponents modulo six are well defined since three divides six.
On such pairs put $L_j(c,A)=c+\bar v_j^\top A$.

\begin{lemma}\label{p18-xor}
For each $j$ and $q$ there are explicit binary functions
$d^0_{j,q},d^1_{j,q}$ such that every word $x$ satisfies
\[
           d^0_{j,q}(Y_x(q))\oplus d^1_{j,q}(Y_x(q+v_j))=x_j ,
\]
where $\oplus$ denotes addition modulo two.
\end{lemma}

\begin{proof}
In $L_j(Y_x(q))$ each term has multiplier
$1+\langle\bar u_i,\bar v_j\rangle$, which kills odd inner
products and retains even ones. The only even possibilities
are zero for $i=j$ and four otherwise. Shifting $q$ by $v_j$
leaves term $j$ unchanged and multiplies every other surviving
term by $\omega^4=\omega$. In characteristic two these latter
terms cancel in
\[
 \omega L_j(Y_x(q))+L_j(Y_x(q+v_j))
                    =(1+\omega)\omega^{\langle u_j,q\rangle}x_j .
\]
Divide each summand on the left by the common nonzero factor
on the right. Applying the $\F_2$-linear map $a+b\omega\mapsto a$
separately gives the two functions.
\end{proof}

\subsection{From two queries to image sizes}\label{p18-code-end}

Translation by $v_j$ permutes $\mathcal Q$. To retain both
members of every pair use the output set
$\mathcal X=\mathcal Q\times\{0,1\}$ and $F_0=2|\mathcal Q|$
distinct encodings,
\[
 Z(x)=\{(a,q,Y_x(q)):a\in\{0,1\},\ q\in\mathcal Q\}
 \quad\text{and}\quad
 \mathcal Z_0=\{0,1\}\times\mathcal Q\times\F_4^{D+1}.
\]
The side, address and answer together take
$\ell=\ceil{\log|\mathcal Z_0|}=O(D+1)$ bits. The unqueried
map returns $(q,a)$. Given $j$ and a proposed bit $\beta$,
align the two addresses by putting $z=q-a v_j$ and use
\[
        P_{j,\beta}(a,q,Y)=
          \big(z,\ d^a_{j,z}(Y)\oplus a(1-\beta)\big).
\]
This map has no access to $x$.

\begin{proposition}\label{p18-project}
For a true claim $P_{j,\beta}$ maps $Z(x)$ bijectively onto
$\mathcal X$. For a false claim the image has size $F_0/2$.
The unqueried map is a bijection on $Z(x)$.
\end{proposition}

\begin{proof}
For each $z$ exactly two allowed encodings have that first
output. Their sides and addresses are $(0,z)$ and $(1,z+v_j)$.
By \cref{p18-xor} the last bits sum modulo two to
$x_j\oplus(1-\beta)$. They differ for a true claim and agree
for a false one. Sum over $|\mathcal Q|$ pairs. The unqueried
map uses each address once per side.
\end{proof}

Enumerate coordinates and addresses in product order. Computing
the two sums takes $O(M)$ operations on vectors of length $O(D+1)$
per address. This is polynomial time in $M$ per encoding, and
\cref{p18-vectors} gives the length in \cref{record}.

\section{Sharper losses from recent retrieval schemes}\label{better}

The leading time exponents use only the encodings of \cref{app}.
Either of two recent retrieval schemes shortens them. We give
both substitutions, including how to compute the public maps.
For $z\ge1$ use
\[
                     E_*(z)=2^{O((\log\log(4z))^2)}
\]
for a loss of this order. The constants may change between
occurrences. Fixed products and powers of these losses have
the same form.

\begin{theorem}\label{improved}
Using either of the retrieval results below gives the following
refinements.
\begin{enumerate}
\item In \cref{degree} one can replace
$2^{A\sqrt{\log a\,\log\log a}}$ by
$2^{A'(\log\log(4a))^2}$. In \cref{both} one can take
$g(p)=\ceil{2^{A'(\log\log(4p))^2}}$ for sufficiently large $A'$.
\item In \cref{fixedtarget} the implied time for satisfiability
can be taken to be
\[
                        2^{s^{(1+\eta)/(2-\gamma)}E_*(s)} .
\]
\end{enumerate}
\end{theorem}

\subsection{An odd-field identity and three outputs}

\para{The retrieval identity.}
Use Ball, Podolskii and Prior~\cite[Theorem~11]{bpp}.
Pad an $M$-bit word $x$ by zeros to a function on
$d=\max\{16,\ceil{\log M}\}$ bits. Their construction supplies
an odd prime field $K$, a finite seed set $\Omega$ and for
each bit index $i$ a permutation $\tau_i$ of $\Omega$. The
answers are a scalar $A_x(q)\in K$ and a vector $C_x(s)$ over
$K$, indexed by seeds $q,s\in\Omega$. For a public linear
functional $L_{i,s}$ they satisfy
\[
                   A_x(\tau_i(s))+L_{i,s}(C_x(s))=x_i .
\]
In their notation, for $s=(\alpha,\ldots)$ with binary component
$\alpha$, $\tau_i(s)=\tau(i,s)$ and $L_{i,s}$ takes the inner
product with their explicit vector $\chi(i\oplus\alpha)$.

Seed and answer lengths are at most $2^{O((\log d)^2)}=E_*(M)$.
The seeds are tuples of bits and field elements. Enumerate them
directly. The construction in~\cite[Sections~3, 5.1 and 6]{bpp}
gives the permutations and masks explicitly and computes each
answer in time $2^{O(d)}$ by their Theorem~11(v). Even tabulating
all seeds takes at most $2^{E_*(M)}$ time.

\para{Converting the answers.}
A false bit changes a field value by $1$ or $-1$. We want to
distinguish consecutive elements of the prime field without
using the field size as an image loss. Color the cycle of
consecutive elements by $c:K\to[3]$, alternating colors one
and two on $0,\ldots,|K|-2$ and giving the last element color
three.

Allow one encoding $(0,q,A_x(q))$ per $q$, and two encodings
$(j,s,C_x(s))$, $j=1,2$, per $s$. The output set is
$\Omega\times[3]$. The unqueried map returns the address and
the tag plus one. On a claim $\beta$ for bit $i$ the first
kind gives $(q,c(A_x(q)))$. For the second kind set
$q=\tau_i(s)$ and return $q$ with the $j$th color in the
increasing list of the two colors other than
\[
                         c(\beta-L_{i,s}(C_x(s))).
\]
Fix $q$. The permutation gives exactly one corresponding $s$.
The two arguments of $c$ agree for a true claim and are
neighbors for a false one. Thus the three encodings give
three distinct outputs in the first case and two in the second.
Use two independent copies as one encoding throughout the
reductions. They give a bijection for truth and image fraction
$4/9\le1/2$ for falsehood. Only the upper bound on a false
image is needed, even in \cref{stage}.

\subsection{An alternative binary identity}

\para{The design.}
Use Ragavan~\cite[Definition~4.1 and Theorem~5.11]{rag}.
Take the least integer $j\ge0$ with
$w_0=2^{j+1}-1\ge\ceil{\log M}$. Then $w_0=O(\log(2M))$ for
$M\ge2$. Let $\mathcal U$ and $\mathcal A$ consist of all
subsets of $[w_0]$ of size at most $1+64j$ and $64(j+1)$,
respectively. For $\lambda\in\{0,1\}^{w_0}$ set
$\lambda^a=\prod_{p\in a}\lambda_p$ and
$\delta(\lambda)=(\lambda^u)_{u\in\mathcal U}$.

The design supplies binary functions $f_a$ of a table
$y\in\{0,1\}^{\mathcal U}$ satisfying, over $\F_2$,
\begin{equation}\label{designb}
        \sum_{a\in\mathcal A}\lambda^a
               \big(f_a(y)+f_a(y+\delta(\lambda))\big)=\lambda^{[w_0]}
\end{equation}
for all $y,\lambda$. Indeed, collect the design's monomials
by their set $a$ of $\lambda$ variables. Its answer cap
restricts $a$ to $\mathcal A$ and its query cap restricts the
entries of $y$ to $\mathcal U$. Its difference identity is
then~\eqref{designb}.

\para{Finding the functions.}
We need only existence from the design theorem. Put
\[
                J=\sum_{u\in\mathcal U}2^{|u|}
                \quad\text{and}\quad T=\sum_{a\in\mathcal A}2^{|a|}.
\]
Both are at most $(1+2w_0)^{64(j+1)}\le E_*(M)$ by listing
the indexed bits with padding and using $j=O(\log(2w_0))$.
Regard the values $f_a(y)$ as unknown bits. The
$2^{w_0+|\mathcal U|}$ equations in~\eqref{designb} are linear
in $|\mathcal A|2^{|\mathcal U|}$ unknowns. Gaussian elimination
and verification take $2^{O(w_0+J+T)}$ time, giving the tables
uniformly.

\para{Query and answer tables.}
Pad $x$ by zeros and index its bits by $z\in\{0,1\}^{w_0}$. An
address $Y$ consists of the $J$ bits $Y_{u,b}$ for
$u\in\mathcal U$, $b\in\{0,1\}^u$. With $z|_u$ denoting
restriction, put $Y[z]=(Y_{u,z|_u})_{u\in\mathcal U}$. Define
a $T$-bit answer by
\[
       A_x(Y)_{a,b}=\sum_{z:z|_a=b}x_z f_a(Y[z])
           \qquad(a\in\mathcal A,\ b\in\{0,1\}^a).
\]
For a requested index $i\in\{0,1\}^{w_0}$ use the binary shift
of~\cite[Section~4.2]{rag},
\[
       \Delta_i(u,b)=\1_{\{b=i|_u\}}
       \quad\text{and}\quad D_i(A)=\sum_{a\in\mathcal A} A_{a,i|_a}.
\]
Then
\begin{equation}\label{xorb}
                D_i(A_x(Y))+D_i(A_x(Y+\Delta_i))=x_i .
\end{equation}
Indeed, for each $z$ let $\lambda_p=\1_{\{z_p=i_p\}}$.
We have $\Delta_i[z]=\delta(\lambda)$, and $z|_a=i|_a$
exactly when $\lambda^a=1$. Thus the coefficient of $x_z$
on the left of~\eqref{xorb} is the left side of~\eqref{designb}.
It is one exactly at $z=i$.

\para{The public maps.}
For each side bit $\sigma$ and address $Y$ allow the encoding
$(\sigma,Y,A_x(Y))$. Thus $F_0=2^{J+1}$ and
$\log|\mathcal Z_0|=1+J+T$. The unqueried map returns
$(Y,\sigma)$. For bit $i$ and proposed value $\beta$ use
\[
      (\sigma,Y,A)\longmapsto
                (Y+\sigma\Delta_i,\ D_i(A)+\sigma(1-\beta)).
\]
Each fixed first output has two allowed inputs, one per side.
By~\eqref{xorb} the last bits sum to $x_i+1-\beta$ over
$\F_2$, so they differ exactly for a true claim. This gives
a bijection or image fraction $1/2$. After the common
preprocessing, computing an answer takes time polynomial in
$2^{w_0},J,T$ and the stored table sizes. Even scanning the full
tables for every answer costs at most $2^{O(w_0+J+T)}$ per answer.

\subsection{Substitution in the three bounds}

\begin{proof}[Proof of \cref{improved}]
\emph{Linear tests.}
In \cref{polydeg} take $d_1=\ceil{4\log p}$ and $b_1=2$.
There are at least $p^4$ multilinear monomials. With $D_1=2d_1$
we have $q_0=O(\log p)$, $m\le w(\log p)^{O(1)}$ and
$\log M=O(\log p\log\log p)$. Both encodings take at most
$E_*(p)$ bits. Thus the total length per stage of \cref{xorgraph}
is at most $w E_*(p)$. For fixed $p$ the extra work
$2^{E_*(p)}$ is constant in $w,N$. This gives the improved
$g_1(p)$ and hence the polynomial-degree bound.

In \cref{records}, $mR=O_b(m\ell_Q+t)$ gives total length at
most $t E_*(p)$ per stage. Taking
$g(p)=\ceil{2^{A'(\log\log(4p))^2}}$ for sufficiently large
$A'$ therefore gives the same graph size bound. The rest of
\cref{both} is unchanged.

\emph{Curve tests.}
Use \cref{curves} with $L=\ceil{\log(4s)}$, $Q=2^L$ and
$d=L$ variables. There are $2^d\ge4s$ multilinear monomials,
all of degree below $D=2L$. Interpolate through $U$ independent
points and use $W=2DU\le Q$ distinct parameters.

Each group's table has $M=LQ^d$ bits with $\log M=O(L^2)$.
Thus $w_0+J+T\le E_*(s)$ for the binary construction and the
odd-field construction has the same length bound. Common
preprocessing and even the time per encoding are at most
$2^{E_*(s)}$. Repeating $WL$ bit queries $4L$ times gives total
length at most $U E_*(s)$ per stage. Both versions give image
fraction at most $1/2$ per false bit, so the first-flag and
private-path estimates give the same gap $2^U/(3(h+1))$.
Including preprocessing, tables and unit conversion, the counts
in \cref{satred} yield
\[
 \log k\le hU E_*(s)
 \quad\text{and}\quad
 \max\{\log n,\log T_0\}\le O(s/h)+hU E_*(s).
\]

For rational $0\le\gamma<1$ put $p=1/(2-\gamma)$. Choose a fixed
integer $C$ large enough that the following $A$ dominates the
loss above and take
\[
      A=2^{C\ceil{\log(2L)}^2},\qquad
      h=\ceil{s^{1-p}/A},\qquad U=\ceil{s^{p\gamma}A}.
\]
Then $W\le Q$ eventually since $p\gamma<1$ and $A=s^{o(1)}$.
As $1-p+p\gamma=p$, we have $hU=O(s^p)$ and
$\log n,\log T_0=O(s^p A)$. The target log ratio is
$O(s^{p\gamma}A^\gamma+\log s)=o(U)$.
As in \cref{fixedtarget}, recover and verify a satisfying
assignment to obtain the same error guarantee. The assumed
time $2^{O((\log n)^{1+\eta})}$ gives time
$2^{s^{(1+\eta)/(2-\gamma)}E_*(s)}$, absorbing the fixed
power $A^{1+\eta}$ in the loss.
\end{proof}

\para{Examples for formulation and circuit size.}
Fix $0\le\gamma<1$, put $L=\log N$ and take $p$ the largest
multiple of six at most
\[
                      \frac{L^{1-\gamma}}{g(L)(\log L)^2}.
\]
This tends to infinity. Monotonicity gives $g(p)\le g(L)$,
so $p g(p)\log p\le L/\log L$ eventually. The log factor
in \cref{both} is at least $cL^\gamma(\log L)^2$.
Since $\log n=\Theta(L)$, this eventually exceeds
$C_1(\log n)^\gamma+C_2\log\log n$ for arbitrary fixed
$C_1,C_2>0$. Thus in either model, factor
$2^{O((\log n)^\gamma)}(\log n)^{O(1)}$ requires size at least
\[
                        n^{\,(\log n)^{1-\gamma}/E_*(\log n)}
\]
along this family. The choices $\gamma=0$ and $1/2$ give
the first two targets of \cref{tab:tradeoff}.

\section{An alternative assumption using sums of integers}\label{intsums}

The polynomial-degree lower bound also follows from a worst-case
assumption about integer addition, independently of the assumptions
on 3-SAT and decoding. Guessing the carries reduces integer sums
to vector sums over a field. We need enough time left after
enumerating the guesses to run the directed approximation.

\begin{hypothesis}\label{sumhyp}
For all sufficiently large fixed even $p$, no $O(N^{p/3})$-time
algorithm decides, given $p$ lists of at most $N$ integers in
$[-N^p,N^p]$ and an integer target in $[-pN^p,pN^p]$, whether one choice
per list sums to the target. For randomized conclusions exclude
algorithms of this time with one-sided error.
\end{hypothesis}

We use the list formulation of Gokaj and K\"unnemann
\cite[Definition~A.1 and Hypothesis~A.2]{gk}. We assume hardness
directly for the explicit magnitude cutoff $N^p$ and the smaller
time exponent $p/3$ in place of $p/2$ at even orders.
For odd orders, the randomized integer algorithms of Chan
et al.~\cite{chan} refute the classical exponent $\ceil{p/2}$.

\begin{theorem}\label{integerdegree}
Under \cref{sumhyp}, time $O(n^a)$ excludes factor
$n^{1/a^{1+\nu}}$ for any fixed $\nu>0$ and all sufficiently
large constant integers $a$. With either encoding construction
of \cref{better} it excludes
\[
                    n^{c/(a\,2^{C(\log\log(4a))^2})}
\]
for absolute $c,C>0$. The graph restrictions of \cref{degree}
apply.
\end{theorem}

\begin{proof}
\emph{Enumerating carries.}
Add $N^p$ to each integer and $pN^p$ to the target, preserving
equality and making all numbers nonnegative. Use radix $b=p^{40}$
and $m_0=\ceil{\log_b(2pN^p+1)}$ digits, starting at position
zero with the least significant. Write $\alpha_{ij}$ for digit
$j$ of the choice from list $i$ and $\tau_j$ for the target
digits. Enumerate carries with $c_0=c_{m_0}=0$ and
$0\le c_j\le p-1$. There are at most
\[
          p^{m_0-1}\le(2pN^p+1)^{1/40}\le N^{p/30}
\]
trials for sufficiently large $N$ at fixed $p$. The required
equations are
\[
            \sum_{i=1}^p\alpha_{ij}=\tau_j+bc_{j+1}-c_j
                                      \qquad(0\le j<m_0).
\]
The carry bound follows by induction from $p(b-1)+(p-1)<pb$.
Conversely, multiplying by $b^j$ and summing cancels the carries.

By Bertrand's postulate choose a prime $q_0$ between $4pb$ and
$8pb$. The two sides of each digit equation differ in absolute
value by less than $4pb$, so equality over $\F_{q_0}$ suffices.
Subtract the fixed right side from each vector in the first
list, coordinate by coordinate. Each carry sequence now gives
a zero-sum problem on vectors in $\F_{q_0}^{m_0}$.

\emph{Controlling the code length in large characteristic.}
Take $Q=q_0^2$ and
\[
       d_1=\ceil{(\log p)^{1/3}},\qquad
       b_1=\ceil{(p^4)^{1/d_1}},\qquad D_1=d_1 b_1 .
\]
Using all the split places in \cref{ag} could introduce a
polynomial factor in $p$ through $q_0$. We instead choose a
level by the number of places needed and evaluate at just a
subset. Put $D'=D_1+1$. For each fixed $p$ we will use
arbitrarily large $w$. Take the least $e\ge2$ with
\[
                         (q_0-1)q_0^e\ge8D'w .
\]
For large $w$ we have $e>2$, so minimality gives
$q_0^e<8D'wq_0/(q_0-1)\le16D'w$.
The tower facts used in \cref{ag} hold for any prime power
$q_0$~\cite{gs,gx}. Its genus is at most $q_0^e$.
Since $q_0-1\ge8D'$ for large $p$, there are at least
$8D'\max\{w,g_e\}$ split places. Take just
\[
                       m=4D'(w+g_e)=O((D')^2 w)
\]
of them. The pole-order bound in \cref{ag} is now $m/4$.
The product property and distance follow as before, with
polynomial construction time in $w$ at fixed $p$.

Use one field element per coefficient slot. The proof of
\cref{few} gives collision probability at most $2^{-w}$
and distance at least $3m/4$. The answer is linear over
$\F_{q_0}$, as required for testing sums. An injective
$\ell_Q=\ceil{\log Q}$ bit representation suffices, since
a changed field element changes at least one bit. The image
estimates of \cref{xorgraph} therefore apply.

\emph{Encoding length and total time.}
Here $M=\ell_Q Q^{d_1}$ satisfies
$\log M=O((\log p)^{4/3})$ and
$\log D'=O((\log p)^{2/3})$. By \cref{record}, including the
repetitions, we can bound the total stage length by $wG_1(p)$
for
\[
                G_1(p)=2^{O((\log p)^{2/3}\sqrt{\log\log p})}
                            =p^{o(1)} .
\]
With \cref{better} take $d_1=\ceil{4\log p}$ and $b_1=2$.
Then $\log M=O((\log p)^2)$, $m=w(\log p)^{O(1)}$ and
$G_1(p)=2^{O((\log\log(4p))^2)}$ suffices. In either case
enlarge the implicit constants as in \cref{xorgraph} to include
enumeration overhead.

Take $w=\floor{\log N/(p\ceil{G_1(p)})}$. For large $p$ and
then large $N$, $m_0\le p^4 w$ since $m_0=O(p\log N)$ and
$G_1(p)=p^{o(1)}$. Also $pwG_1(p)\le\log N$. For each guessed
carry vector, the graph size and the time for construction
and recovery are at most $N^{C_1}$ for an absolute $C_1$.
Choose the least even $p\ge6C_1a$. As in \cref{degree}, the
claimed ratios are below $2^w/(3(p+1))$, for sufficiently small
$c$ and large $C$ in the second case. Including all carries,
the total time is $O(N^{p/30+C_1a})=O(N^{p/3})$. One correct
guess suffices on a positive instance. Verify the actual integer
sum before accepting. This contradicts \cref{sumhyp}.
\end{proof}

\section{Directed tree orienteering}\label{budgetapp}

For a nonnegative budget $B$, directed tree orienteering asks
for a rooted subgraph of cost at most $B$ maximizing the total
prize of reached terminals. Costs and prizes are nonnegative
rationals. Write $P^*(B)$ for the optimum prize. An
$(\alpha,\beta)$ guarantee, with $\alpha,\beta\ge1$, requires
cost at most $\alpha B$ and prize at least $P^*(B)/\beta$ on
the same run. The case $\alpha=1$ respects the budget exactly.
A prize at the root can be set aside and added back.

Ghuge and Nagarajan~\cite{gn} give a quasipolynomial approximation
for the more general submodular objective. D'Angelo, Delfaraz
and Gilbert~\cite[pp.~9:14--9:15]{ddg} give polynomial-time
bicriteria algorithms, including a $(1+\epsilon,O(\sqrt B/\epsilon^2))$
guarantee for additive prizes in their integral setting.
We obtain a time tradeoff for additive prizes.

\begin{theorem}\label{budgettrade}
For directed tree orienteering the following hold.
\begin{enumerate}
\item The polynomial-time implication of \cref{fptmain}, the
bounds of \cref{joint,fixedtarget} and the exclusion of
\cref{degree} hold with $\alpha\beta$ in place of the ratio,
even on the unit-cost layered graphs of \cref{fptmain} with
unit terminal prizes.
\item For $1\le j\le\ceil{\log k}$ there is a deterministic
algorithm in time $n^{j+O(1)}$ times a polynomial in the input
bit length. Put $A=j^2\ceil{k^{1/j}}$. For nonnegative integer
costs and integer $B\ge1$ the guarantee is
$(1,O(A\log(2B)))$. For arbitrary costs and rational
$0<\epsilon\le1$ it is $(1+\epsilon,O(A/\epsilon))$.
\end{enumerate}
Consequently all three time exponents in \cref{tab:tradeoff}
hold for an exact budget on unit-cost instances. The upper
bounds also hold for polynomially bounded integer costs.
\end{theorem}

\begin{proof}[Proof of the lower bounds]
Use the positive cost bound $K=S(h+1)$ of each reduction
as budget, capped at $n-1$, and give every terminal prize one.
A positive instance has a spanning arborescence with at most
$\min\{K,n-1\}$ arcs. Thus a successful run there costs at
most $\alpha K$ and reaches a fraction $f\ge1/\beta$. The
strict recovery inequality of \cref{bounded} holds whenever
\[
             \alpha\beta<\frac1{3\delta(h+1)},
\]
since then $\alpha K<Sf/(3\delta)$. This is the same threshold
used in the respective proofs. For lists take $h=p$ and
$\delta=2^{-w}$ as in \cref{xorgraph}. Replace each Steiner
call by this orienteering call and keep the final verification.
For \cref{joint} take the worst-case envelope of the guaranteed
product over inputs within the two size limits, including the
budget. The cap keeps its encoding short.
\end{proof}

\subsection{Collecting prize at low average cost}\label{dens}

We first find a tree with enough prize at low \emph{cost per
unit of prize}. It may exceed the budget. We will cut it into
pieces, keep a valuable piece and pay for a path to its root.
With budget violation $\epsilon B$ we can spend that much on
the piece itself. For the exact budget we must reserve room
for the connecting path. We group the terminals of an optimal
tree according to the budget left along their root paths.

\para{Rounding the prizes.}
One prize requires just a shortest path, and $B=0$ requires
only reachability by free arcs. Assume $k\ge2$, $B>0$. Ignore
prizes at vertices of shortest root distance greater than $B$.
If no positive prize remains, return the empty subgraph. Let
$P$ be the largest remaining prize. Round down to integer
prizes $p_t$ in units of $P/(2k)$. The total is at most
$J=2k^2$. The optimum loses at most $P/2\le P^*(B)/2$ in
original units, since a shortest path collects $P$ within budget.
Any output is worth at least its rounded prize times the unit.
It therefore suffices to work with positive rounded prizes
at a loss of a factor of two.

\para{The local problem.}
Fix a subgraph, a root $v$ in it and $W>0$. Suppose a tree
from $v$ of cost at most $W$ collects prize at least $q$ for
an integer $1\le q\le J$. Keep $k$ as the original terminal
bound. We construct a tree collecting prize $L\ge q/2$ at cost
\begin{equation}\label{lowdensity}
                           O(A)\,WL/q .
\end{equation}
The cost can grow with the actual prize $L$. This is essential
when one iteration collects much more than the target.

While the total collected is below $q/2$, set aside every
prize already collected. The comparison tree still reaches
at least $q/2$ new prize. Use the sequence tree of \cref{up}
rooted at $v$ for the remaining reachable labels, with all
steps and paths inside the subgraph. Discard steps of distance
greater than $W$ and prune prefixes without completions.
A label at $v$ can use waits and a final step to its free sink.

\para{Allocating mass.}
For full coverage we distributed one unit of mass per label.
Here the choice of labels is part of the optimization. Use
a single distribution $y$ over leaves, assigning a leaf $o$
of label $t$ mass $z_o=y_o/p_t$. Thus the prize-weighted mass
is one. As before, let $f_a(t)$ be the descendant mass of
label $t$ at node $a$. Set $u_a=\max_t f_a(t)$ except at the
root, where $u_\varnothing=1$. Since $p_t\ge1$ these capacities
decrease weakly down every path. For step distances $\Delta_a$
minimize the convex function
\[
                   \Phi(y)=\sum_{a\ne\varnothing}\Delta_a u_a .
\]
Let $b=\ceil{k^{1/j}}$, $A_0=2bj+b$. Take a comparison tree
of cost at most $W$ collecting residual prize $Q\ge q/2$.
In its block representation from \cref{up}, padding with dummy
leaves as needed, put mass $1/Q$ on one leaf of each reached
label. The corresponding probabilities $y_o=p_t/Q$ sum to
one. Every represented step has distance at most $W$ and
each nonroot capacity is at most $1/Q$. By the congestion bound,
\[
                      \min\Phi\le A_0 W/Q\le2 A_0 W/q .
\]

\para{Optimizing and rounding.}
Use an iterate within $W/J$ of this minimum. The multiplicative
weights calculation of \cref{fastup} applies on the single
simplex. At every nonroot node choose a maximizing label $t_a$.
The loss of a leaf $o$ of label $t$ is
\[
           g_o=\frac1{jWp_t}
              \sum_{\substack{\varnothing\ne a\preceq o\\t_a=t}}\Delta_a .
\]
Write $g=(g_o)_o$. The losses lie in $[0,1]$, and for every
$y'$ on the simplex we have
\[
       jW\langle g,y'\rangle\le\Phi(y')
       \quad\text{and}\quad jW\langle g,y\rangle=\Phi(y).
\]
With $M$ leaves, take $\lambda=1/(4jJ)$ and
$T=\ceil{4jJ\ceil{\log(2M)}/\lambda}$. The one-simplex
error bound $jW(\lambda+\ln M/(\lambda T))$ is at most $W/J$.
The extra denominators $p_t$ have a common multiple of polynomial
bit length.

Use one repetition of the rounding of \cref{fastup}, rounding
positive internal capacities up to powers of two and leaving
the root and leaves unchanged. Let $Y_t$ count open leaves of
label $t$ and $C'$ count open step costs with multiplicity.
The leaf marginals are unchanged. As in~\eqref{quadmiss},
the diagonal and each internal depth contribute at most
$f_\varnothing(t)$ to the second moment. Using $q\le J$ for
the optimization error gives
\begin{align*}
 \E Y_t&=f_\varnothing(t)
             \quad\text{and}\quad \E Y_t^2\le(j+1)f_\varnothing(t),\\
 \E C'&\le 2\Phi(y)
     \le 2(2A_0+1)W/q .
\end{align*}

We need a lower bound on prize that we can evaluate from these
same moments. Put
\[
 X_-=\sum_t p_t\left[1-\left(1-\frac{Y_t}{j+1}\right)^2\right]
                 \le\sum_t p_t\1_{\{Y_t>0\}} .
\]
A miss contributes zero and a hit contributes at most its prize.
Since $\sum_t p_t f_\varnothing(t)=1$, expanding the squares
gives
\begin{align*}
 \E X_-&\ge 1/(j+1),\\
 \E\left[X_--\frac{qC'}{4(j+1)(2A_0+1)W}\right]
        &\ge\frac1{2(j+1)} .
\end{align*}
Fix each coin to maximize the conditional mean of the bracketed
expression among outcomes of positive probability. The exact
moment recursions of \cref{fastup} apply. For each label $t$
use the sum of the weight numerators in the single simplex
times $p_t$ as a common denominator for its leaf masses.
Each update takes polynomial work along one ancestor path.

Positivity after fixing implies positive new prize and cost
at most $4(j+1)(2A_0+1)W/q=O(A)W/q$ per unit of new prize.
Add the expanded tree to the union and mark every newly reached
prize, including any on intermediate paths. At most $k$ iterations
suffice. Prune the union to an arborescence retaining every
reached prize. Summing the per-iteration bounds gives
\eqref{lowdensity}.

Try all integer guesses $1\le q\le J$. Abandon a trial with
no available leaf, a nonpositive final conditional objective,
no positive progress or a target still unmet after $k$ iterations.
The argument guarantees success for each valid guess.

\subsection{Fitting the budget}

\para{Cutting a tree into pieces.}
For any arborescence of cost $C'$ and any $\Delta>0$, partition
its prizes into at most $1+\floor{2C'/\Delta}$ parts. Each part
can be spanned by a subtree of cost at most $\Delta$ rooted
at a vertex of the arborescence. Indeed, traverse the underlying
undirected tree in depth-first order, walking each edge twice.
Group prizes by the interval $[i\Delta,(i+1)\Delta)$ containing
their first visit time measured in path cost. The minimal
subtree joining a nonempty part lies in the trace between those
visits. It costs at most $\Delta$ and is directed away from
its highest vertex. A singleton needs no arc. Compute interval
indices by rational division at prize vertices and process
only nonempty intervals, even for very small $\Delta$.

\para{A small budget violation.}
Restrict to vertices of original shortest root distance at most
$B$, retaining an optimum. Apply~\eqref{lowdensity} from $r$
with $W=B$ and a guess $q$ for the optimal rounded prize.
Cut at $\Delta=\epsilon B$. There are at most
$1+O(AL/(\epsilon q))$ parts. Since $L\ge q/2$, $A\ge1$ and
$\epsilon\le1$, the best has prize at least
\[
                 \frac{L}{1+O(AL/(\epsilon q))}
                            =\Omega(\epsilon q/A).
\]
Attach its highest vertex by a shortest path from $r$. This
costs at most $B$ in addition to the piece's $\epsilon B$.

\para{An exact budget for integer costs.}
Fix an optimum tree for the rounded prizes. Let $d_T(t)$ be
the path cost in this tree to prize vertex $t$. Group prizes
by the slack $B-d_T(t)$, using one group for zero and intervals
$[\Delta,2\Delta)$ for powers of two $1\le\Delta\le B$.
One group has at least a $1/(2+\floor{\log B})$ fraction of
the optimum prize.

The zero-slack group, if nonempty, can be reached by buying
one shortest path and then using only free arcs. Indeed the
root path to each member costs the entire budget, so all arcs
outside it are free. If the lowest common ancestor is a member,
all its descendant arcs are free. Otherwise each branch below
it containing a member is disjoint from the root path of a
member in another branch and hence free. Try every vertex as
the ancestor, taking all prizes reachable by free arcs after
buying its shortest root path if affordable.

For a nonempty positive-slack group of prize $q$ and scale
$\Delta$, let $v$ be its lowest common ancestor. The subtree
from $v$ to the group has two useful properties.
\begin{enumerate}
\item Every vertex has original shortest root distance at most
$B-\Delta$, since it is on a tree path to a member.
\item The subtree costs at most $4\Delta$. If $v$ belongs to
the group, everything outside its root path costs less than
$2\Delta$. Otherwise choose two members whose paths diverge
at $v$. Each full root path costs more than $B-2\Delta$.
Every subtree arc lies outside at least one of them, and the
cost outside each is less than $2\Delta$.
\end{enumerate}
Guess $v,\Delta,q$. Apply~\eqref{lowdensity} from $v$ with
$W=4\Delta$ in the subgraph induced by vertices of shortest
root distance at most $B-\Delta$. Cut at scale $\Delta$.
There are at most $1+O(AL/q)$ parts, so the best has prize
$\Omega(q/A)$ by $L\ge q/2$. Its highest vertex costs at
most $B-\Delta$ to reach. Attaching it respects the budget.

Try all guesses and return a most valuable feasible answer
within the allowed budget. All loops outside the sequence-tree
computations take polynomially many iterations in $n$ and the
input bit length. Restoring the original prizes costs at most
a factor of two. This proves the algorithmic part of
\cref{budgettrade}.

At unit costs cap $B$ at $n-1$. More generally, at polynomially
bounded integer costs every tree uses at most $n-1$ arcs, so
the budget can be capped at a polynomial in $n$. The extra
factor $\log(2B)=O(\log n)$ preserves the time exponents of
\cref{tab:tradeoff}. For rational costs, clearing denominators
in the exact-budget bound can introduce dependence on the bit
length through this logarithm.


\clearpage
\phantomsection
\addcontentsline{toc}{section}{References}
\begingroup
\small
\raggedright
\urlstyle{same}
\bibliographystyle{alphaurl}
\bibliography{refs}

@article{bilo,
  author = {Davide Bil{\`o}},
  title = {New algorithms for {Steiner} tree reoptimization},
  journal = {Algorithmica},
  volume = {86},
  number = {8},
  pages = {2652--2675},
  year = {2024},
  note = {Preliminary version, \href{https://doi.org/10.4230/LIPIcs.ICALP.2018.19}{ICALP 2018}},
  doi = {10.1007/s00453-024-01243-2}
}

@article{bmt,
  author = {E. R. Berlekamp and R. J. McEliece and H. C. A. van Tilborg},
  title = {On the inherent intractability of certain coding problems},
  journal = {IEEE Transactions on Information Theory},
  volume = {24},
  number = {3},
  pages = {384--386},
  year = {1978},
  doi = {10.1109/TIT.1978.1055873}
}

@misc{bpp,
  author = {Marshall Ball and Vladimir Podolskii and Morgan Prior},
  title = {Quasipolynomial-size private simultaneous messages, improved {PIR} and {LDC}},
  year = {2026},
  doi = {10.48550/arXiv.2612.15483}
}

@article{cek,
  author = {Chandra Chekuri and Guy Even and Guy Kortsarz},
  title = {A Greedy Approximation Algorithm for the Group {Steiner} Problem},
  journal = {Discrete Applied Mathematics},
  volume = {154},
  number = {1},
  pages = {15--34},
  year = {2006},
  doi = {10.1016/j.dam.2005.07.010}
}

@misc{chan,
  author = {Timothy M. Chan and Reina Itakura and Zhiyuan Ma and Yuancheng Yu},
  title = {{3SUM} made simpler (without matrix multiplication), {$k$-SUM} hypothesis refuted for odd {$k$}, and real {3SUM/APSP} derandomized},
  year = {2026},
  doi = {10.48550/arXiv.2610.42012}
}

@article{char,
  author = {Moses Charikar and Chandra Chekuri and To-Yat Cheung and Zuo Dai and Ashish Goel and Sudipto Guha and Ming Li},
  title = {Approximation algorithms for directed {Steiner} problems},
  journal = {Journal of Algorithms},
  volume = {33},
  number = {1},
  pages = {73--91},
  year = {1999},
  doi = {10.1006/jagm.1999.1042}
}

@misc{ckl,
  author = {Marek Cygan and Guy Kortsarz and Bundit Laekhanukit},
  title = {On subexponential running times for approximating directed {Steiner} tree and related problems},
  year = {2018},
  doi = {10.48550/arXiv.1811.00710}
}

@inproceedings{cp,
  author = {Chandra Chekuri and Martin P{\'a}l},
  title = {A Recursive Greedy Algorithm for Walks in Directed Graphs},
  booktitle = {Proceedings of the 46th Annual IEEE Symposium on Foundations of Computer Science (FOCS)},
  pages = {245--253},
  year = {2005},
  doi = {10.1109/SFCS.2005.9}
}

@misc{cz,
  author = {Qingyun Chen and Weihao Zhu},
  title = {Almost tight approximation algorithm for {Group Steiner Tree}},
  year = {2026},
  doi = {10.48550/arXiv.2612.22755}
}

@inproceedings{ddg,
  author = {Gianlorenzo D'Angelo and Esmaeil Delfaraz and Hugo Gilbert},
  title = {Budgeted out-tree maximization with submodular prizes},
  booktitle = {International Symposium on Algorithms and Computation (ISAAC)},
  pages = {9:1--9:19},
  year = {2022},
  doi = {10.4230/LIPIcs.ISAAC.2022.9}
}

@inproceedings{dkk,
  author = {Itai Dinur and Nathan Keller and Ohad Klein},
  title = {Fine-grained cryptanalysis: Tight conditional bounds for dense {$k$-SUM} and {$k$-XOR}},
  booktitle = {IEEE Symposium on Foundations of Computer Science (FOCS)},
  pages = {80--91},
  year = {2021},
  note = {Full version, \href{https://arxiv.org/abs/2111.00486}{arXiv:2111.00486}},
  doi = {10.1109/FOCS52979.2021.00017}
}

@inproceedings{ds,
  author = {Irit Dinur and David Steurer},
  title = {Analytical approach to parallel repetition},
  booktitle = {ACM Symposium on Theory of Computing (STOC)},
  pages = {624--633},
  year = {2014},
  note = {Full version, \href{https://arxiv.org/abs/1305.1979}{arXiv:1305.1979}},
  doi = {10.1145/2591796.2591884}
}

@inproceedings{fr,
  author = {Zachary Friggstad and Jochen K{\"o}nemann and Young Kun-Ko and Anand Louis and Mohammad Shadravan and Madhur Tulsiani},
  title = {Linear programming hierarchies suffice for {Directed Steiner Tree}},
  booktitle = {International Conference on Integer Programming and Combinatorial Optimization (IPCO)},
  pages = {285--296},
  year = {2014},
  doi = {10.1007/978-3-319-07557-0_24}
}

@article{frt,
  author = {Jittat Fakcharoenphol and Satish Rao and Kunal Talwar},
  title = {A Tight Bound on Approximating Arbitrary Metrics by Tree Metrics},
  journal = {Journal of Computer and System Sciences},
  volume = {69},
  number = {3},
  pages = {485--497},
  year = {2004},
  doi = {10.1016/j.jcss.2004.04.011}
}

@inproceedings{ggks,
  author = {Ankit Garg and Mika G{\"o}{\"o}s and Pritish Kamath and Dmitry Sokolov},
  title = {Monotone circuit lower bounds from resolution},
  booktitle = {ACM Symposium on Theory of Computing (STOC)},
  pages = {902--911},
  year = {2018},
  doi = {10.1145/3188745.3188838}
}

@inproceedings{gk,
  author = {Geri Gokaj and Marvin K{\"u}nnemann},
  title = {Completeness theorems for {$k$-SUM} and geometric friends: Deciding fragments of linear integer arithmetic},
  booktitle = {Innovations in Theoretical Computer Science (ITCS)},
  pages = {55:1--55:25},
  year = {2025},
  note = {\href{https://act.iti.kit.edu/_media/people/full_version.pdf}{Full version}},
  doi = {10.4230/LIPIcs.ITCS.2025.55}
}

@article{gkr,
  author = {Naveen Garg and Goran Konjevod and R. Ravi},
  title = {A Polylogarithmic Approximation Algorithm for the Group {Steiner} Tree Problem},
  journal = {Journal of Algorithms},
  volume = {37},
  number = {1},
  pages = {66--84},
  year = {2000},
  doi = {10.1006/jagm.2000.1096}
}

@article{gll,
  author = {Fabrizio Grandoni and Bundit Laekhanukit and Shi Li},
  title = {{$O(\log^2 k/\log\log k)$}-Approximation Algorithm for {Directed Steiner Tree}: A Tight Quasi-Polynomial Time Algorithm},
  journal = {SIAM Journal on Computing},
  volume = {52},
  number = {2},
  pages = {STOC19{\char45}298--STOC19{\char45}322},
  year = {2023},
  note = {Full version, \href{https://arxiv.org/abs/1811.03020}{arXiv:1811.03020}},
  doi = {10.1137/20M1312988}
}

@article{gn,
  author = {Rohan Ghuge and Viswanath Nagarajan},
  title = {Quasi-Polynomial Algorithms for Submodular Tree Orienteering and Directed Network Design Problems},
  journal = {Mathematics of Operations Research},
  volume = {47},
  number = {2},
  pages = {1612--1630},
  year = {2022},
  note = {Full version, \href{https://arxiv.org/abs/1812.01768}{arXiv:1812.01768}},
  doi = {10.1287/moor.2021.1181}
}

@article{gs,
  author = {Arnaldo Garcia and Henning Stichtenoth},
  title = {On the asymptotic behaviour of some towers of function fields over finite fields},
  journal = {Journal of Number Theory},
  volume = {61},
  number = {2},
  pages = {248--273},
  year = {1996},
  doi = {10.1006/jnth.1996.0147}
}

@article{gx,
  author = {Venkatesan Guruswami and Chaoping Xing},
  title = {Optimal rate list decoding over bounded alphabets using algebraic-geometric codes},
  journal = {Journal of the ACM},
  volume = {69},
  number = {2},
  pages = {1--48},
  year = {2022},
  note = {Full version, \href{https://eccc.weizmann.ac.il/report/2020/172/}{{ECCC} TR20-172}},
  doi = {10.1145/3506668}
}

@inproceedings{hk,
  author = {Eran Halperin and Robert Krauthgamer},
  title = {Polylogarithmic Inapproximability},
  booktitle = {Proceedings of the 35th Annual ACM Symposium on Theory of Computing (STOC)},
  pages = {585--594},
  year = {2003},
  doi = {10.1145/780542.780628}
}

@article{hkk,
  author = {Eran Halperin and Guy Kortsarz and Robert Krauthgamer and Aravind Srinivasan and Nan Wang},
  title = {Integrality Ratio for Group {Steiner} Trees and Directed {Steiner} Trees},
  journal = {SIAM Journal on Computing},
  volume = {36},
  number = {5},
  pages = {1494--1511},
  year = {2007},
  doi = {10.1137/S0097539704445718}
}

@article{hrz,
  author = {C. S. Helvig and Gabriel Robins and Alexander Zelikovsky},
  title = {An improved approximation scheme for the {Group Steiner} problem},
  journal = {Networks},
  volume = {37},
  number = {1},
  pages = {8--20},
  year = {2001},
  doi = {10.1002/1097-0037(200101)37:1<8::AID-NET2>3.0.CO;2-R}
}

@inproceedings{laek,
  author = {Bundit Laekhanukit},
  title = {Approximating directed {Steiner} problems via tree embedding},
  booktitle = {International Colloquium on Automata, Languages, and Programming (ICALP)},
  pages = {74:1--74:13},
  year = {2016},
  doi = {10.4230/LIPIcs.ICALP.2016.74}
}

@misc{laekri,
  author = {Bundit Laekhanukit},
  title = {On the integrality gap of {Directed Steiner Tree LPs} with relatively integral solutions},
  year = {2025},
  note = {\href{https://arxiv.org/abs/2412.10744v3}{Version~3}},
  doi = {10.48550/arXiv.2412.10744}
}

@inproceedings{li,
  author = {Shi Li and Bundit Laekhanukit},
  title = {Polynomial integrality gap of flow {LP} for {Directed Steiner Tree}},
  booktitle = {ACM--SIAM Symposium on Discrete Algorithms (SODA)},
  pages = {3230--3236},
  year = {2022},
  doi = {10.1137/1.9781611977073.126}
}

@inproceedings{lrs,
  author = {James R. Lee and Prasad Raghavendra and David Steurer},
  title = {Lower bounds on the size of semidefinite programming relaxations},
  booktitle = {ACM Symposium on Theory of Computing (STOC)},
  pages = {567--576},
  year = {2015},
  note = {Full version, \href{https://arxiv.org/abs/1411.6317}{arXiv:1411.6317}},
  doi = {10.1145/2746539.2746599}
}

@inproceedings{marx,
  author = {D{\'a}niel Marx},
  title = {Modern lower bound techniques in database theory and constraint satisfaction},
  booktitle = {ACM SIGMOD--SIGACT--SIGAI Symposium on Principles of Database Systems (PODS)},
  pages = {19--29},
  year = {2021},
  doi = {10.1145/3452021.3458814}
}

@inproceedings{p18-dg,
  author = {Zeev Dvir and Sivakanth Gopi},
  title = {2-server {PIR} with sub-polynomial communication},
  booktitle = {ACM Symposium on Theory of Computing (STOC)},
  pages = {577--584},
  year = {2015},
  doi = {10.1145/2746539.2746546}
}

@article{p18-gro,
  author = {Vince Grolmusz},
  title = {Superpolynomial size set-systems with restricted intersections mod 6 and explicit {Ramsey} graphs},
  journal = {Combinatorica},
  volume = {20},
  number = {1},
  pages = {71--86},
  year = {2000},
  doi = {10.1007/s004930070032}
}

@misc{rag,
  author = {Seyoon Ragavan},
  title = {Doubly-efficient 2-server {PIR} with quasi-polylogarithmic communication},
  year = {2026},
  note = {Hexagon preprint 2612.01006v2},
  url = {https://hexagonmath.org/2612.01006v2}
}

@misc{roth,
  author = {Thomas Rothvo{\ss}},
  title = {{Directed Steiner Tree} and the {Lasserre} hierarchy},
  year = {2011},
  doi = {10.48550/arXiv.1111.5473}
}

@misc{sat1,
  author = {{OpenAI}},
  title = {The {Exponential Time Hypothesis} is false},
  year = {2026},
  note = {\href{https://github.com/openai/math/blob/main/preprints/The-Exponential-Time-Hypothesis-is-False-October-25-2026/build/main_full_version.tex}{Manuscript, October 25, 2026}}
}

@misc{sat2,
  author = {{Anthropic}},
  title = {A {$2^{o(n)}$} time algorithm for {3-SAT}},
  year = {2026},
  note = {Hexagon manuscript 2610.00577v1},
  url = {https://hexagonmath.org/2610.00577v1}
}

@article{sauer,
  author = {Norbert Sauer},
  title = {On the density of families of sets},
  journal = {Journal of Combinatorial Theory, Series A},
  volume = {13},
  number = {1},
  pages = {145--147},
  year = {1972},
  doi = {10.1016/0097-3165(72)90019-2}
}

@inproceedings{schoen,
  author = {Grant Schoenebeck},
  title = {Linear level {Lasserre} lower bounds for certain {$k$-CSPs}},
  booktitle = {IEEE Symposium on Foundations of Computer Science (FOCS)},
  pages = {593--602},
  year = {2008},
  note = {\href{https://schoeneb.people.si.umich.edu/papers/LasserreNew.pdf}{Expanded version}},
  doi = {10.1109/FOCS.2008.74}
}

@misc{shref,
  author = {{MIT Hardness Group} and Josh Brunner and Erik D. Demaine and Fabian Frei and Timothy Gomez and Markus Hecher and Jeffery Li and Jayson Lynch},
  title = {{ETH} is dead, long live {SH}},
  year = {2026},
  doi = {10.48550/arXiv.2611.02650}
}

@article{shum,
  author = {K. W. Shum and I. Aleshnikov and P. V. Kumar and H. Stichtenoth and V. Deolalikar},
  title = {A low-complexity algorithm for the construction of algebraic-geometric codes better than the {Gilbert--Varshamov} bound},
  journal = {IEEE Transactions on Information Theory},
  volume = {47},
  number = {6},
  pages = {2225--2241},
  year = {2001},
  doi = {10.1109/18.945244}
}

@article{zel,
  author = {A. Zelikovsky},
  title = {A series of approximation algorithms for the acyclic directed {Steiner} tree problem},
  journal = {Algorithmica},
  volume = {18},
  number = {1},
  pages = {99--110},
  year = {1997},
  doi = {10.1007/BF02523690}
}
\endgroup

\end{document}